\documentclass[12pt,letterpaper]{article}
\usepackage[letterpaper,textwidth=5.98in,textheight=8.12in,top=1.22in,footskip=28pt]{geometry}
\usepackage[T1]{fontenc}
\usepackage{lmodern,amsmath,amssymb,amsthm,mathtools,microtype,setspace}
\usepackage{xcolor}
\usepackage{enumitem,needspace}
\usepackage[square,authoryear]{natbib}
\usepackage[colorlinks=true,linkcolor=blue!58!black,citecolor=blue!58!black,urlcolor=blue!58!black,bookmarksnumbered=true]{hyperref}
\hypersetup{pdftitle={Approximate Equilibria in Multiplayer Blackwell Games},pdfsubject={Game theory},pdfauthor={Zihang Yin}}
\newtheorem{theorem}{Theorem}
\newtheorem{proposition}{Proposition}
\newtheorem{lemma}{Lemma}
\newtheorem{corollary}{Corollary}
\AddToHook{env/theorem/before}{\Needspace{8\baselineskip}}
\AddToHook{env/lemma/before}{\Needspace{5\baselineskip}}
\AddToHook{env/proposition/before}{\Needspace{5\baselineskip}}
\AddToHook{env/corollary/before}{\Needspace{5\baselineskip}}
\AddToHook{env/proof/before}{\Needspace{3\baselineskip}}
\setlist{leftmargin=*,itemsep=.25em,topsep=.45em}
\allowdisplaybreaks[2]
\newcommand{\Exp}{\mathbb E}
\newcommand{\Prb}{\mathbb P}
\newcommand{\ind}{\mathbf 1}
\newcommand{\supp}{\operatorname{supp}}
\newcommand{\Var}{\operatorname{Var}}

\title{Approximate Equilibria in\\Multiplayer Blackwell Games\thanks{I used Astra 6.3 to develop and refine the proofs,
explore alternative arguments, and formalize the results in \hyperref[app:lean]{Lean}.
The model also helped me identify related work and revise the exposition.
I have reviewed the arguments and take full responsibility for any remaining errors.}}
\author{Zihang Yin}
\date{December 23, 2026}

\begin{document}
\pagenumbering{roman}
\begin{titlepage}
\maketitle
\thispagestyle{empty}
\begin{abstract}
\singlespacing

I prove that every multiplayer stochastic game with finitely many players and actions, countably many public states, perfect monitoring, and bounded Borel payoffs admits a Nash $\varepsilon$-equilibrium in independent behavior strategies for every $\varepsilon>0$. The result covers multiplayer Blackwell games as the one-state case and allows the distribution of the next state to depend on the entire history of play. I construct finite plans that lead with high probability to a subgame that admits an approximate equilibrium. I show how to extend these plans to infinite play so that no player can gain more than $\varepsilon$ even by deviating forever.
\end{abstract}
\end{titlepage}
\pagenumbering{arabic}

\section{Introduction}\label{sec:intro}

\begin{flushright}
\small\singlespacing
\textit{Do not count on the enemy staying away.}\\
\textit{Count on being ready to meet him.}\\
---Sun Tzu, \textit{The Art of War}, ch.~8
\end{flushright}

In each period the players choose actions simultaneously. They observe one another's actions and then see the state drawn by nature. Both the distribution of the next state and the players' payoffs may depend on the entire history of play. I prove that for every $\varepsilon>0$ the players can use a single profile of independent behavior strategies that is a Nash $\varepsilon$-equilibrium from every initial state. In a multiplayer Blackwell game, actions alone determine the public history.

A player may gain by deviating forever even if no finite deviation is profitable. Suppose two players choose Left or Right in each period. The first wins if they disagree infinitely often. The second wins otherwise. If both always choose Left, the first player loses. He still loses if he switches to Right in any finite number of periods. Yet he wins for sure by switching to Right forever.

In this example the payoffs are unaffected by changes in finitely many periods. In a general Blackwell game even the first move can determine the outcome. Suppose we know how the players can sustain an approximate equilibrium after some history. What gives them an incentive to get there?

\paragraph{From infinite play to finite plans.}
Suppose a game has no $\varepsilon$-equilibrium and fix $0<\eta<\varepsilon/4$. Along each play I stop at the first history, if any, whose continuation admits an $\eta$-equilibrium. At each such history I select one and credit each player with the supremum of his expected payoffs against his opponents' continuation strategies. This bounds what he can earn by deviating from then on. By following the equilibrium he earns at most $\eta$ less.

To obtain a finite plan, I also stop at some histories where play would otherwise continue. I call these \emph{artificial leaves}. Theorem~\ref{thm:tree} reduces the existence problem to finding finite plans that make both the probability of reaching an artificial leaf under the plan and each player's gain from deviating arbitrarily small.

A player acting alone might force play to reach an artificial leaf that the players would almost never reach by following the plan. Whom should they punish there? I use the public history to name a player. If the plan reaches an artificial leaf with probability $q$, then under any unilateral deviation the probability of reaching one and punishing the wrong player is at most $2\sqrt q$.

\paragraph{Why unused actions matter.}
Suppose a player chooses Right with probability $\pi$ and Left otherwise. Holding his opponents' play fixed, raise his expected payoff from Right by $\Delta$ and leave his payoff from Left unchanged. His payoff under the plan rises by $\pi\Delta$. His gain from switching to Right for sure rises by $(1-\pi)\Delta$. When $\pi=0$, the change leaves his payoff under the plan untouched but raises the gain from deviating by the full $\Delta$.

This observation guides the construction of finite plans. At each history I assign a cost to each vector of promised continuation payoffs. The cost reflects the risk of artificial termination and how much a player's expected payoff varies across the actions he uses. Starting from a least costly promise, I gradually raise the cost bound. When two connected sets of promises merge, I use the equilibrium index of the one-period game to determine which actions can lead to the new set.

Even after a player stops using an action, I keep track of what he could earn by taking it. If that action prevents a return to an earlier promise, the construction must visit another component first. To bound the length of such a chain, I assign each merger along it a distinct local minimum of a single cost function. A uniform bound on the number of these minima rules out an infinite chain and lets me complete the construction.

\paragraph{What does nature change?}
Consider a public lottery with two possible outcomes. Once the players have chosen their actions, none of them can influence the draw. I can raise a promised payoff after one outcome and lower it after the other without changing its mean. At a proposed merger, if both outcomes retain positive probability in the limit, the two successors share the same local cost function. The relaxed constraints allow small offsetting changes in the promises. The cost inequality then implies positive curvature in every direction, ruling out the merger.

There is a difficulty even with two outcomes. Suppose that in period $t$, conditional on no earlier occurrence, an outcome has probability $1/(t+1)$. This probability tends to zero, yet the probability of avoiding the outcome through period $T$ is only $1/(T+1)$. I show that near a merger the cumulative risk can be made small. I then include the promises made at the first exceptional outcome in the price of continuing along the more likely outcomes. This preserves the comparison with a cost bound exactly, even when the difference between two minimum costs is arbitrarily small.

\paragraph{Related work.}
In stochastic games with bounded Borel payoffs, \citet{FS} prove that for each $\varepsilon>0$ some subgame admits a Nash $\varepsilon$-equilibrium. They also obtain an extensive-form correlated $\varepsilon$-equilibrium. Here the players randomize independently, and the Nash bound holds from every initial state. \citet{CL} study incentives along the path of play under weak communication and prefix independence.

For repeated games with tail-measurable payoffs, \citet{AFPS} prove existence even with countably many players. \citet{AFPSreg} ask how their methods extend to moves of nature. I adapt their minmax arguments to public draws. The finite test builds on the tests for absorbing games in \citet{Cardozo}. To choose continuation payoffs, I draw on \citet{Schiffner}, who uses implementation costs and the equilibrium index in finite stochastic games.

\section{Model}\label{sec:model}

There are finitely many players $I=\{1,\ldots,n\}$. Player $i$ has a nonempty finite action set $A_i$. Write $A=\prod_i A_i$. Start at a given state in a finite or countably infinite set $S$. After a finite public history $h=(s_0,a_1,s_1,\ldots,a_t,s_t)$, the players simultaneously choose their actions and observe the resulting profile $a\in A$. Nature then draws $s'\in S$ with probability $P(s'\mid h,a)$. Everyone observes $s'$. Histories include only transitions of strictly positive probability. I impose no uniform lower bound on the positive probabilities.

I work more generally on a public tree. At a decision node the successors are the action profiles. At a chance node the successors have a prescribed distribution with finite or countable support. There are no decisions at a chance node. The node after an action profile and before the state draw is an example. I allow successive chance nodes, deterministic edges and singleton action sets. At a decision node $h$, player $i$'s available actions form a nonempty set $A_i(h)\subseteq A_i$. Write $A(h)=\prod_i A_i(h)$. The type of node and the available sets are public. I suppress $h$ in the action sets when the node is clear. Write $\mathcal H$ for the set of finite histories, $\varnothing$ for the root, $ha$ for a child (using $a$ also for a chance outcome), and $H_t$ for the history after $t$ edges. A play $\omega$ is an infinite branch. Give the space $\Omega$ of plays its cylinder topology. Payoffs $f_i:\Omega\to[0,1]$ are Borel measurable. A common positive affine transformation puts any finite collection of bounded payoffs in this range.

A behavior strategy $\sigma_i$ specifies a distribution on the available actions at each decision node. Conditional on the public history the players randomize independently. A profile $\sigma$ and the given chance laws induce a probability $\Prb_{h,\sigma}$ on plays extending $h$, even if the profile assigns probability zero to $h$. I omit $h$ at the root.

\begin{theorem}[Initial approximate equilibrium]\label{thm:main}
For every public tree as above, every designated root and every $\varepsilon>0$, there is a profile $\sigma$ of independently randomized behavior strategies such that
\[
 \sup_{\tau_i}\Exp_{\tau_i,\sigma_{-i}} f_i
 \le \Exp_\sigma f_i+\varepsilon\qquad (i\in I).
\]
The supremum ranges over all unilateral behavior strategies.
\end{theorem}

Theorem~\ref{thm:main} bounds the gain before play starts, including gains from deviations that last forever. It imposes no incentive constraint conditional on reaching any particular later history. Fixing all of a player's private draws gives a pure contingent plan. Integrating over these draws preserves any bound uniform over pure plans. 
\begin{corollary}[Stochastic games with Borel payoffs]\label{cor:stochastic}
Consider a stochastic game with finitely many players and actions, finite or countably infinite public state space $S$, observed actions, and bounded Borel payoffs. For every $\varepsilon>0$ a single independent behavior profile $\sigma$ satisfies
\[
 \Exp_{s,\tau_i,\sigma_{-i}} f_i
 \le \Exp_{s,\sigma} f_i+\varepsilon
 \qquad (s\in S,\ i\in I,\ \tau_i\ \text{arbitrary}).
\]
The transition law may depend on all past states and actions.
\end{corollary}
\begin{proof}
For each $s$ form the tree starting at $s$, inserting a chance node after each action profile. Removing the intermediate nodes from a play gives the original state and action sequence by a continuous map. Players have the same information at each decision in both representations. Thus the change of representation preserves the payoff law under any profile, including after any unilateral deviation. Apply Theorem~\ref{thm:main} and combine the profiles on histories with distinct initial states.
\end{proof}
When the transition law depends only on the current state and actions, Corollary~\ref{cor:stochastic} answers the question stated immediately after Theorem~4.9 of \citet{FS}. If play returns to the initial state, the players still observe the intervening history.

With one player, choose a strategy within $\varepsilon$ of the supremum. Henceforth $n\ge2$. I use Theorem~\ref{thm:tree} to prove Theorem~\ref{thm:main} and complete the argument in Appendix~\ref{sec:finish}.

\paragraph{Binary draws.}
List the positive-probability outcomes of a chance node. Test in order whether the outcome is the next member of the list, using its conditional probability given that earlier tests failed. Omit redundant tests. Each possible outcome has just one finite code. No player moves during the tests. For an infinite list the probability of testing forever is zero, also under every deviation. The union of these exceptions over nodes is null. On that Borel set put payoff zero. Decoding the other paths is Borel, since each finite original prefix is determined by a finite code. Strategies at decision nodes correspond in both directions, with identical payoffs against every deviation. Hence it suffices to treat binary chance nodes with positive probabilities. A deterministic step can be represented by a decision node with a single cell. All subsequent trees are finitely branching.

\paragraph{Minmax values and one-step responses.}
At history $h$ define player $i$'s minmax value by
\[
 m_i(h)=\inf_{\sigma_{-i}}\sup_{\tau_i}\Exp_{h,\tau_i,\sigma_{-i}}f_i .
\]
The opponents randomize independently. At a decision node $h$, for any vector of labels $b$ on histories and any product distribution $x$ on $A(h)$, let
\[
 M_i^b(h,x)=\max_{d\in A_i(h)}\Exp_{d,x_{-i}}b_i(ha).
\]
At a chance node put $M_i^b(h)=\Exp_h b_i(ha)$, using the prescribed probabilities. At such a node $M_i^b(h,x)$ ignores $x$ and every expectation uses the prescribed law. In either case $m_i(h)\le M_i^m(h,x)$. The opponents can use $x_{-i}$ where they move and then punish $i$ to within any given tolerance of $m_i(ha)$ at each successor. Against fixed opponents the best-response value satisfies the corresponding equality with its own continuation values. Approximate best responses at the finitely many successors suffice.

\section{Monitoring Deviations}\label{sec:monitor}

A player who takes an action outside the support of his prescribed distribution identifies himself. What if he uses only actions in the support? In that case a change in behavior may be hard to detect, and even an unlikely history may say little about who caused it.

\paragraph{Whom should the players punish?}
Suppose the players agree on a public stopping rule. I refer to stopping as raising an alarm. A mistake occurs if the alarm sounds and the players name someone other than the deviator.

\begin{lemma}[Attribution]\label{lem:alarm}
Suppose an alarm sounds with probability $p$ under the prescribed profile. There is a deterministic rule for naming a player at the stopped history such that, under any unilateral deviation, the probability that the alarm sounds and the rule names someone else is at most $2\sqrt p$.
\end{lemma}

The bound concerns the joint probability that the alarm sounds and the rule names the wrong player. Conditional on an alarm, the rule may often be wrong. What matters for a deviator's expected payoff is how often an alarm sounds and he escapes punishment.

I use the finite-tree argument of \citet[p.~5]{Cardozo}, based on \citet[Theorem~2.6]{Alon}. The key observation is that two players, each deviating alone, can rarely induce the same unlikely alarm history. Appendix~\ref{sec:monitorproof} applies the argument to alarms with no fixed deadline.

\paragraph{When should the alarm sound?}
Fix a profile $\sigma$ and let $Y_i(h)=\Exp_{h,\sigma} f_i$. Define
\begin{align*}
 S_i(h)&=M_i^m(h,\sigma(h))-Y_i(h),\\
 r_i(h,d)&=\Exp_{d,\sigma_{-i}(h)}Y_i(ha)-Y_i(h).
\end{align*}
In $S_i$, player $i$ chooses his best action today and faces punishment tomorrow. In $r_i$ he chooses $d$ today and everyone resumes the prescribed play tomorrow.

At chance nodes put $r_i=0$ and use the actual law in $S_i$. Let $r_{it}=r_i(H_t,a_{i,t+1})$ at decision nodes and zero otherwise. Under compliance these are martingale differences. Conditional Jensen's inequality and orthogonality of the increments of $Y_i$ give
\[
 V_i=\Exp_\sigma\sum_t r_{it}^2\le\Var_\sigma f_i .
\]
When the expected sum of the remaining squared increments is small, a large cumulative gain from the player's own actions is unlikely under compliance. Such a gain gives the players a reason to stop.

\begin{lemma}[Monitoring]\label{lem:monitor}
Fix $\gamma\ge0$. Call a history bad if $S_i>\gamma$ for some $i$. Suppose the initial history is good. Let $p$ be the probability under $\sigma$ of ever reaching a bad history. For $a,c>0$, let
\[
 R=p+\sum_i V_i/a^2+np/c .
\]
The infimum over profiles of the largest unilateral gain is at most $a+c+\gamma+R+2\sqrt R$.
\end{lemma}

Before a step on which the player himself triggers the alarm, his cumulative action gains and cumulative risk of a bad history are below $a$ and $c$, respectively. On that step either sum may overshoot. Instead of counting the last increment, I use the bound $S_i\le\gamma$ at the preceding history. False alarms under compliance cost at most $R$ in the limit. Mistaken identification costs at most $2\sqrt R$. Appendix~\ref{sec:monitorproof} gives the rule and proves both lemmas.

\paragraph{Where can play stop?}
Suppose all players satisfy $\limsup_t S_i(H_t)\le\gamma$ on a set of positive probability. For every $\eta>\gamma$ there is a finite prefix of a play in this set at which the continuation game admits an $\eta$-equilibrium.

Choose $\gamma'\in(\gamma,\eta)$. On a subset of positive probability all $S_i$ stay below $\gamma'$ from some fixed $N$ on. Along almost every such play the conditional probability of a later violation tends to zero. So does the conditional expectation of the remaining sum of squares, by martingale convergence applied to the integrable total. Choose $a+c<\eta-\gamma'$ and apply Lemma~\ref{lem:monitor} far enough along the play.

\Needspace{11\baselineskip}
\section{A Finite Test for Equilibrium}\label{sec:trees}

Consider a finitely branching tree of the preceding kind, with binary chance nodes. A node is active or terminal. Each active node has all its successors. A vector $B(h)\in[0,1]^n$ gives each player a label at $h$. At a true terminal the labels equal the payments $z(h)$. I impose two conditions on the labels.

First, for each fixed product distribution of his opponents' actions, a player has a response that earns at least his current label in expectation if the next history pays its label. At a chance node the condition simply says that the next label is at least the current label in expectation.
\begin{equation*}\label{eq:A}
 B_i(h)\le M_i^B(h,x)\quad\text{for every active }h,\ i,\ \text{and product }x.
\tag{A}
\end{equation*}
Second, fix some $\rho>0$. For every behavior profile $\sigma$, require
\begin{equation*}\label{eq:B}
 \Prb_\sigma\left(
 \begin{array}{@{}c@{}}
 \text{play stays active forever and eventually}\\
 M^B(H_t,\sigma(H_t))\le B(H_t)+\rho\ind
 \end{array}
 \right)=0 .
\tag{B}
\end{equation*}
Here $\ind$ denotes the vector of ones. Inequalities between vectors hold coordinate by coordinate. Thus on almost every play that never stops, some player can improve on his current label by more than $\rho$ infinitely often.

\paragraph{True and artificial leaves.}
Truncate the tree at finitely many histories, possibly at different dates, so that the remaining tree is finite. A true terminal pays $z(h)$. At an artificial leaf choose any payment in $[B(h),\ind]$. Fix independent behavior strategies on this finite tree. Write $q$ for the probability of reaching an artificial leaf under compliance. Let $Y_i$ be player $i$'s expected payment at the root and $Z_i$ his best-response payoff.

Can the players make the probability of reaching an artificial leaf and all the gains from deviating small at the same time? The tree assertion is that every tree satisfying \eqref{eq:A} and \eqref{eq:B} satisfies
\begin{equation*}\label{eq:T}
 \inf\left(q+\sum_i(Z_i-Y_i)\right)=0 ,
\tag{T}
\end{equation*}
where the infimum includes the truncation, artificial payments and the independent behavior profile.

\begin{theorem}[Reduction]\label{thm:tree}
The following statements are equivalent.
\begin{enumerate}[label=\textup{(\roman*)}]
\item Theorem~\ref{thm:main} holds.
\item Theorem~\ref{thm:main} holds on finitely branching public trees with binary chance nodes when each payoff is $\liminf_t b_i(H_t)$ for a finite-range function $b_i$ on histories.
\item Every tree satisfying \eqref{eq:A} and \eqref{eq:B} satisfies \eqref{eq:T}.
\end{enumerate}
\end{theorem}

The step from (ii) to (iii) uses the fact that, against any fixed play of his opponents at a given history, a player can attain at least his current label in expectation at the next history. To go from (iii) to (i), I construct labels close to the players' minmax values.

\begin{proof}
Statement (i) implies (ii) immediately.

\emph{From (ii) to (iii).}
Extend $B$ constantly after termination and take payoffs $\liminf_t B_i(H_t)$. Rounding the labels down on a fine grid changes each payoff by at most the mesh. Hence (ii) gives an $\varepsilon$-equilibrium of the unrounded game for arbitrarily small $\varepsilon$. I keep the original labels in \eqref{eq:A} and \eqref{eq:B}.

Fix one such profile $\sigma$. At each history $h$, write $Y_i(h)$ for the continuation payoff under $\sigma$ and $Z_i(h)$ for the supremum against $\sigma_{-i}$. Maximizing the next expected label period by period makes player $i$'s label a bounded submartingale by \eqref{eq:A}. Its limit gives an expected payoff at least as high as the current label. Thus the best-response value $Z_i(h)$ dominates both $B_i(h)$ and $M_i^B(h,\sigma(h))$.

Under $\sigma$, $Y_i$ is a martingale and $Z_i$ is a supermartingale, since $i$ can follow $\sigma_i$ for one step before optimizing. Hence $Z_i-Y_i$ is a nonnegative supermartingale with initial value at most $\varepsilon$. Except on a set of probability at most $2n\varepsilon/\rho$, these differences stay at most $\rho/2$. Almost surely $Y_i(H_t)\to\liminf_s B_i(H_s)$, so eventually $Y_i(H_t)\le B_i(H_t)+\rho/2$. By \eqref{eq:B} the probability of never terminating is at most $2n\varepsilon/\rho$. Truncate sufficiently late and pay $Z$ at the remaining active nodes. Backward induction leaves each best-response value unchanged and weakly increases compliance payoffs. This proves~\eqref{eq:T}.

\emph{From (iii) to (i).}
Encode chance moves by binary draws as in Section~\ref{sec:model}. Suppose the infimum over profiles of the largest unilateral gain in some game is $\varepsilon_0>0$. Choose $0<\eta_0<\varepsilon_0/4$. Stop at the first history whose continuation admits an $\eta_0$-equilibrium. Fix one there and let $z_i$ be $i$'s best-response value against his opponents' selected strategies. Then $z_i\ge m_i$, and compliance pays at least $z_i-\eta_0$.

Choose $\delta,\theta>0$, $\theta<1$, and $0<\rho<\theta\delta/2$ with $\delta+\theta+\rho<\eta_0$. At each $g$, the auxiliary game argument of \citet[Theorem~3.2]{AFPS}, extended to the present tree in Lemma~\ref{lem:publicMartin}, gives $d_i^g$ with values in $[0,1]$ such that
\[
 d_i^g(g)\ge m_i(g)-\delta/2,\qquad
 d_i^g(h)\le\inf_{x_{-i}}M_i^{d^g}(h,x),\qquad
 \limsup_t d_i^g(H_t)\le f_i
\]
on every continuation of $g$. Use initial value $m_i(g)-\delta/2$ when positive and the zero function otherwise. Against any fixed profile of the opponents, maximizing the next expected $d_i^g$ at decision nodes makes it a bounded submartingale. Hence $d_i^g(h)\le m_i(h)$.

Each player starts with his root function. At an active history let $e_i$ denote its inherited value. Restart with $d_i^h$ if $e_i<m_i(h)-\delta$. Write $D_i$ for the resulting value and set $B_i=(1-\theta)D_i+\theta e_i$. Children inherit the chosen function. Each child label dominates its inherited value, including at true terminals. Thus
\[
 m_i-\delta-\theta\le B_i\le m_i,\qquad M_i^B\ge D_i\ge B_i
\]
at active nodes, and a restart gives $D_i-B_i>\theta\delta/2$. 

On the event in \eqref{eq:B} there are only finitely many restarts. Suppose this event has positive probability under some profile and extend the profile to the original game. After the last restart, the bound on the inherited functions gives $\limsup_t B_i(H_t)\le f_i$ on this event. Since $m_i(ha)\le B_i(ha)+\delta+\theta$ even at terminal successors, eventually
\[
 S_i(H_t)\le B_i(H_t)+\rho+\delta+\theta-Y_i(H_t).
\]
Here $Y_i$ is the conditional expected payoff in the original game. Since $Y_i(H_t)\to f_i$ almost surely, $\limsup_t S_i(H_t)\le\rho+\delta+\theta<\eta_0$ almost surely on the event. The argument following Lemma~\ref{lem:monitor} gives an active prefix with an $\eta_0$-equilibrium, a contradiction.

Apply \eqref{eq:T}. Use the chosen continuations at true terminals. At artificial leaves use Lemma~\ref{lem:alarm} and punish the named player to within $\xi$ of his minmax. Compliance loses at most $\eta_0+q$. A correctly identified deviator earns at most the artificial payment plus $\delta+\theta+\xi$. Including the probability of a mistake, the gain is at most
\[
 \max_i(Z_i-Y_i)+\eta_0+q+\delta+\theta+\xi+2\sqrt q.
\]
Taking the tree cost and $\xi$ small contradicts the definition of $\varepsilon_0$.
\end{proof}

\Needspace{11\baselineskip}
\section{Choosing Continuation Payoffs}\label{sec:overview}

Suppose the infimum in \eqref{eq:T} is positive. I will construct a profile that contradicts \eqref{eq:B}. With positive probability play stays active forever and, from some date on, each player's best one-step response gives him an expected label at most $\rho$ above his current label.

\paragraph{The cost of a promise.}
How much does a player's own action tell him about his continuation payoff? Let $w_a$ be the vector promised after action profile $a$. Under the product distribution $x$, the variation in player $i$'s conditional mean is
\[
 \Var_{x_i}\big(\Exp_{x_{-i}}w_{a,i}\big).
\]
At a Nash equilibrium of the one-period game with payoffs $w_a$ this quantity vanishes. All the actions $i$ uses give him the same expected payment. At a chance node there is no own-action variance. The total variance of the promises across outcomes can still be large.

I call a vector $u$ of promised payoffs a \emph{price}. Appendix~\ref{sec:cost} assigns it a cost $G_h(u)$ at each history $h$. The construction starts with a relaxed problem. It adds the probability of artificial termination to the sum of the expected conditional variances over players and dates. If both terms could be made arbitrarily small, the monitoring argument would give \eqref{eq:T}. Under the supposition that \eqref{eq:T} fails, the minimum cost at the root exceeds every terminal cost.

\paragraph{When can mixing lower the cost?}
Suppose only player $i$ mixes, choosing between two active successors with probabilities $1-\pi$ and $\pi$. Write $v$ and $w$ for their prices. In this case the sum of the players' conditional variances is $\pi(1-\pi)(v_i-w_i)^2$. The variance of the entire vector of prices is $\pi(1-\pi)\|v-w\|^2$.

Let $h_0$ and $h_1$ denote the two successors. Under the feasibility and label bounds of Proposition~\ref{prop:cost}, the cost inequality \eqref{eq:cost} implies, for some $b>0$,
\begin{align*}
 G_h\big((1-\pi)v+\pi w\big)
 &\le (1-\pi)G_{h_0}(v)+\pi G_{h_1}(w)\\
 &\quad+\pi(1-\pi)\big((v_i-w_i)^2-b\|v-w\|^2\big).
\end{align*}
If the two promises pay $i$ the same amount but pay someone else different amounts, mixing strictly reduces the cost relative to the average successor cost. This observation limits which prices can be available at histories where even the least expensive promise is costly.

\paragraph{When does a player's guarantee bind?}
I select histories at which the minimum cost approaches its supremum and the minimizing prices approach a common vector $p$. By bounding exit probabilities under suitable one-period equilibria, Appendix~\ref{sec:stable} shows that the players can stay near these histories forever with positive probability. It selects a class in which play can move between neighborhoods of different histories.

At an active history $h$ I select player $i$'s price in $[B_i(h)-\eta,1]$ for a small $\eta>0$. At the lower bound, a higher label tomorrow would make the same promise infeasible. Could an opponent lower the label instead? Appendix~\ref{sec:initial} chooses actions that keep the label constant on the limiting support and prevent any one opponent from lowering it in expectation. I say that these actions \emph{protect} player $i$.

\paragraph{Which promises can change together?}
Starting at the minimum, I gradually raise the cost bound. I follow the set of prices that can be reached from $p$ along a path of prices within that bound. This set may reach a player's lower bound or meet a second component of cheaper prices. In the first case I restrict attention to histories and actions that protect the player. In the second I have to determine which action profiles can be assigned prices in the new component.

When two components meet, I select a rectangle of action profiles in which at most one player has several actions. I call that player, if there is one, the \emph{controller}. If he prefers the new side, moving the price of just one action to that side gives him an incentive to choose it. If he prefers the old side, leaving even one action there gives him an incentive to stay. In that case I move the prices of all his actions in the rectangle together. These changes affect the price table used to compute the equilibrium index. They leave the controller's prescribed probabilities unchanged.

Why track the index of the equilibria with payoffs in the new component? If their index is nonzero, at least one such equilibrium exists. This remains true under small price changes as long as the group stays isolated. Appendix~\ref{sec:transfer} shows how the index changes. Appendices~\ref{sec:select} and~\ref{sec:actions} select a common price on the new side and actions that sustain it.

\paragraph{Why keep track of an unused action?}
Suppose the controller initially uses two actions and later takes only the first. Changing the payment after the second leaves his expected payment unchanged. Yet the gain from switching to the second depends directly on that payment. I retain the earlier promise in the box of feasible prices at its own successor, together with the prices connected to it at the cost already reached.

This distinction matters when I return to the earlier promises. If the second action obstructs the return, the connection in its successor box identifies another component to visit first. Appendices~\ref{sec:cross} and~\ref{sec:geometry} establish this implication even when the probability of the second action tends to zero. Restrictions on actual choices remain in force throughout. Equality of labels on an earlier class is recovered when the construction returns to that class.

\paragraph{Why does the argument end?}
At each merger I add a price to a list. Although the construction uses different trees, I show that the prices on the list can be separated from one another in a single box on one tree. Each requires a distinct local minimum of the same cost function, and the number of local minima is uniformly bounded. Appendix~\ref{sec:induction} uses this bound to end the construction with every player protected. At that point the players have a positive probability of staying at active histories forever with
\[
 M^B(H_t,\sigma(H_t))\le B(H_t)+\rho\ind .
\]
The players can reach the starting history of this event with positive probability by choosing the prescribed actions along its finite prefix. Every chance edge on the prefix has positive probability. Appendix~\ref{sec:fold} shows why the event still has positive probability on the original tree. This contradicts \eqref{eq:B} and proves \eqref{eq:T}.

\section{Conclusion}

In the opening example a player wins by deviating forever and loses after every finite deviation. Why, then, does a finite plan suffice? At a true terminal the plan credits each player with his best-response value against the selected continuation strategies. This already accounts for deviations of any length. At an artificial leaf the players punish the player named by a public rule. If the probability of reaching an artificial leaf under the plan is $q$, the probability of reaching one and punishing the wrong player is at most $2\sqrt q$ under any unilateral deviation.

Theorem~\ref{thm:main} concerns incentives at the start of play. A punishment may ask the opponents to act against their own interests once the relevant history is reached. In the two-player game of \citet[Example~6]{FKMS}, for all sufficiently small $\varepsilon>0$, no profile is an $\varepsilon$-equilibrium in every subgame.

The theorem also fixes the payoff criterion. For example, it applies to the lower limit of realized average rewards. A uniform equilibrium would have to control deviations simultaneously for all sufficiently long finite horizons.

\clearpage
\begingroup
\setstretch{1.04}\footnotesize
\setlength{\bibsep}{3pt plus .5pt}
\phantomsection

\endgroup

\clearpage
\appendix
\setstretch{1.12}\small
\counterwithin{proposition}{section}
\counterwithin{lemma}{section}
\counterwithin{corollary}{section}
\counterwithin{equation}{section}
\setlength{\jot}{4pt}

\section*{Guide to the Appendices}
\addcontentsline{toc}{section}{Guide to the Appendices}
\begingroup\setstretch{1.04}\footnotesize

\noindent Appendix~\ref{sec:monitorproof} completes the reduction to \eqref{eq:T}. Appendices~\ref{sec:cost}--\ref{sec:induction} prove \eqref{eq:T} by contradiction. Three objects play different roles. One table of continuation payoffs determines the equilibrium index. Other payoffs test deviations. A distribution over action profiles determines how the players actually play. Even an action assigned probability zero can matter for the first two calculations.

\medskip
\noindent\hyperref[sec:monitorproof]{\textbf{A. Monitoring deviations}}\dotfill\pageref{sec:monitorproof}\par
I prove the identification, payoff and minmax bounds on a public tree.

\medskip
\noindent\hyperref[sec:cost]{\textbf{B. The cost of a continuation payoff}}\dotfill\pageref{sec:cost}\par
I derive the cost inequality and bound the number of local minima.

\medskip
\noindent\hyperref[sec:stable]{\textbf{C. Communication on the tree}}\dotfill\pageref{sec:stable}\par
I find histories at which the same prices are available at the same cost.

\medskip
\noindent\hyperref[sec:initial]{\textbf{D. Selecting actions before the first merger}}\dotfill\pageref{sec:initial}\par
I choose actions that protect players whose guarantees bind.

\medskip
\noindent\hyperref[sec:fold]{\textbf{E. Public draws at a merger}}\dotfill\pageref{sec:fold}\par
I include the first exceptional outcome in the continuation price.
\par\medskip
\noindent\hyperref[sec:transfer]{\textbf{F. Moving to a second component}}\dotfill\pageref{sec:transfer}\par
I determine when one continuation can change and when several must change together.

\medskip
\noindent\hyperref[sec:select]{\textbf{G. Choosing a common price on the new side}}\dotfill\pageref{sec:select}\par
I select the new price even when the difference in costs tends to zero.

\medskip
\noindent\hyperref[sec:actions]{\textbf{H. Actions in a new component}}\dotfill\pageref{sec:actions}\par
I distinguish the prices used to test deviations from the actions players take.

\medskip
\noindent\hyperref[sec:cross]{\textbf{I. Following an unused action across a change of trees}}\dotfill\pageref{sec:cross}\par
I track the promises available after a player stops taking an action.

\medskip
\noindent\hyperref[sec:geometry]{\textbf{J. Geometry at the upper level}}\dotfill\pageref{sec:geometry}\par
I show how to restore the earlier promises when several components meet.

\medskip
\noindent\hyperref[sec:induction]{\textbf{K. Finite induction}}\dotfill\pageref{sec:induction}\par
I bound the number of moves, prove \eqref{eq:T}, and complete the proof of Theorem~\ref{thm:main}.

\medskip
\noindent\textbf{How the induction works.} Proposition~\ref{geo:induction} combines two steps. To enter a component I use Appendices~\ref{sec:transfer}--\ref{sec:actions}. To return, I use Appendices~\ref{sec:cross} and~\ref{sec:geometry} to check that the earlier deviation tests still apply. Lemma~\ref{geo:motion} describes what happens between mergers.
\endgroup
\clearpage
\section{Monitoring deviations}\label{sec:monitorproof}

\begin{proof}[Proof of Lemma~\ref{lem:alarm}]
I use the weaker, $n$-independent form of the bound in \citet[p.~5]{Cardozo}. Fix a horizon $N$ and ignore later alarms. Put an arbitrary prior on the identity of the deviator and his pure strategy. Write $\alpha_i$ for the probability of $i$, and $Q_i(s)$ and $P(s)$ for the probabilities of a first-alarm prefix $s$ conditional on deviator $i$ and under compliance, respectively. 

Independently draw the two conditional plans for $i$ and $j$ and let $Q_{ij}$ be the resulting law when both use them. Multiplying the action and chance probabilities along $s$ gives $Q_i(s)Q_j(s)=P(s)Q_{ij}(s)$, including when $P(s)=0$. The chance factors on this particular prefix are identical under all four laws, even when the transition probabilities depend on actions. For $v_i=\alpha_iQ_i(s)$ the squared error mass of naming a most likely player is at most $\sum_{i\ne j}v_iv_j$. Thus Cauchy--Schwarz and disjointness of first alarms bound total Bayes error by
\[
 \left(\sum_s P(s)\sum_{i\ne j}\alpha_i\alpha_j\sum_{s'}Q_{ij}(s')\right)^{1/2}\le\sqrt p .
\]
The finite minimax theorem gives a randomized rule with this bound uniformly over deviations. Name a player to whom the rule assigns maximal probability. Whenever this choice errs, the randomized rule errs with probability at least one half. Take a subsequence of the deterministic rules stabilizing at each finite prefix. Apply the bound through each fixed horizon and then let that horizon increase.
\end{proof}

\begin{proof}[Proof of Lemma~\ref{lem:monitor}]
Choose a compact set $K$ of probability exceeding $1-\xi$ on which $Y_i(H_t)\to f_i$ for every player, using martingale convergence and inner regularity. At a decision node before the first bad history, let $\pi_i(h,d)$ be the probability of a bad successor when $i$ takes $d$ and his opponents use $\sigma_{-i}(h)$. This defines the hazard even for $d$ outside the support of $\sigma_i(h)$. At a chance node each player has a single vacuous action for purposes of monitoring, and the hazard is the probability of a bad successor under the given draw.

At the end of a period raise an alarm upon reaching a bad history, leaving the prefixes of $K$, or observing an action outside the prescribed support. Also raise an alarm when, for some player, the running sum of the $r_{it}$ reaches $a$ or the sum of the corresponding $\pi_i$ reaches $c$. Include the last step. 

Under compliance the expected sum of each player's hazards through first entry is at most $p$. The martingale maximal inequality and Markov's inequality bound the alarm probability by $R+\xi$. Name the player by Lemma~\ref{lem:alarm} and punish to within $\xi$ of his minmax value.

Fix a deviator $i$. Say that he triggers the alarm if he plays outside his support or either of his running sums reaches its threshold. The history and his current action determine whether he triggers the alarm. If he does, it sounds at every successor, regardless of his opponents' current actions. Under a hypothetical correct punishment the expected continuation is at most $Y_i(h)+\gamma+\xi$. Freeze the tracked process $Y_i$ just before this step. At any other alarm freeze it just after the step. On good successors $m_i\le Y_i+\gamma$. The probability of reaching a bad successor on steps where $i$ did not trigger is at most $c$, by summing the conditional hazards on those steps.

Indeed, let $C_t$ be the event that monitoring continues at the start of period $t+1$ and $D_t$ the event that $i$ himself triggers in the sense above. Under the deviation the frozen process satisfies
\[
 \Exp\widetilde Y_{i,N}-Y_i(\varnothing)
 =\Exp\sum_{t<N}\ind_{C_t\setminus D_t}r_{it}\le a.
\]
The indicator is measurable given the history and his draw. Without an alarm the play belongs to $K$ by closedness. Bounded convergence and the single error allowance for a wrong punishment bound his payoff by $Y_i(\varnothing)+a+c+\gamma+\xi+2\sqrt{R+\xi}$. Compliance loses at most $R+\xi$. Let $\xi$ decrease to zero.
\end{proof}

\begin{lemma}[Minmax labels on a public tree]\label{lem:publicMartin}
At any history $g$ and any $0<w<m_i(g)$ there is a function $d$ on the continuations of $g$ taking values in $[0,1]$, with $d(g)=w$, $d(h)\le\inf_{x_{-i}} M_i^d(h,x)$ and $\limsup_t d(H_t)\le f_i$ on every branch.
\end{lemma}
\begin{proof}
I give the argument of \citet{AFPS,AFPSreg} with the operator at a draw made explicit. For a vector $r$ indexed by the children let $T_hr$ be its one-period minmax for $i$ at a decision node and its expectation at a chance node. Both operators are monotone, commute with addition of constants and are 1-Lipschitz in the maximum norm.

In an auxiliary perfect-information game the current claim starts at $w$. With claim $v>0$ at $h$, player I offers a rational vector $r\in[0,1]^{\#\{\text{children}\}}$ with $T_hr\ge v$. Player II selects a child $a$ with $r_a>0$. Continue there with claim $r_a$. The all-ones offer is legal. Player I wins if the upper limit of the claims is at most the realized payoff. The game has countably many moves and a Borel winning set, hence is determined by \citet{Martin}.

Suppose II can win. At each position consistent with this strategy let $u_a$ be the infimum of $r_a$ over legal offers to which II replies $a$, with empty infimum one. Then $T_hu\le v$. Otherwise for sufficiently small $\lambda>0$ round $(u-\lambda\ind)_+$ down to a sufficiently fine rational grid. The offer is still legal but each positive coordinate is strictly below its infimum.

Starting at $g$, associate one auxiliary position to each history recursively. For every selectable child of a position at depth $t$ choose an offer inducing that reply with claim at most $u_a+e_t$, where $e_t>0$ and $\sum_t e_t<m_i(g)-w$. Follow that offer and reply to associate the next position. At an unselectable child and forever after assign claim one. At decision nodes associated with an auxiliary position let the opponents play a minimizing product for $T_hu$, and elsewhere let them play arbitrarily. At draws use nature's law. Under any response the next expected claim is at most the current one plus $e_t$. Hence the claims plus the remaining error budgets form a bounded supermartingale. Their limit dominates $f_i$ almost surely, by II's winning condition on every branch that stays in the auxiliary game and by the payoff bound elsewhere. This contradicts the minmax at $g$. A winning strategy of I gives $d$ by assigning its offered claims to the children and filling the descendants of zero claims with zeros.
\end{proof}

\section{The cost of a continuation payoff}\label{sec:cost}
Suppose a tree violates \eqref{eq:T}. Replace $B,z$ by $1/4+B/2,1/4+z/2$ and halve $\rho$. A vanishing cost after this change would give one before it. Indeed, cap artificial payments at $3/4$, losing at most $q/4$ for each compliant player and weakly decreasing best responses, then undo the affine change. Write $\Delta>0$ for the infimum in the rescaled tree. Fix a sufficiently small $0<\tau<\min\{1/100,\rho/4\}$ and $0<\eta<\tau/8$. Put $Q_h=[B(h)-\eta\ind,\ind]$ at active nodes. A terminal admits only $z$.

At a decision node use a product action $x$. At a chance node use $x$ for the fixed law of its children. For successor prices $w_a$, put $u=\Exp_x w_a$, $s=\Prb_x(\text{terminal})$ and
\[
 L(x,w)=\sum_i\Var_{x_i}\big(\Exp_{x_{-i}}w_{a,i}\big),\qquad
 T(x,w)=s+\Exp_x\|w_a-u\|^2 .
\]
The first quantity measures the variation in a player's own continuation payoff that his own action predicts. It vanishes at every Nash equilibrium of the one-period game with payments $w_a$. At a chance node set $L=0$ and include all randomness in $T$.

\begin{proposition}[Cost inequality]\label{prop:cost}
There are finitely many nonnegative weights $P_\ell$ summing to one on $\widehat Q=[-2,3]^n$, vectors $U_h\in[0,1]^d$, and costs at active nodes of the form
\[
 G_h(q)=\sum_\ell P_\ell(q)U_{h\ell}+2\xi\|q\|^2+A(q)+\varphi(q),
 \qquad A(q)=C_*\sum_i(q_i-4/5)_+^4 .
\]
At a terminal use $2\xi(1+\|z\|^2)+\varphi(z)$. The root minimum exceeds every terminal cost by a uniform margin. All active box minima are below one and all prices in $\widehat Q$ with some coordinate at least $19/20$ cost more than two. At a decision node put $D_a(q)=\sum_\ell P_\ell(q)|U_{ha,\ell}-U_{h\ell}|$ on active edges and zero on terminal edges. At chance nodes put $D_a=0$. For some $b,a_0>0$,
\begin{equation}\label{eq:cost}
 G_h(u)+bT(x,w)+a_0\Exp_xD_a(u)\le \Exp_xG_{ha}(w_a)+L(x,w).
\end{equation}
In fact we can use $L/2$ in this inequality. At chance nodes there is the further bound
\begin{equation}\label{eq:chancecost}
 G_h(u)+b\big(T+\Exp_x|G_{ha}(w_a)-G_h(u)|^2\big)
 \le\Exp_xG_{ha}(w_a).
\end{equation}
It suffices that $w_a\in\widehat Q$, $w_a\ge B(ha)-4\tau\ind$ on active edges, $w_a=z$ on terminal edges, and $M^B(h,x)\le u+4\tau\ind$. The weights are $C^2$, polynomial on a finite grid, and their first two derivatives vanish wherever their value is zero. One may choose any common smooth $\varphi$ sufficiently small in $C^2$.
\end{proposition}

\begin{proof}
\emph{A relaxed problem.}
Allow leaf payments in $[-4,5]^n$, within $10\tau$ of true payments in maximum norm and at least $B-10\tau\ind$ at artificial leaves. Require $M^B\le Y+10\tau\ind$ at every positive-probability continuing history, where $Y$ is the conditional compliant payment. At $h$, minimize the probability of artificial termination plus the expected sum of $L$ over finite plans promising $Y(h)=u$. Take the infimum capped at one, with value one for an empty set. Call it $W_h(u)$ and extend terminal costs by zero. For a fixed finite tree the parameter set is compact. Multiply the positive part of each constraint violation by the reach probability. The resulting constraints are closed, and projecting compact sublevel sets and taking a countable infimum gives Borel measurability.

For a feasible plan write $q$ for its artificial probability and $V$ for its expected sum of $L$. Stop also after an off-support action or when a player's cumulative $r_i$ reaches $a>0$, with $r_i$ computed from the plan's $Y$. Pay $B$ at all stopped leaves, including $z=B$ at true terminals. The new artificial probability is at most $q+V/a^2$. A compliant player loses at most $10\tau+9(q+V/a^2)$. On a step triggered by the deviator all successor payments are $B$, with conditional expectation at most $Y_i+10\tau$. At other stops the same bound at the successor follows from the leaf restrictions or \eqref{eq:A} and the continuing constraint. The freezing argument in Lemma~\ref{lem:monitor} gives
\[
 \Delta\le(1+9n)(q+V/a^2)+n(a+20\tau).
\]
Choose $a$ and then $\tau$ small. Thus $W_\varnothing\ge c_0>0$ uniformly. Fix $\xi<c_0/(100(n+1))$.

\emph{Translation and averaging.}
Convolve each $W_h$ with a smooth probability density supported in the maximum-norm $\tau$-ball, obtaining uniformly Lipschitz $W_h^0$. Write $d_a=w_a-u$. For $\|t-u\|_\infty\le\tau$,
\begin{equation}\label{eq:translate}
 W_h^0(t)\le \Exp_x W_{ha}^0(t+d_a)+L(x,w).
\end{equation}
For each convolution shift $v$, attach approximate plans at $t+v+d_a$. The common shift from $w_a$ is at most $2\tau$. The relaxed constraints hold, and $L$ is unchanged. A child of cost one may be truncated immediately. Integration proves the assertion.

\emph{A convex change before discretization.}
Put $V_h(t)=F(W_h^0(t))$ with $F(y)=(y+y^2)/6$. Since $1/6\le F'\le1/2$ on $[0,1]$, the tangent inequality with its exact quadratic remainder gives
\begin{equation}\label{eq:curved}
\begin{split}
 \Exp_x V_{ha}(t+d_a)-V_h(t)
 &\ge -L/2\\
 &\quad+\tfrac16\Exp_x|W_{ha}^0(t+d_a)-W_h^0(t)|^2.
\end{split}
\end{equation}
I retain the last term at a draw. At a decision node I use a different estimate as well.

Let $\Delta_a(t)=V_{ha}(t)-V_h(t)$ and let $J$ consist of terminals and successors with some $B_i(ha)>u_i+6\tau$. For every product $x'$ sufficiently close to $x$,
$\Exp_{x'}\Delta_a(t)\ge-C\Prb_{x'}(J)$.
First compare the untransformed functions. Quote $t$ outside $J$ and $B(ha)$ on $J$, then add the convolution shift. The change in mean and the resulting $L$ are $O(\Prb_{x'}(J))$. For small probability the relaxed inequalities have slack, and Lipschitz continuity gives the claim. Boundedness covers larger probabilities. The tangent inequality for $F$ gives the same bound for $V$. Here $x'$ varies only at a decision node. At a draw the comparison with the given law still holds. All constants are uniform over histories. At a decision node the following stronger estimate holds.
\begin{equation}\label{eq:inverse}
 \Exp_x\Delta_a(t)\ge a_1\Exp_x|\Delta_a(t)|-C'\Prb_x(J),\qquad a_1>0.
\end{equation}
To prove it, fix a small $\chi>0$ and replace each marginal by $(1-\chi)x_i+\chi\delta_{e_i}$. The expectation of $\Delta_a+C\ind_J$ as a function of $e$ is nonnegative. The averaging operator for coordinate $i$ is $\chi\,\mathrm{Id}+(1-\chi)E_i$, where $E_i$ integrates that coordinate under $x_i$. Its inverse $\chi^{-1}(\mathrm{Id}-(1-\chi)E_i)$ has $L^1(x)$ norm at most $2/\chi$. The operators preserve means. Applying all inverses proves \eqref{eq:inverse}. Also $\Prb_x(J)\le C T$ since each active edge in $J$ has $\|d_a\|_\infty>2\tau$.

\emph{A finite kernel.}
Choose a nonnegative smooth $\zeta$ supported in the maximum-norm $\tau/2$-ball with $\int\zeta^2=1$. At lattice points $p_\ell=r\ell$ take tensor-product centered quintic cardinal spline weights $P_\ell(u)$ with mesh $r$, retaining all supports meeting a fixed small neighborhood of $\widehat Q$. Set
\[
 K(u,t)=\sum_\ell P_\ell(u)\zeta^2(t-p_\ell),\qquad
 U_{h\ell}=\int\zeta^2(t-p_\ell)V_h(t)\,dt,\qquad F_h=\sum_\ell P_\ell U_{h\ell}.
\]
For small $r$ the kernel is supported on $\|t-u\|_\infty\le\tau$. Uniformly,
\begin{align}
 \|K-\zeta^2(t-u)\|_{C^2}&\le Cr,\qquad
 |\nabla_u K|\le C\sqrt K,\qquad
 |(\nabla_u+\nabla_t)K|\le Cr\sqrt K. \label{eq:kernel}
\end{align}
Here is a verification. The univariate spline is the sixfold convolution of the uniform density on $[-1/2,1/2]$. Its Fourier transform has a zero of order six at every nonzero integer in the cycles convention. Hence its periodized moments through order two are constant, by differentiating the transform. The weights reproduce affine functions and reproduce a quadratic up to a constant of order $r^2$. Expanding to second order at the evaluation point proves the first estimate, since overlap is bounded and derivatives of order $j$ are $O(r^{-j})$. For mixed derivatives first differentiate in $t$.

For a nonnegative smooth function $f$ with bounded Hessian, Taylor's inequality gives $|\nabla f|^2\le 2\|\nabla^2 f\|_\infty f$. In particular $|\nabla P_\ell|\le Cr^{-1}\sqrt{P_\ell}$ and $\sqrt{\zeta}$ is Lipschitz. If $\zeta(t-u)\le C_0r^2$, the neighboring values of $\zeta$ are $O(r^2)$ and their gradients are $O(r)$. Cauchy--Schwarz in the finite sum gives both derivative bounds. For sufficiently large $C_0$ in the other case the neighboring values and $\sqrt K$ are comparable to $\zeta(t-u)$. On this neighborhood $|\nabla^2(\zeta^2)|\le C\zeta(t-u)$. Reproduction of first moments cancels the affine part in the last derivative in \eqref{eq:kernel}, leaving $Cr\zeta(t-u)$. The separate $t$ derivative is bounded by $C\sqrt K$. The spline vanishes to order five at its support boundary, which also proves the asserted derivative properties.

\emph{The estimates at decision nodes.}
Put $D=\Exp_x\int K(u,t)|\Delta_a(t)|\,dt$ and $A_0=\Exp_x F_{ha}(u+d_a)-F_h(u)$. Then $D\ge\Exp_xD_a(u)$. Integrating \eqref{eq:curved} leaves the difference
$K(u+d_a,v)-K(u,v-d_a)$. Its linear term is $(\nabla_u+\nabla_v)K(u,v)\cdot d_a$. The remainder is $O(r\|d_a\|^2)$ because the translation kernel cancels identically. In the linear term the common factor $V_h(v)$ cancels in expectation. Cauchy--Schwarz, $|\Delta_a|\le1$ and \eqref{eq:kernel} give the first of
\[
 A_0\ge-L/2-Cr(\sqrt{DT}+T),\qquad
 A_0\ge a_1D-CT-C\sqrt{DT}.
\]
For the second, integrate \eqref{eq:inverse} and expand $K(u+d_a,t)$ at $u$ using the separate derivative bound. Take a small weight $\omega$ on the second bound, then $r\le\omega$. Absorb $C(r+\omega)\sqrt{DT}$ by $\omega a_1D/2+C'\omega T$. This yields $A_0\ge-L/2-\xi T+a_0\Exp_xD_a$.

\emph{The estimate at draws.}
Keep the kernel and define
\[
 D_2=\Exp_x\int K(u,t)|W^0_{ha}(t+d_a)-W_h^0(t)|^2\,dt .
\]
The linear error in the same change of kernels is at most
$Cr\sqrt{T(D_2+T)}$. Indeed the squared difference of the unshifted $V$'s integrated against $K$ has expectation at most $C(D_2+T)$ by the uniform Lipschitz bound. Apply Cauchy--Schwarz to $\sqrt K\,|\Delta_a|$ and $\|d_a\|$ over the common bounded integration domain. Thus \eqref{eq:curved} gives
\[
 A_0\ge D_2/6-Cr\big(\sqrt{TD_2}+T\big)\ge D_2/12-\xi T
\]
for sufficiently small $r$. Also $\Exp|F_{ha}(w_a)-F_h(u)|^2\le C(D_2+T)$ by Jensen's inequality and uniform Lipschitz continuity of the kernels in $L^1$.

Adding the quadratic and the terminal premium adds exactly $2\xi T$ in both cases. The convex term $A$ adds a nonnegative amount, since $A(z)=0$ at terminals. Take $C_*$ large enough for the asserted upper exclusion. The price $(4/5)\ind$ is feasible at every active history and has cost below one. Taylor's formula absorbs a sufficiently small common perturbation. All added terms have bounded first derivatives on the working box, with an extra bounded jump at a terminal. At a draw their mean squared differences are therefore $O(T)$. Reducing $b$ proves \eqref{eq:chancecost}. Finally $F_\varnothing\ge c_0/6$ in the notation for the kernel average, giving the strict terminal gap.
\end{proof}

\subsection{A uniform bound on the number of minima}
Different histories have different feasible boxes. Counting minima for a single cost would therefore leave open the possibility of arbitrarily long sequences of changes of component.

\begin{lemma}[Finite order and common minimizers]\label{lem:rank}
Choose the common $\varphi$ in Proposition~\ref{prop:cost} arbitrarily small. It can be chosen so that the following statements hold.
\begin{enumerate}
\item For every $U\in[0,1]^d$ and every coordinate box in $\widehat Q$, the number of points stationary on their minimal faces is bounded by one integer $M$. This includes all local minima. The same bound holds after any sufficiently small perturbation in the piecewise $C^{N+1}$ norm, for some fixed finite $N$, provided the result is globally $C^2$. Refine the fixed grid at the breakpoints of $A$. I take the maximum of the $C^{N+1}$ norms on its finitely many closed cells.
\item Set $r(\varphi)=\sup_{h\ {\rm active}}\min_{Q_h}G_h$. In the compact closure of the pairs $(B(h),U_h)$, all types attaining the supremum have a common minimizing price $p$. There are common perturbations $\varphi_j\to\varphi$ in any prescribed finite smooth norm and active histories $h_j$ such that every sequence $q_j\in Q_{h_j}$ with $G_{h_j}^{\varphi_j}(q_j)\le r(\varphi_j)$ converges to $p$. Here the superscript denotes the perturbation used in the cost.
\end{enumerate}
\end{lemma}
\begin{proof}
List the monomials $Q_j$ and take $\varphi=\sum_j c_j\omega_jQ_j$ with independent uniform $\omega_j\in[-1,1]$ and positive $c_j$ decreasing fast enough for absolute convergence on each complex compact set and for the required $C^2$ bound. I give the finite-order argument because generic regularity for each separate $U$ would not suffice.

Use $m$ free coordinates, $1\le m\le n$, and write $\mathfrak m=(x_1,\ldots,x_m)$ and $R_k=\mathbb R[x]/\mathfrak m^{k+1}$. For a Taylor polynomial $f$ put
$\mathcal A_k=R_k/(\partial_1 f,\ldots,\partial_m f)$.
If $\dim\mathcal A_k\le k$, then $\mathfrak m^k\mathcal A_k=0$ by the descending chain of powers, since equality at any step implies vanishing. For $l>k$ reduction modulo $\mathfrak m^{k+1}$ gives the same equality at step $k$ in $\mathcal A_l$. Hence $\dim\mathcal A_l=\dim\mathcal A_k$.

Take $D_*=d+2n+1$, $N_0=1$, $N_{j+1}=(N_j+1)^n$, $N=N_{D_*}$. The exceptional condition $\dim\mathcal A_N>N$ implies the analogous condition at each previous order. At level $k$ it is the vanishing of the minors of order $\dim R_k-k$ of the matrix whose columns are the truncated $x^\alpha\partial_i f$. Whatever the polynomial $T$ through order $N_j+1$, the extension $T+\sum_i x_i^{N_j+2}$ avoids the next exceptional condition. In the quotient, replacing $x_i^{N_j+1}$ by $-\partial_i T/(N_j+2)$ reduces degree, so at most $(N_j+1)^m$ monomials span it. Thus at every exceptional jet some next-level minor is a nonzero polynomial of the new coefficients with the earlier coefficients fixed. Differentiate it in the new block to one order short of the first nonzero derivative at the jet. This gives a vanishing equation with nonzero derivative in that block. The resulting $D_*$ equations have triangular full-rank differential in a choice of coordinates. Finitely many such choices cover the exceptional jets by smooth submanifolds of codimension $D_*$.

On each closed grid cell use its polynomial extension plus the common analytic perturbation. At $p$ take the jet of $f(x)=G_U(p+\iota x)-v\cdot x$, with $\iota$ the insertion of the free coordinates. Conditional on the higher coefficients, the coefficients through degree $N+1$ map onto this jet space, since arbitrary polynomials in the translated free coordinates are available. If their number is $b'$, the bad inverse images in the joint variables of these coefficients and $(U,p,v)$ have dimension at most $b'+d+n+m-D_*<b'$. Their projections have measure zero by local Lipschitz charts. Measurability follows by restricting $v$ to compact boxes and projecting the closed rank condition. Fubini and the finitely many cells and coordinate choices show that almost surely all the jets satisfy $\dim\mathcal A_N\le N$.

For uniformity suppose there were arbitrarily small piecewise $C^{N+1}$ perturbations with unboundedly many solutions of a fixed-face gradient equation, allowing the face and gradient value to vary. Pass to a cell and a set of free coordinates with unbounded counts. By compactness take $N+1$ distinct solutions in each group converging to a common $p$, with $U$ and $v$ convergent. Center coordinates at the first solution of the group. Interpolate each component of $x^\alpha(\nabla_{\rm free}\widetilde G-v)$ for $|\alpha|\le N$ at these points by the degree-$N$ Kergin polynomial \citep{Micchelli}
\[
 P_F(y)=F(x_0)+\sum_{j=1}^N\int_{\Delta_j}
 D_{y-x_0}\cdots D_{y-x_{j-1}} F\left(\sum_{i=0}^j t_i x_i\right)dt,
\]
where $\Delta_j$ is the barycentric simplex of volume $1/j!$. Successive applications of the fundamental theorem of calculus in the last two barycentric weights give interpolation. Indeed, replacing the final vertex $v$ of a simplex integral by $u$ changes it by the integral over the simplex with both vertices of the derivative in direction $u-v$. Starting with $F(y)-F(x_0)$ and replacing successive final vertices $y$ gives the formula at each node. Its coefficients are bounded by a constant times the $C^N$ norm independently of node separation. As the nodes coalesce they converge to the degree-$N$ Taylor coefficients. All interpolants vanish at the $N+1$ nodes. Evaluation there has rank $N+1$, by products of affine functions separating one point from each other point. The limiting column rank is at most $\dim R_N-(N+1)$, contradicting the jet bound. This proves a common finite bound on each face, hence on all faces together. Zero-dimensional faces contribute one point each. A local minimum is isolated as a minimizer since nearby equal minima would themselves be local minima.

For the last assertion $r$ is monotone, translation equivariant and $1$-Lipschitz in the uniform norm. By Rademacher's theorem conditional on all but the first $j$ coefficients, and then by countable intersection, almost surely its directional derivatives on polynomials form one linear functional of norm one. Uniform approximation extends the derivative to every continuous direction, since the error of a difference quotient under a change of direction is bounded by the uniform error. Positivity and normalization give a probability measure $\mu$ representing it. For each maximizing type with minimizing set $A_*$, the right and left derivatives of its minimum in direction $f$ are $\min_{A_*}f$ and $\max_{A_*}f$, by compactness. Comparing with $r$ gives
$\min_{A_*}f\le\int f\,d\mu\le\max_{A_*}f$.
Use distance to $A_*$ to see that $\supp\mu\subset A_*$. Fix $p\in\supp\mu$. Choose smooth $\psi_j\ge0$ supported in the $1/j$-ball of $p$ with $\int\psi_j\,d\mu=a_j>0$. For small $t_j>0$,
$r(\varphi-t_j\psi_j)<r(\varphi)-t_ja_j/2$.
At an actual history with original minimum above $r(\varphi)-t_ja_j/4$ all newly affordable prices lie in this ball. Choose $t_j$ also to make the desired smooth norm vanish.
\end{proof}

\paragraph{Changes of cost.}
I allow a common change $G_h\mapsto H(q,G_h(q))$ close to the identity in $C^{N+2,1}$ on a fixed compact neighborhood of all values. Its derivative in the cost argument stays positive. By the chain rule the preceding count holds. To check \eqref{eq:cost} put $P_h=H(q,G_h(q))-G_h(q)$, and let $\delta$ bound the norm of the change. At decision nodes, on active edges
\[
 |P_{ha}(u)-P_h(u)|\le C\delta D_a(u),\qquad
 \|\nabla P_{ha}(u)-\nabla P_h(u)\|^2\le C\delta^2D_a(u).
\]
Use $|\nabla P_\ell|^2\le C P_\ell$. Taylor expansion at $u$ cancels the common linear term, and the terminal error is $O(\delta s)$. The total loss is at most $C\delta(\Exp D_a+T)$. At a draw, expand $H(q,v)-v$ jointly at $(u,G_h(u))$. The price term averages to zero, the value term is at most $\delta$ times the nonnegative mean cost increase in absolute value, and the remainder is bounded by $C\delta(T+\Exp|G_{ha}(w_a)-G_h(u)|^2)$. Hence \eqref{eq:chancecost} holds with a smaller constant, by the Lipschitz bound on $H$. Fix strictly positive lower bounds for $b,a_0$ throughout. For active edges at decision nodes with $D_a(u)\to0$ one also has
\begin{equation}\label{eq:grad}
 \|\nabla G_{ha}(u)-\nabla G_h(u)\|^2=o(1)D_a(u).
\end{equation}
For each positive limiting weight the coefficient difference tends to zero. At a vanishing weight $|\nabla P_\ell|^2/P_\ell\to0$ by the fifth-order boundary zero. Sum over finitely many weights and use the chain rule. On these edges at $D_a(u)=0$ the costs and their first two derivatives coincide. These estimates apply to the total composition of changes on one copy of a tree.

\section{Communication on the tree}\label{sec:stable}
Two histories may have the same labels and continuation prices. Starting from one, play may remain among similar histories forever. Starting from the other, it may leave with probability one. To preserve this distinction I take limits of probabilities computed on the original tree.

Let $\mathcal H$ now include terminal nodes and, when needed, a disjoint union of labeled copies of a tree. Use the compact space $X=\beta\mathcal H$ of ultrafilters on the discrete set $\mathcal H$. Each set $D$ of histories defines the clopen set $\widehat D=\{s:D\in s\}$. These sets form a base. I call the points of $X$ \emph{types}. The finite histories, which I call \emph{actual histories}, are dense in $X$. Each map from $\mathcal H$ to a compact Hausdorff space extends by ultrafilter limits. I use this for successors $s\mapsto sa$, labels, compact price sets with the Hausdorff metric, and bounded real functions. Extend successors arbitrarily at terminals. All neighborhood limits below are valid for nets. Decisions are made at actual histories. The finitely many kinds of row (including binary draws and the different available action sets) give clopen pieces. Order the outcomes of each draw by decreasing probability, breaking ties once and for all. Extend the probabilities by continuity, so the smaller one may be zero in the limit. At a draw a menu either permits the prescribed law or is empty.

Give each history a menu of allowable product actions, possibly empty, and a bounded nonnegative charge $d(h,x)$. A compact set $K$ of active types is \emph{viable} if for each clopen neighborhood $D$ and $\epsilon>0$, from every sufficiently nearby history there is a strategy using the menu until stopping, with probability at least $1-\epsilon$ of continuing forever in $D$ and expected cumulative charge at most $\epsilon$. Leaving $D$ or stopping in finite time counts as failure. The charge includes the last transition.

\begin{lemma}[A communicating class]\label{lem:stable}
Every nonempty viable $K$ contains a nonempty compact viable $E$ with the following properties.
\begin{enumerate}
\item From sufficiently close to $E$ one can reach any open set meeting $E$ before leaving any given neighborhood of $E$, with probability arbitrarily close to one and arbitrarily small expected charge. A finite horizon depending on the starting history suffices.
\item For each neighborhood $O$ of $E$ and $\epsilon>0$ there are neighborhoods $O'$ of $E$ and $D$ of $K$ and a $\delta>0$ such that any allowed strategy starting in $O'$ whose probability of leaving $D$ plus expected accumulated charge is at most $\delta$ has probability at most $\epsilon$ of leaving $O$. This holds through any stopping time, including the stopping history.
\end{enumerate}
In particular, if a limiting allowed action has zero limiting charge and all positive-probability successors in $K$, then at a parent in $E$ these successors lie in $E$.
\end{lemma}
\begin{proof}
Minimize by inclusion among the nonempty compact subsets of $K$ having the second property relative to $K$. Intersections of descending chains work since any open neighborhood of the intersection contains a member. The second property and viability of $K$ give viability of the resulting $E$.

Every function $f:\mathcal H\to[0,1]$ satisfying $f(h)\ge\Exp_x f(ha)-d(h,x)$ near $K$ for all allowed actions is constant on $E$. Put $a=\min_E f$. If the minimizer set is proper, take a clopen neighborhood $O$ of it missing part of $E$. On $E\setminus O$, $f\ge a+2\gamma$ for some $\gamma>0$. For $e>0$ small take a clopen neighborhood $N$ of $E$ on which the inequality holds, $f\ge a-e$, and $f\ge a+\gamma$ outside $O$. By the second property arrange exit probability from $N$ at most $e$ and charge at most $e$. Start near the minimizers with $f\le a+e$. Stop also at first exit from $N$ or $O$, and at a finite horizon. Comparing expectations bounds the probability of leaving $O$ inside $N$ by $4e/\gamma$. Let the horizon increase and $e$ decrease. This gives the second property for the minimizer set, contradicting minimality.

For clopen $T\subset D$ take the supremum of expected reward for reaching $T$ before exiting $D$, with reward one at success, zero otherwise, less accumulated charge. Allow immediate abandonment. The value lies in $[0,1]$ and satisfies the preceding inequality on $D$ by concatenation. Choose $D$ by the second property and shrink the target inside $D$ retaining an intersection with $E$. The value equals one on $E$. Near-optimal play thus has both small failure probability and small charge. The second property controls exit from the prescribed smaller neighborhood. Truncation preserves these bounds up to arbitrarily small error. Finally apply the second property to one step followed by stopping to obtain the successor assertion.
\end{proof}

With zero charge, I call a viable class $E$ \emph{stable} if for each clopen neighborhood $D$ of $E$ and each $\epsilon>0$ there is a neighborhood of $E$ from which
\[
 \Prb\{H_t\notin D\text{ for some finite }t\le T\}\le\epsilon
\]
for every stopping time $T$, possibly infinite, and every strategy using the menus up to $T$. The bound includes the stopping history. A class selected by Lemma~\ref{lem:stable} inside a stable set is itself stable.

\begin{lemma}[Common costs]\label{lem:common}
Suppose allowed actions satisfy $M^B\le \ell+\tau\ind/2$ and prices and transformations are carried along the same tree. On a communicating class $E$ as above, $B\le \ell+\tau\ind/2$. For $q\in[\ell-\tau\ind/2,\ind]$ the cost $G_s(q)$ is common to $s\in E$, as are its first two derivatives. Before the change of coordinates in Appendix~\ref{sec:fold}, all coefficients with $P_\ell(q)>0$ coincide as well.
\end{lemma}
\begin{proof}
The label bound follows from viability and \eqref{eq:A}. Work near the class where $B\le\ell+\tau\ind$. In a finite attempt to reach a neighborhood of $t\in E$ from near $s\in E$, quote $q$ inside and the successor label outside. If the conditional exit probability is $v$, the mean differs from $q$ by $O(v)$ and $L=O(v)$. For small $v$ the relaxed bounds of Proposition~\ref{prop:cost} hold. For larger $v$ increase the constant. With a bounded extension at terminals this gives
\[
 G_h(q)\le \Exp_x G_{ha}(q)+Cv.
\]
The expected sum of the hazards through the attempt is at most the failure probability. Summing and shrinking neighborhoods gives $G_s(q)\le G_t(q)$. Reverse the roles. The same argument works on a small enlargement of the indicated price region by the slack in the bounds. Differentiation gives the derivative assertion.

For the coefficient assertion take any $\ell'$ with $P_{\ell'}(q)>0$. On the support of $\zeta^2(t-p_{\ell'})$ one has $\|t-q\|_\infty\le\tau$. The fixed-price comparison preceding \eqref{eq:inverse}, with $t$ inside and successor labels outside, gives $V_h(t)\le\Exp_x V_{ha}(t)+Cv$ at both kinds of node. Integrate and sum in both directions. A common transformation coordinate is constant on a communicating class, since it is constant along every edge and continuous on the compactification.
\end{proof}

\subsection{The first class}
Use the last assertion of Lemma~\ref{lem:rank}. Index the perturbed trees by $j$, let $r_j$ be their suprema of minimum cost, $r_j\to m$, and write
\[
 \mathcal A_j(h)=\{q\in Q_h:G^j_h(q)\le r_j\},\qquad
 J_j(h)=\min_{q\in\mathcal A_j(h)}(G_h^j(q)-\alpha\|q-p\|^2).
\]
At terminals use the sole price. Fix $0<\alpha<b/4$. Each successor chooses a minimizer $q_a$ for $J_j$. At a decision node take a Nash equilibrium of the one-period game with these payments. At a draw use the given law. It has $L=0$ and $M^B\le u+\eta\ind$ by feasibility and, where applicable, best response, hence $u\in Q_h$ by \eqref{eq:A}. Inequality \eqref{eq:cost} gives $u\in\mathcal A_j(h)$ and
\begin{equation}\label{eq:J}
 J_j(h)+(b-\alpha)\Exp_x\|q_a-u\|^2+bs\le\Exp_xJ_j(ha).
\end{equation}
The compact set $K=\{1/j=0,\ J=m\}$ is nonempty by the concentrating histories. At every affordable price,
\begin{equation}\label{eq:lock}
 \alpha\|q-p\|^2+r_j-G_h^j(q)\le r_j-J_j(h).
\end{equation}
Thus $K$ is independent of the fixed positive $\alpha$. Near $K$ all affordable prices approach $p$ and costs approach $m$. At $K$, $p$ minimizes each limiting cost on its own box, since a global minimizer is affordable. Terminal costs have a uniform gap. The nonnegative supermartingale $r_j-J_j$ and compactness imply viability of $K$ with the menu $M^B\le p+\tau\ind/2$, stopping before any violation. Indeed every neighborhood contains a set given by sufficiently small $1/j$ and $r_j-J_j$, and \eqref{eq:lock} bounds $u$ there.

Take $E_0$ by Lemma~\ref{lem:stable}. Call a cell internal if its successor is in $E_0$. At each limiting decision row in $E_0$, for $M^B(x)\le p+\tau\ind/4$,
\begin{equation}\label{eq:thin}
 \Prb_x(sa\notin E_0)\le C\Prb_x(sa\notin K).
\end{equation}
To see this, split each marginal into a convex combination of nearby marginals all of whose positive masses are at least $\chi$. Round to adjacent multiples of $\chi=1/N'$ while preserving the sum. Such a split exists because the polytope between the adjacent integer bounds with fixed integer sum has integral vertices. Use independent splits, choosing $N'$ large enough to preserve the strict menu bound. For each product in the split the one-step conclusion of Lemma~\ref{lem:stable} gives either no exit from $E_0$ or probability at least $\chi^n$ of leaving $K$. Average. This argument also applies with any fixed strict slack below the menu bound.

At a draw in $E_0$, \eqref{eq:J} puts every positive limiting successor in $K$. The menu bound has slack and the one-step assertion of Lemma~\ref{lem:stable} puts those successors in $E_0$. The same argument applies to each subsequent restriction before a merger. In fact, if the parent label is maximal for a newly fixed coordinate, all positive successors in the preceding class have that label by \eqref{eq:A}. The associated charge is zero. At a renewal all successor labels on the preceding class are bounded by the current thresholds plus $\eta\ind$, giving the required strict menu slack. These statements concern the limiting law only.

\section{Selecting actions before the first merger}\label{sec:initial}
The row arguments involving action comparisons and equilibrium indices in this appendix concern decision nodes. A \emph{row} comprises a parent, its successors, labels, costs and a specified table of successor prices. In a limiting row write $B'_a=B(ha)$, $G=G_h$, $G_a=G_{ha}$. I suppress the copy index when no ambiguity arises. At a common price $z$ assume all cells in a set $I_0$ can quote $z$, with $G_a(z)=G(z)$ there. Use feasible prices $w_a$ elsewhere. Put $g=\nabla G(z)$ and
\[
 k_a=G(z)-G_a(w_a)+b\big(\ind_{\rm terminal}+\|w_a-z\|^2\big)+a_0D_a(z).
\]
For the first class $z=p$, $I_0=\{a:sa\in E_0\}$, and $w_a$ are the limits of the selected $J_j$ prices. Then $k_a\ge0$ outside $I_0$ and $k_a>0$ outside $K$ by \eqref{eq:lock}. Lemma~\ref{lem:common} applies on the internal cells.

\begin{lemma}[Rare changes and first contact]\label{lem:contact}
Let $x$ be supported on internal cells, with $M^B(x)\le z+2\tau\ind$. Change the actions of a nonempty set $J$ of players to specified pure actions. Suppose the probability $\theta$ of reaching an external cell is positive, and every proper subset of the changes stays internal. Conditional on exit let $d=\Exp_*w_a-z$. Then
\begin{equation}\label{eq:rare}
 g\cdot d+\Exp_* k_a\le
 \begin{cases}\theta d_i^2&J=\{i\},\\0&|J|\ge2.\end{cases}
\end{equation}
For a single change by $i$, if all other coordinates contribute nonnegatively to $g\cdot d$ and $\Exp_* k_a>0$, the conditional outside price to $i$ differs from $z_i$.
\end{lemma}
\begin{proof}
Independently implement each change with probability $t$. Exit has probability $Q=\theta t^{|J|}$ and the mean is $z+Qd$. The variance is $Q\Exp_*\|w_a-z\|^2-Q^2\|d\|^2$. With two or more changes the conditional probability of exit given any one supported action is $O(t)$, since at least one other change is needed. The mean of these conditional probabilities is $Q$, so $L=O(tQ)$. With one change, its action was outside the support and its own contribution to $L$ is $t(1-t)\theta^2d_i^2$, with others contributing $O(tQ)$. Drop internal nonnegative coefficient terms in \eqref{eq:cost}, divide by $Q$ and let $t$ decrease to zero.

In the first class I use a narrower neighborhood whenever strict positivity is needed. Fix $\eta<\eta''<\tau/4$ and start at $M^B(x)\le p+\eta''\ind$. For all sufficiently small $t$ the perturbed product satisfies $M^B\le p+\tau\ind/4$. By \eqref{eq:thin}, conditional on leaving $E_0$ it leaves $K$ with probability at least $1/C$. Thus $\Exp_*k_a>0$, even when some external cells quote $p$ at cost $m$. The wider hypothesis in this lemma suffices for \eqref{eq:rare} alone. This minimal-change argument is related to \citet[Lemma~6]{Moustakas}.
\end{proof}

\begin{lemma}[Signals]\label{lem:signal}
Let $x$ be a product distribution supported on internal cells, with
$M^B(h,x)\le z+2\tau\ind$. Enlarge the support of player $j$ to
include two distinct actions. Suppose every cell of the resulting
product is active, admits the common price $z$ in its successor
box, and has the same cost, gradient and Hessian at $z$ as the
parent. Then
\[
 v^\top\nabla^2G(z)v\ge 2b\|v\|^2\qquad(v_j=0).
\]
If two players can each use two distinct actions and the same
conditions hold on their jointly enlarged product, the inequality
holds for every $v$.
\end{lemma}
\begin{proof}
Give the indicated actions positive probability by changing the
marginals arbitrarily little. Continuity leaves the label bound
in \eqref{eq:cost} slack. In the one-player case let $S$ be the
indicator of one of $j$'s actions less its probability. In the
two-player case let $S$ be the product of the two centered
indicators. In either case $\Exp S=0$ and $\Exp S^2>0$.

At cell $a$ quote $z+\epsilon S(a)v$. The mean price is $z$.
For one player, $v_j=0$ and independence imply $L=0$. For two
players, $\Exp[S\mid a_i]=0$ for every $i$, so $L=0$ for every $v$.
The relaxed bounds permit these quotes for small $\epsilon$ even
when $z$ lies on a face of a successor box. Drop the nonnegative
discrepancy term in \eqref{eq:cost} and expand the successor costs
at $z$. The common linear term averages to zero, leaving
\[
 b\epsilon^2\Exp[S^2]\|v\|^2
 \le \tfrac12\epsilon^2\Exp[S^2]\,v^\top\nabla^2G(z)v
       +o(\epsilon^2).
\]
Divide by $\epsilon^2\Exp[S^2]$ and let $\epsilon$ tend to zero.
\end{proof}

\begin{lemma}[Two public outcomes]\label{lem:drawsignal}
Let a draw on a communicating class have limiting probabilities $1-\lambda,\lambda$ with $0<\lambda\le1/2$. Suppose both successors are in the class, the costs agree near $z$, and the constant quote $z$ has strict slack in the relaxed inequalities of Proposition~\ref{prop:cost}. Then $\nabla^2G(z)\succeq2b\,\mathrm{Id}$.
\end{lemma}
\begin{proof}
Quote $z+\lambda tv$ and $z-(1-\lambda)tv$. The mean remains $z$. In \eqref{eq:chancecost} the variance term is $b\lambda(1-\lambda)t^2\|v\|^2$. The mean cost increase equals $\lambda(1-\lambda)t^2 v^\top\nabla^2G(z)v/2+o(t^2)$. Divide and pass to the limit.
\end{proof}

In particular this test applies at the initial price $p$ on $E_0$, and at the first merger price on the class retained there. At these two points the successor labels are bounded by the respective prices plus $\eta\ind$ and Lemma~\ref{lem:common} applies.

\paragraph{Index convention.}
For a continuous vector of pure-action scores $S(x)$ let $\Pi$ project onto the product of simplexes and set $F(v)=\Pi(\Pi v+S(\Pi v))$. At a fixed point each player assigns positive probability only to actions with maximal score. The index of an isolated compact part of the fixed points is the Brouwer degree of $\mathrm{Id}-F$ on an isolating neighborhood. The total index is one by deformation to a constant in the product. A relatively open and closed part of a compact fixed-point graph has constant index along a homotopy, by local isolation, additivity and homotopy invariance.

At the first class every limiting equilibrium pays a single cell price. Indeed, equilibrium implies feasibility of the mean, and the parent minimum $m$ equals the upper bound on child costs, so \eqref{eq:cost} forces zero variance and no termination. The equilibria paying $p$ are isolated as a group and internal by \eqref{eq:thin}. All equilibria of the approximating rows have mean in $\mathcal A_j(h)$, so \eqref{eq:lock} puts them in this isolating neighborhood eventually. The group has index one.

\subsection{A binding guarantee}
For a coordinate with $B_i=c_i$, put $\beta_i=c_i-\eta$ and $v_i(a)=B'_{a,i}-c_i$. Say $x$ \emph{protects} $i$ if $\Exp_{e,x_{-k}}v_i\ge0$ for every $k\ne i$ and $e\in A_k$. Define
\[
 r_{ike}=(-\Exp_{e,x_{-k}}v_i)_+,\quad R_i^2=\sum_{k\ne i,e}r_{ike}^2,\quad
 J_i^{\rm test}(d,x)=\sum_{k\ne i,e}r_{ike}\Exp_{d,e,x_{-\{i,k\}}}v_i .
\]
Averaging the test over $x_i$ gives $-R_i^2$. For any $U_i\ge v_i$,
\begin{equation}\label{eq:test}
 \max_d\{\Exp_{d,x_{-i}}U_i+\delta J_i^{\rm test}(d,x)\}\ge-C\delta^2R_i^2 .
\end{equation}
Indeed let each opponent $k$ switch to $e$ with probability $\delta r_{ike}$ and otherwise retain his draw. For the maximizing action under \eqref{eq:A}, the expansion is
$(1-\delta\sum r_{ike})V_d+\delta J_i^{\rm test}(d,x)+O(\delta^2R_i^2)\ge0$,
where $V_d=\Exp_{d,x_{-i}}v_i$. If $V_d<0$, it is $O(\delta R_i)$ in absolute value. In either case replacing the first term by the expectation of $U_i$ proves \eqref{eq:test}.

\begin{lemma}[Protection]\label{lem:protect}
At a box minimum $p$ let $H=\{i:p_i=B_i-\eta\}$. Assume internal prices equal $p$, internal labels are at most $p+\eta\ind$, all quoted costs are at most $G(p)$, and the equilibria paying $p$ are internal and have nonzero index. It suffices that $p$ minimize locally and that the group be isolated. Suppose each minimal exit in Lemma~\ref{lem:contact} has positive conditional mean of $k_a$. One can select an isolated group of the same index for continuous scores such that all its members protect $H$, attain the corresponding label equalities on their supports, and strictly prefer $p_i$ to the conditional external price of every unilateral change that exits with positive probability.
\end{lemma}
\begin{proof}
Use $U_i=w_{a,i}-p_i$ and add $\delta_i J_i^{\rm test}$ for $i\in H$, with small positive parameters. Here $U_i\ge v_i$. At a fixed point,
\[
 \Exp_x U_i\ge\delta_i(1-C\delta_i)R_i^2 .
\]
Hence $g\cdot\Exp_x(w-p)\ge0$, since positive derivatives occur only at lower faces and negative ones only at upper faces. Suppose fixed points with exits converge to the original group as parameters vanish. Separate each marginal into its conditional distribution on the limiting support and each newly used pure action. In the finite product expansion each exiting pattern contains a minimal exiting subpattern. Extra new actions make its probability little-oh of the smaller pattern's probability. Each minimal pattern has conditional exit probability bounded away from zero along the subsequence. For a singleton the new action is a best reply in the limit, so $d_i=0$. For all minimal patterns \eqref{eq:rare} gives $g\cdot d<0$. Conditional on exit this contradicts the preceding sign.

Thus all nearby fixed points are internal, forcing $R_i=0$. Averaging the tests over a fixed opponent's prescribed action and using the internal upper bound gives equality on the support. Conversely the protected equilibria remain fixed. Homotopy preserves the index. In a unilateral tie the other lower-face coordinates have nonnegative conditional label changes by protection and the internal upper bound. Upper-face prices cannot increase. Equation \eqref{eq:rare} excludes the tie.
\end{proof}

\subsection{When another guarantee binds}
I first give the row argument. I then show that the classes to which it applies can be reached and retained on the tree. Work in $E_0$ and choose a maximal set $H$ under inclusion among the sets of lower faces at $p$. Restrict to the nonempty compact set $K_*$ on which all these faces bind. The other coordinates have uniform slack there. After proving viability I select a communicating subset $E_*$ of $K_*$. For $H=\varnothing$ use $E_0$ itself. At a draw the limiting comparisons simply use the prescribed expectation. There is no unilateral change to test. The successor observation at the end of Appendix~\ref{sec:stable} supplies the required equalities once the retained class has been selected.

For a current class $E$ put $c_i=\max_E B_i$, $\beta_i=c_i-\eta$. In the common box $[\beta,\ind]$ follow the component of the sublevel of $G$ containing $p$ as its level $t$ rises from $m$. Use its closure from below at a merger. Write $\ell_i(t)$ for the least price in coordinate $i$ on the reached closure. The geometric argument in Appendix~\ref{sec:geometry} describes this movement, including contacts at the upper endpoint. Between mergers the thresholds move continuously downwards, in the weak sense.

When $\ell_j$ reaches $\beta_j$, restrict to $\{s\in E:B_j(s)=c_j\}$ and, after establishing viability, select a communicating subclass. I call $j$ fixed from this point on. Recompute the remaining maxima after each restriction. If several faces bind, take them in any order, dropping a contact whose maximum has fallen until that face is reached again.

On a continuous descent, renew the common box when a threshold has fallen by $\tau/4$ since the last renewal. Impose $M^B\le \ell(t)+\tau\ind/2$ and apply Lemma~\ref{lem:common}. If the fall is completed at a merger, first transfer the index with the class and menus in force just below the merger. Renew the bound on return using the thresholds of both components. Appendix~\ref{sec:geometry} verifies that the old box suffices for the transfer. There are only finitely many renewals between mergers. On a class with fixed set $J$ the charge is
\[
 d_J(h,x)=\sum_{i\in J}\big(B_i(h)-\Exp_x B_i(ha)\big)_+ .
\]

Write $I_0\supseteq I_1\supseteq\cdots\supseteq I_R$ for the successive sets of cells with successor in the retained class. I count the restriction to $E_*$ at $m$ as a single step. At a step still awaiting viability use its equality set in place of the class. Set $O_s=I_{s-1}\setminus I_s$ for $s\ge1$, $O_0=A\setminus I_0$. For $s\ge1$ let $\lambda_s$ be the removal level. If the first merger occurs at $c$, then $\lambda_s<c$ for every such step before entry. Indeed, first contacts occur at levels distinct from the merger by Lemma~\ref{geo:motion}, and a simultaneous renewal is deferred. At a first contact with player $j$'s face, his child label on $I_{s-1}$ is at most $c_j$. On an interval after step $s$ all internal child labels are bounded by $\ell(t)+\eta\ind$, since each maximum is taken over the current class. Membership in that class preserves the labels fixed earlier.

The closure rule I need is as follows. If a product action stays in the previous set, gives equality for newly fixed labels on its support, and satisfies all previous menu bounds with slack, then it stays in the new set. Indeed the new equalities put the successors in the equality set. The charge is zero, and strict slack allows use of the same product at nearby histories. Apply the one-step part of Lemma~\ref{lem:stable}. For a menu renewal use the new bound with slack as well. This rule uses the full menus defined by the bounds, even when a particular selection was used to prove viability.

Use the original prices $w_a$ on $O_0$. On $O_s$ use, for each possible deviator $i$, a whole feasible vector $w_a^i$ attaining $\ell_i(\lambda_s)$ on the closure at removal. The child shares this closure and its costs, hence
\begin{equation}\label{eq:removed}
 G_a(w_a^i)\le\lambda_s,\qquad w_{a,i}^i=\ell_i(\lambda_s).
\end{equation}
At the initial removal use $p$. For a unilateral change let $\theta_s$ be its chance of leaving $I_s$ and let $h_i^s$ be the conditional mean price in the table for $i$ when $\theta_s>0$.

\begin{lemma}[Successive contacts]\label{lem:successive}
At every step there is an isolated group of nonzero index for continuous scores, supported in the current internal set. Its members protect the fixed players with label equalities on the support. For any such internal product with the original strict comparisons $h_i^0<p_i$ whenever defined, throughout the current interval every change with $\theta_s>0$ satisfies
\[
 h_i^s<\ell_i(t)\quad(i\text{ free}),\qquad
 h_i^s\le\beta_i,\quad \Exp_{\text{change}} B'_i<c_i\quad(i\text{ fixed}).
\]
In particular $M^B\le \ell(t)+\eta\ind$.
\end{lemma}
\begin{proof}
Start with Lemma~\ref{lem:protect}. For an internal product protecting $H$ in the narrower neighborhood above, a change with $h_i^0\ge p_i$ has
\begin{equation}\label{eq:jump}
 h_i^0>p_i,\qquad \theta_0\ge b.
\end{equation}
Indeed $g\cdot d\ge0$ and $\Exp_* k_a$ is positive and at least $b(h_i^0-p_i)^2$. Thus original strictness persists locally among protected products by compactness.

Suppose a change first leaves at step $s$. If the changing player is not newly fixed, protection forces every new equality on its support because the change stays in $I_{s-1}$. Mixing in an arbitrarily small probability of this action contradicts the closure rule. If the player is newly fixed, the same argument forces a strict label loss on some cell for that player. When $\theta_{s-1}>0$, the new conditional quote averages the old one with $\ell_i(\lambda_s)$. This preserves strictness for a free player. For a fixed player a strictly lower price implies strict label loss by feasibility, and a loss at first removal persists when later cells are added. The simultaneous initial restriction uses this argument for each member of $H$.

Between removals suppose a free player first ties. At that level all conditional comparisons are weak, so feasibility gives $M^B\le \ell(t)+\eta\ind$. Take a price $z$ minimizing this coordinate on the reached closure. At first contact with a new coordinate value it has cost $t$. A feasible direction holding this coordinate constant cannot decrease cost to first order. Otherwise one could also decrease the coordinate slightly, as long as its lower face has not yet been reached. Thus the other nonzero derivatives are positive on protected lower faces or negative on upper faces. At a simultaneous first contact use the inequalities just before contact and the limiting first-order signs, or the limiting argument below. In the table for the deviator all outside costs are strictly below the contact level. At a tie the own term in \eqref{eq:rare} vanishes and all other terms are nonnegative, a contradiction. More precisely, before the endpoint one has
\[
 t-\max_{u\le s}\lambda_u\le |h_i^s-z_i|^2+\|\nabla G(z)\|_\infty|h_i^s-z_i|.
\]
Include $m$ in the maximum. This bound passes to the endpoint from lower levels and excludes equality there, including at simultaneous contacts. A constant threshold needs no test. Finitely many changes suffice for the first-contact argument.

For the index step let $j$ be newly fixed. First interpolate his original score table to $U=0$ on $I_{s-1}$ and $U=w_{a,j}^j-\beta_j$ elsewhere. The old group remains fixed throughout. Every change leaving $I_0$ is strictly inferior for that player throughout, by both endpoint comparisons. It is also inferior for every other player at the old group. If nearby fixed points leave $I_0$, the minimal patterns of Lemma~\ref{lem:protect} therefore involve at least two players. Equation \eqref{eq:rare} at $p$ gives a strictly negative gradient contribution, contradicting the unchanged scores of the positive-gradient players. Internal fixed points satisfy the earlier tests in order and hence stay in $I_{s-1}$. Equation \eqref{eq:jump} puts them in the old group. This proves isolation over the interpolation.

Now give $j$ the scores
\[
 \Exp_{d,x_{-j}}[(1-\sigma)U+\sigma v_j]+\delta J_j^{\rm test}(d,x)
\]
for small positive $\sigma,\delta$. These preserve the index. The same limiting argument excludes any departure from $I_0$ and enforces the preceding restrictions. Since $U\ge v_j$ and $U=0$ on the remaining support, \eqref{eq:test} implies
$0\ge\sigma\Exp v_j\ge\delta(1-C\delta)R_j^2$.
This proves protection, equality and the new support restriction. Conversely every member of the old group satisfying these conditions remains fixed. A menu renewal requires no score change. The closure rule applies near the selected group by the strict slack in the bounds. This completes the induction.
\end{proof}

\subsection{The rectangle at a merger}
At a merger of cost $c$ let $w$ be a constrained critical price on the reached closure. Assume the sign conditions at the faces, with lower-face players fixed, and a direction $v$ tangent to all binding faces with $v^\top\nabla^2G(w)v<0$. Appendix~\ref{sec:geometry} supplies the local geometry. Quote $w$ on the final internal cells. For each $a\in O_s$ with $s\ge1$ and each player $i$ fixed at or before step $s$, reduce the $i$th coordinate of his test price by $\kappa(c_i-B'_{a,i})_+$ for small $0<\kappa<1$. This is feasible and preserves the strict cost bound. The first-removal argument makes every conditional comparison at the selected product strict relative to $w_i$. On active outside cells raise the test prices slightly, capping at one, to make the lower-face bounds strict. The finite strict comparisons survive. Terminal payments already have slack.

When several tests use the same cell, join their prices to a common starting price by paths of cost below $c$ in the child box. At a terminal keep the payment $z(ha)$ and use the constant path. On an active cell in $O_0$ all tests start at $w_a$. On $O_s$ for $s\ge1$ the closure at removal is connected, contains $p$ and all the unadjusted test prices, and has cost below $c$. These prices therefore lie in one path component of the relative open sublevel in the child box. On active cells make the small adjustments along short segments and raise the path slightly, capping each coordinate at one. For $b_i(a,x)=\prod_{j\ne i}x_j(a_j)$ put $\pi_i=b_i/\sum_j b_j$. If $\pi_i>1/2$ use the point at parameter $2\pi_i-1$ on the path to test $i$. Otherwise use the start. If the denominator vanishes use the start as well. The pure-action scores are continuous since the price is bounded and every coefficient vanishes there. At a unilateral exit from an internal product only the deviator has positive coefficient.

Call an action safe if it stays internal against the given opponents. At an internal equilibrium a player at a lower face has only one safe action, by Lemma~\ref{lem:signal} applied to $v$. Any unsafe action of this player has strictly lower expected label by the strict slack outside. In a neighborhood \eqref{eq:A} thus forces the unique action to meet the guarantee. For an unsafe best reply, or a minimal combination of safe changes causing exit, mix in the changes independently with small probabilities. Every unchanged lower-face player then has nonnegative conditional label change on exit, by the internal label bound. A changed lower-face player can only be a single tied deviator. In \eqref{eq:rare} all gradient contributions are therefore nonnegative and the right side vanishes. This contradicts the strict cost gap.

Consequently the product $D$ of the safe sets stays internal, and every outside action is strictly worse. At any equilibrium in this product the safe sets are unchanged. Indeed they contain the original sets, and their own product must stay internal, giving the reverse inclusion against the original opponents. Equilibria are therefore relatively open and closed on the product of mixed faces, so fill it. These rectangles are disjoint. Two independent randomizers would give positive definite curvature by Lemma~\ref{lem:signal}. At most one player, the \emph{controller} $k$, has several actions, and then $v_k\ne0$. At every pure corner each unilateral change outside the rectangle leaves the internal set.

Move on a segment from the selected product to any distribution on $D$ that protects $k$ with support equalities if $k$ is fixed. Those conditions on $k$ are linear. The set on the segment satisfying all protections, equalities and original strict comparisons is closed by \eqref{eq:jump}. It is open as well. Indeed for every other fixed player Lemma~\ref{lem:successive} makes all outside labels strictly inferior. The unique remaining action meets the guarantee by \eqref{eq:A}, also against a small probability of a further opponent change. The internal upper bound yields equality on the support, and linearity in that opponent gives protection. Equation \eqref{eq:jump} preserves original strictness. The whole segment therefore qualifies.

\begin{lemma}[Actual label changes]\label{lem:drift}
Write $\Delta_i=B'_i-B_i$ at an actual row close to the given limiting row. At each such row one can choose a distribution on $D$ with $\Exp\Delta_i\ge0$ for every fixed player $i$. Every limit of these distributions as the row approaches the given row satisfies the protection and support conditions above. For any fixed $L_0<\infty$ one may require $\Exp\Delta_k\ge L_0\Exp\Delta_k^2$ when the controller is fixed. For other fixed players $\Exp|\Delta_i|\le C\Exp\Delta_i$. With a free controller all pure corners qualify and all fixed labels are nondecreasing on each edge.
\end{lemma}
\begin{proof}
A player with a unique action and strictly worse outside labels meets the bound by \eqref{eq:A}. For a fixed controller retain only the actions with equality at the limit. Write $b_d^0=\Delta_k(d)$ and $b_d^r$ for the same change after a single opponent switch $r$. Let $e$ bound the errors of these finite tables relative to their limits. I seek $\Exp b^0\ge0$, $\Exp b^r\ge-\delta$ for all $r$. By separation it suffices for each vector of nonnegative weights summing to one that
\[
 \max_d\{\alpha_0 b_d^0+\textstyle\sum_r\alpha_r b_d^r\}\ge-\delta t,\qquad t=\sum_r\alpha_r .
\]
For small $t$ have each opponent independently make the indicated switches with their indicated probabilities. By \eqref{eq:A} the left side is at least $-Ct^2$ by expansion, since outside actions remain inferior. Averaging under the original protected distribution gives a lower bound of $-e$ for every $t$. Take $\delta=\sqrt{Ce}$, increasing $C$ if needed. This proves the claim and preserves all tests at the limit.

Put $M=\max_d b_d^0\ge0$. Tilt toward a maximizer with weight $2L_0\max_d|b_d^0|$, which tends to zero. The resulting mean is at least this weight times $M$ and $\Exp|b^0|\le2M$. This gives the square bound. For another fixed player $i$ the limiting strict gaps persist uniformly after mixing a small fixed weight $\chi$ into any supported controller action. Thus $(1-\chi)\Exp\Delta_i+\chi\Delta_i(d)\ge0$ by \eqref{eq:A}. It follows that $\Exp|\Delta_i|\le(2/\chi-1)\Exp\Delta_i$.
\end{proof}

\subsection{Retaining the first class on actual histories}
A limit argument only controls a fixed number of steps. The next two lemmas give control through a stopping time with no bound on its length.

\begin{lemma}[A separately concave potential]\label{lem:potential}
For $z\in\mathbb R^d$, $r_0>0$ and $0<a<1$ put
\[
 N(z)=\max\{r_0,-z_1,\ldots,-z_d\},\qquad
 \Phi(z)=N(z)^a\sum_{j=0}^d\frac{a}{a-j}e_j(z/N(z)),
\]
where $e_j$ is the elementary symmetric polynomial and $e_0=1$. The function is decreasing and concave in each coordinate. For any fixed $C$ one can choose $a>0$ depending only on $C,d$ so that on $\max_i z_i\le C N(z)$,
\[
 \tfrac12 N(z)^a\le\Phi(z)\le 2N(z)^a .
\]
Consequently $\Phi$ is a supermartingale if conditional means of all coordinates are nondecreasing and at each history at most one coordinate can decrease on any of the possible edges, with the exceptional coordinate fixed before the draw.
\end{lemma}
\begin{proof}
Treat $N$ as an independent variable and call the formula $F$. Direct differentiation gives
\[
 F_N=aN^{a-1}\prod_j(1+z_j/N),\qquad
 F_{z_i}=-aN^{a-1}\int_0^1 t^{-a}\prod_{j\ne i}(1+t z_j/N)\,dt .
\]
The first derivative in $N$ vanishes on a switching face $N=-z_i$, so the first derivatives agree across it. The function is affine in $z_i$ where $N$ is fixed. Where $N=-z_i$ its second derivative is $-aN^{a-2}\prod_{j\ne i}(1+z_j/N)\le0$. The bounds follow by uniform convergence of the sum to one on the normalized cube $[-1,C]^d$ as $a\downarrow0$. Restore each pathwise nondecreasing coordinate to its old value and apply conditional Jensen to the remaining coordinate.
\end{proof}

Let $H_+=\{i:g_i>0\}$, $H_0=H\setminus H_+$, $g=\nabla G(p)$ and $W_0=\{v:v_i=0\text{ if }g_i\ne0\}$. Here and below, failure of positive definiteness includes a zero eigenvalue.

\begin{lemma}[Control near an isolated minimum]\label{lem:cone}
Let $p$ be an isolated box minimum of cost $m$ at a starting type. Suppose $I\subset H_0$ and for each $i\in I$ the Hessian is positive definite on the hyperplane $\{v:v_i=0\}$. In a sufficiently small ball,
\begin{equation}\label{eq:conic}
 G(q)\le m,\quad q\le\ind,\quad q_i\ge p_i\ (i\in H\setminus I)
 \quad\Longrightarrow\quad
 c_0\|q-p\|\le\max_{i\in I}(p_i-q_i)_+
\end{equation}
for some $c_0>0$, with empty maximum zero. Consider actual histories up to and including a stopping time. Suppose all affordable prices stay in this ball, costs at each fixed price there are nondecreasing on every used edge, and labels in $H\setminus I$ are nondecreasing on each edge. If labels in $I$ satisfy the drift hypotheses of Lemma~\ref{lem:potential}, the probability of leaving any preassigned neighborhood of $K$ through stopping tends to zero as the initial history approaches the type.
\end{lemma}
\begin{proof}
Every distinct nearby point on the left of \eqref{eq:conic} violates a lower face in $I$, by isolation. If the ratio on the right to the distance tends to zero along such a sequence approaching $p$, fix one violated face $i$ along a subsequence. A limiting unit direction satisfies $v_i=0$. The linear term is nonnegative by the face signs and $I\subset H_0$. Taylor's formula gives $v^\top\nabla^2G(p)v\le0$, a contradiction.

At any reached history $h$, use the same affordable $q$ backwards on its prefix. The starting cost at $q$ is at most $G_h^j(q)\le r_j$. The lower faces outside $I$ have not fallen. Compactness in the ball thus gives for every $e>0$ and sufficiently close start
\[
 c_0\|q-p\|\le e+\max_{i\in I}(p_i-q_i)_+ .
\]
For $Z_i=B_i(h)-p_i-\eta$ one has $Z_i\le q_i-p_i$. Taking $r_0=e$ yields $\max Z_i\le\|q-p\|\le 2N(Z)/c_0$. Start with $|Z_i|\le e$. By Lemma~\ref{lem:potential} and the maximal inequality the probability that $N(Z)$ ever reaches $u$ through stopping is at most $4(e/u)^a$. Use finite truncations and then increase the horizon. For $I=\varnothing$ use the deterministic bound directly. All affordable prices therefore remain close to $p$ with high probability. Their costs are squeezed between the starting cost there and $r_j$, which proves the assertion by \eqref{eq:lock} and the definition of $J_j$.
\end{proof}

\paragraph{The local choice on the tree.}
Use a limiting row at any of the equality sets under construction. For a fixed player $i$ let $C_i$ be the internal set just before his restriction, with $C_i=I_0$ for $i\in H$. Define
\[
 L_i^-=\{a\in C_i:B'_{a,i}<c_i\},\qquad
 I_*=\{a\in I_R:B'_{a,i}=c_i\text{ for every fixed }i\}.
\]
These sets are classified at the center of the neighborhood. For $i\in H_+$, $L_i^-=\varnothing$ since each child in $I_0$ minimizes at $p$ with the same positive derivative. Use $q_a$ for actual minimizing prices in \eqref{eq:J}, and $\theta_s,\theta_*$ now for the probabilities under actual play of leaving $I_s,I_*$ respectively.

\begin{lemma}[Local selection at decision nodes]\label{lem:real}
There are choices near this row satisfying all earlier menu bounds with slack and, for some positive $\kappa,\kappa_i$ and finite $C$,
\begin{align}
 \sum_{i\in H_+} g_i\Exp[\ind_{I_0}\Delta_i]&\ge \kappa\theta_0,\label{eq:initialdrift}\\
 \Exp[\ind_{C_i\setminus L_i^-}\Delta_i]&\ge
 \kappa_i\Prb(L_i^-)-C\Prb(C_i^c),\label{eq:labeldrift}\\
 \theta_s&\le C\big(\theta_0+\textstyle\sum_{i\text{ fixed by }s}\Prb(L_i^-)\big).\label{eq:badcell}
\end{align}
The last bound holds for $\theta_*$ with all fixed players. If $\nabla^2G(p)$ is positive definite on $W_0$, for sufficiently small fixed $\alpha>0$ they satisfy $J_j(h)\le\Exp J_j(ha)$. Otherwise the choices satisfy Lemma~\ref{lem:cone} through first exit from a sufficiently small neighborhood, with $\theta_*=0$.
\end{lemma}

\begin{proof}
\emph{Positive curvature on $W_0$.}
For a fixed player use the actual table $V_i=\Delta_i$ and define
\[
 U_i(a)=
 \begin{cases}
 V_i(a)&a\in C_i\setminus L_i^-,\\
 \sigma_i V_i(a)&a\in L_i^-,\\
 q_{a,i}-B_i(h)+\eta&a\notin C_i,\ i\in H,\\
 (1-\sigma_i)\max\{w_{a,i}^i-\beta_i,V_i(a)\}+\sigma_i V_i(a)
       &a\notin C_i,\ i\notin H .
 \end{cases}
\]
Use the earlier $\sigma_i$ for later restrictions and a small positive $\sigma_i$ for the initial ones. Then $U_i\ge V_i$. For $i\in H$ I also have $U_i\le q_{a,i}-B_i(h)+\eta$. On low cells the left side tends to a strictly negative number and the right side to zero. For $i\in H_+$ equality holds everywhere. Indeed on $I_0$ both the cost and its penalized version have strictly positive partial derivative near $p$, so $q_{a,i}=B'_{a,i}-\eta$.

Use the scores $\Exp_{d,z_{-i}}U_i+\delta_i J_i^{\rm test}(d,(x_i,z_{-i}))$ with tests based on $V_i$, where $z_{-i}=x_{-i}$ except for the vanishing changes below. For other players keep the original scores. The small extra penalty on initial low cells preserves the isolated group and its index. It only affects $H_0$ and decreases the scores of unused alternatives at that group. For a sequence of additional fixed points as the penalty vanishes the same minimal-pattern argument excludes exit from $I_0$, since the positive-gradient scores are unchanged. Inside $I_0$ the tests force protection and zero mass on the low cells. Applying the successive restrictions and \eqref{eq:jump} places the point in the old group. Thus the limiting group is isolated throughout this small change. Actual scores converge uniformly to these scores, so choose a fixed point in the isolating neighborhood. Every limit lies in the selected group. By \eqref{eq:test},
\begin{equation}\label{eq:realtest}
 \Exp_{x_i,z_{-i}}U_i\ge\tfrac12\delta_i R_i(x_i,z_{-i})^2 .
\end{equation}

Conditional on any supported action of any player, the probability of $O_0$ tends uniformly to zero. Indeed a new action that alone could exit against a limiting support is strictly inferior in the limiting scores. The minimal new patterns causing exit thus have at least two players. Applying \eqref{eq:rare} to each and dropping the nonnegative upper-face terms gives, for some $\kappa_0>0$,
\begin{equation}\label{eq:exitloss}
 \sum_{i\in H_+} g_i\Exp[\ind_{O_0}(w_{a,i}-p_i)]\le-\kappa_0\theta_0,\qquad
 \Exp[\ind_{O_0}\|q_a-p\|^2]\ge\kappa_1\theta_0 .
\end{equation}
For the second assertion use convergence of the finite tables and Cauchy--Schwarz. If $H_+$ is empty, $\theta_0=0$. These constants exist locally by taking a convergent subsequence of any alleged violations and using the finite expansion in Lemma~\ref{lem:protect}. For \eqref{eq:badcell} consider a minimal new pattern contributing to the left side. If it and every subpattern avoided all events on the right, adding those actions independently with small positive probabilities would preserve each required equality and all strict menu bounds. The closure rule would keep every resulting cell internal. Thus some subpattern contributes to the right. Its conditional probability of the indicated event has a positive limit, and the probability of the larger pattern is bounded by a constant times that of the subpattern. Sum over the finite list. This also treats $I_*$.

\emph{Paying for the quadratic terms.}
If the Hessian is positive definite on the whole space use the original marginals. Otherwise I show that for any prescribed $K_1>0$ the scores for $i\in H_+$ can be chosen to give
\begin{equation}\label{eq:second}
 \Exp_x U_i\ge K_1\Exp_x[\ind_{I_0}\Delta_i^2]-o(1)\theta_0 .
\end{equation}
Write $t_j=1-\max_d x_j(d)$. Then $\sum_{j<k}t_jt_k\le C\theta_0$. Indeed two players mixing in the limit would give two independent signals in $I_0$. With one mixing player every other newly supported action would be safe against that support and again give two signals. At a pure limit every two new actions of different players must jointly leave $I_0$, since each alone is safe and the internal rectangle would give two signals. Sum their probabilities with all remaining players at their modal actions.

Put $F=\ind_{I_0}V_i$, $d_0=\|F\|_\infty=o(1)$ and
\[
 A_j(d)=\Exp_{d,x_{-j}}F-\Exp_x F,\qquad
 z_j(d)=x_j(d)(1-K' A_j(d))\quad(j\ne i).
\]
For fixed $K'$ these are probability vectors close to the row. Centering at a modal action gives $\Exp|A_j|\le4d_0t_j$. Expand the product in \eqref{eq:realtest}. A first-order term on outside cells has error $O(K'd_0\theta_0)$. Terms of order at least two are $O_{K'}(d_0^2\sum_{j<k}t_jt_k)$. With $\widetilde R_i=R_i(x_i,z_{-i})$ this yields
\[
 \Exp_x U_i\ge K'\sum_{j\ne i}\Exp A_j^2+
 \tfrac12\delta_i\widetilde R_i^2-o(1)\theta_0 .
\]
For the own-action term multiply the tied supported scores by $A_i$ and average. Replacing $U_i$ by $F$ costs $O(d_0\theta_0)$ since $z_j\le2x_j$. Replacing $z_{-i}$ by $x_{-i}$ then costs at most $C K'd_0^3 t_i\sum_{j\ne i}t_j$, using the sum of the marginal variation bounds. The test term is at most $C\delta_i\widetilde R_i(\Exp A_i^2)^{1/2}$. Hence $\Exp A_i^2\le C_2\delta_i^2\widetilde R_i^2+o(1)\theta_0$.

By independence $\sum_j A_j$ is the orthogonal projection of $F-\Exp F$ on sums of centered one-player functions. The residual squared norm is $O(d_0^2\sum_{j<k}t_jt_k)$, as witnessed by the additive table matching $F$ at the modal cell and all its unilateral neighbors. Choose $K'>4K_1$ and then $\delta_i$ so small that $K'C_2\delta_i^2\le\delta_i/2$, before the later restrictions. This controls $K'\Var F$. Finally $|\Exp F-\Exp U_i|\le C\theta_0$ and $(\Exp F)^2\le d_0(\Exp U_i+C'\theta_0)$, which gives \eqref{eq:second}. Combining \eqref{eq:realtest} or \eqref{eq:second} with \eqref{eq:exitloss} proves \eqref{eq:initialdrift}. Each low cell has a fixed negative limiting score. Keeping all later cells and bounding the score outside $C_i$ gives \eqref{eq:labeldrift}, absorbing the $o(1)\theta_0$ error in the last term.

\emph{The affordable set.}
Use $u=\Exp q_a$ under full positive definiteness. Otherwise reset its positive-gradient coordinates to $B_i(h)-\eta$ and its negative-gradient coordinates to one. Unreset binding coordinates are feasible by the upper bound on $U_i$ and \eqref{eq:realtest}, since they used the unmodified marginals. Slack handles the others. Then $u\to p$. Put $e_a=q_a-u$, writing $e_a^0,e_a^1$ for projections on $W_0$ and its orthogonal complement. Quote $u$ throughout $I_0$ and $q_a$ outside. The mean is $\bar u=u+\Exp[\ind_{O_0}e_a]$. The relaxed bounds hold, $L=o(1)\theta_0$ by the conditional exit estimate, and the variance is $\Exp[\ind_{O_0}\|e_a\|^2]-O(\theta_0^2)$. The first term dominates a positive multiple of $\theta_0$ by \eqref{eq:exitloss}.

Expand the parent cost from $u$ to $\bar u$ and the internal child costs from $u$ to $q_a$. In the linear terms replacing child gradients by the parent gradient costs at most half the discrepancy surplus in \eqref{eq:cost}, plus $o(1)\Exp[\ind_{I_0}\|e_a\|^2]+o(1)\theta_0$. Indeed apply \eqref{eq:grad} at $\bar u$ and use the uniform Hessian bound to move to $u$, adding $O(\theta_0^2)$ to the squared error. The common Hessian bound gives
\begin{align*}
 \Exp G_{ha}^j(q_a)-G_h^j(u)
 &\ge \nabla G_h^j(u)\cdot\Exp e_a+c_1\Exp[\ind_{O_0}\|e_a\|^2]\\
 &\quad+c_1\Exp[\ind_{I_0}\|e_a^0\|^2]-C_1\Exp[\ind_{I_0}\|e_a^1\|^2].
\end{align*}
Under full positive definiteness the last coefficient can be positive and the linear term is zero. Otherwise $e_{a,i}=U_i$ for $g_i>0$, so \eqref{eq:second} pays for the negative term there. If $g_i<0$ then $e_{a,i}\le0$ and its square on internal cells is $o(1)|e_{a,i}|$. On $W_0$ the mean error is zero. Choosing $K_1$ large gives
\[
 \Exp G_{ha}^j(q_a)-G_h^j(u)\ge c_2\big(\Exp\|e_a\|^2+\|\Exp e_a\|\big).
\]
Thus $u$ is affordable. Subtract the quadratic penalty, using
$\Exp\|q_a-p\|^2-\|u-p\|^2=\Exp\|e_a\|^2+2(u-p)\cdot\Exp e_a$.
For sufficiently small $\alpha$ this proves the asserted drift. The choice of $\alpha$ uses the common curvature and gradient bounds. The local constant in \eqref{eq:exitloss} affects only the size of the neighborhood.

\emph{Failure of positive definiteness on $W_0$.}
At the selected limit take the safe actions relative to $I_0$. Each player in $H_+$ has just one, since his signal would give positive curvature on a hyperplane containing $W_0$. His other actions have strictly lower expected labels by original strictness. A minimal joint exit by safe changes would therefore leave all positive-gradient players unchanged, giving nonnegative label changes conditional on exit by \eqref{eq:A} applied to small independent switches. This contradicts \eqref{eq:rare}. Here, as in \eqref{eq:jump}, use $M^B\le p+\eta''\ind$ before the small switches. The safe product is internal and at most one player $k$ has multiple actions. If present, $g_k=0$ by the signal test.

Keep only the controller's cells in $I_R$ with all the required equalities for the other players. The latter equalities follow from their protection and the internal upper bounds. To justify changing the controller, move from the original choice to any pure corner of the original safe product. As long as outside actions of $i\in H\setminus\{k\}$ have strictly lower labels, the unique-action argument gives protection of these players. Since $g_k=0$, \eqref{eq:jump} continues to exclude a first failure of the original price comparisons, including one from zero exit probability. The bound $M^B\le p+\eta\ind$ is maintained, so the narrower test neighborhood suffices. At an interior first label tie the change must stay in $I_0$. It then stays there at both endpoints by linearity, with strictly lower label at the start and weakly lower label at the end. This excludes the tie. Protection and the price bound extend to the endpoint by continuity and \eqref{eq:jump}.

For any $i\ne k$ a different action exits $I_0$ with positive probability at the original product. When $g_i=0$, \eqref{eq:rare} implies the exit probability, whenever positive, is at least $b$ even for a lower price, since the own gradient term vanishes. It therefore remains positive along the segment. When $g_i\ne0$ a zero exit probability would give a signal for $i$ on a hyperplane containing $W_0$. Thus at every pure endpoint the other initial binding players have strictly worse outside labels. The controller's deleted actions leave the final internal set. The segment proof and Lemma~\ref{lem:drift} now apply to the reduced rectangle. Use only equality actions for a fixed controller. All actual support lies in $I_*$ and each initial binding player except possibly the controller has nondecreasing label on every edge.

For each used pure cell, $M^B\le p+\eta\ind$ at the center. In the actual row \eqref{eq:cost} on that pure cell with any common price in a small fixed ball gives $G_h^j(q)\le G_{ha}^j(q)$. Use for $I$ in Lemma~\ref{lem:cone} the zero-gradient binding players for whom the signal curvature bound holds. This includes every possible exceptional controller. All successors in the declared support are in $K$ at the center. Hence by shrinking the neighborhood every reached affordable set is in the required ball, including the first exit step. The same ball works at all centers, since $H,p$ and the local cost are common and there are only finitely many possible exceptional sets. This proves the remaining assertions.
\end{proof}

\subsection{Controlling the first less likely outcome}

At a draw write $r(h)\in(0,1/2]$ for the smaller probability and use $+$ and $-$ for the more and less likely successors. At a decision node put $r(h)=0$. I need two estimates. The first uses a direction in which a public lottery would save cost. The second allows for the possibility that the less likely outcome leaves the class.

\begin{lemma}[Cumulative probability of a draw]\label{lem:risk}
Let $E$ be a compact class on which the costs agree near $z$. Suppose that for some unit vector $v$, $v^\top\nabla^2G(z)v<2b$. Suppose that the class consists of active nodes with $B\le z+\tau\ind$ and that the choices under consideration satisfy $M^B\le z+2\tau\ind$ near it. If play starting near $E$ remains through a stopping time $S$ in each prescribed neighborhood of $E$ with probability tending to one, then
\[
 \Prb\{\text{a less likely outcome occurs by }S\}\longrightarrow0.
\]
For any fixed sufficiently small clopen neighborhood $D$ of $E$, writing $T_D$ for first exit,
$\Exp\sum_{t<S\wedge T_D}r(H_t)\to0$.
The conclusions are uniform if the retention hypothesis is uniform.
\end{lemma}
\begin{proof}
Choose $D$ and $t_0>0$ so that throughout $D$ the directional second derivative on $z+[-t_0,t_0]v$ is bounded above by $2b-\gamma$ for some $\gamma>0$. Keep all constant and perturbed quotes within the relaxed bounds. Let $e$ be the one-step probability of leaving $D$. For a draw with both children in $D$, use the two quotes of Lemma~\ref{lem:drawsignal} with $\lambda=r(h)$ and average the two inequalities for $t=t_0,-t_0$. This cancels the linear terms separately in each child, even when their gradients differ. At every node in $D$ we thus have
\begin{equation}\label{eq:hazard}
 G_h(z)+c r(h)\le\Exp_hG_{H_1}(z)+C e,\qquad c=\gamma t_0^2/4,
\end{equation}
where $H_1$ denotes the next history starting at $h$. Indeed at a draw the saving is at least $\gamma t_0^2 r(h)(1-r(h))/2$. For a draw with a child outside $D$, $r(h)\le e$. Use the fixed quote inside and labels outside as in Lemma~\ref{lem:common}, which also covers decision nodes. Extend the costs at $z$ boundedly at terminals.

Sum through $S\wedge T_D$ truncated at any finite horizon. The expected sum of the exit hazards is bounded by the probability of leaving $D$ through $S$. The expected final cost tends to the common initial value uniformly in the truncation, by retention in arbitrarily small neighborhoods and boundedness. Increase the horizon. The probability of a less likely outcome before or on the stopped transition is bounded by the expected sum of the corresponding probabilities. An earlier exit from $D$ costs at most its probability.
\end{proof}

\begin{lemma}[Retention with vanishing probabilities]\label{lem:spine}
In the case of failure of positive definiteness on $W_0$ in Lemma~\ref{lem:real}, the choices there, together with the true law at draws, retain $K$ through the first exit from a sufficiently small neighborhood of the current equality set. The assertion includes the exit history and holds also with earlier stopping. It applies to any family of decision choices with the same cellwise bounds and label drifts used in the last paragraph of that proof.
\end{lemma}

\begin{proof}
Use the costs and caps $r_j$ defining \eqref{eq:J}. All choices before stopping satisfy the menu for $E_0$. By Lemma~\ref{lem:drawsignal} the less likely probability is zero at every limiting draw in $E_0$. Its actual value can thus be made uniformly small near the equality set. The more likely successor is in $K$ in the limit. Shrink the neighborhood so that, on every used decision edge and at the more likely successor of every draw, all affordable prices lie in a fixed small ball about $p$. This includes a possible exit step. Choose two concentric balls, the smaller for these prices, the larger for the comparisons in Lemma~\ref{lem:cone}. We can use the same balls throughout a finite cover as in Lemma~\ref{lem:real}.

Temporarily follow only the more likely outcome at draws, preserving the actual product choices at decision nodes. On this auxiliary tree let $P_h$ be the product of the probabilities of those more likely outcomes since the start. At each earlier draw $s$ write $\mu_s=P_s r(s)$, and let $o_s$ be a minimizing quote in the definition of $J_j(s-)$. At a terminal use the sole quote and put $J_j=G^j(z)-\alpha\|z-p\|^2$. Define
\begin{equation}\label{eq:account}
 Z_h=\sum_{s<h}\mu_s o_s,\quad
 F_h(q)=P_h q+Z_h,\quad
 \widehat B_h=F_h(B_h)+(1-P_h)\eta\ind .
\end{equation}
Here and below $F_h$ in this change of coordinates denotes the affine map, distinct from the earlier kernel average. The sum runs over earlier draws on the prefix. Then $\sum_{s<h}\mu_s=1-P_h$ and
\begin{align}
 F_h(q)-\widehat B_h+\eta\ind &=P_h(q-B_h+\eta\ind),\label{eq:affinelower}\\
 \widehat B_{s+}-\widehat B_s
 &=P_s\big[(1-r(s))B_{s+}+r(s)(o_s+\eta\ind)-B_s\big]\ge0.\label{eq:affinedrift}
\end{align}
The inequality uses \eqref{eq:A}. On decision edges every label increment is multiplied by $P_h$. Stop also when $1-P_h$ first reaches a small fixed $\delta>0$. By shrinking the neighborhood we can bound the overshoot by $\delta$. Choose $\delta$ small enough that every weighted average of a quote in the smaller ball with mass at most $2\delta$ on other quotes lies in the larger ball.

Fix any reached prefix through stopping and choose an affordable $q$ at its end $h$. Work backwards at decision edges with the same quote, and at each draw use the conditional mean of the quote carried back on $+$ and $o_s$ on $-$. At each earlier node the total conditional weight on later exceptional outcomes is at most $1-P_h$. Thus the strategic pure-edge cost comparisons apply throughout. At a draw choose the neighborhood so that the more likely label is bounded by $p+(\eta+\tau/4)\ind$, using concentration in the smaller ball. Keep the larger ball of radius less than $\tau/2$. The quote $o_s$ meets the other lower bound. The expected label comparison now follows by averaging, so the relaxed bounds apply there too. At the start $h_0$ this yields, suppressing $j$ on costs,
\begin{equation}\label{eq:backAverage}
\begin{split}
 G_{h_0}(F_h(q))+b\left[P_h\|q-F_h(q)\|^2+
  \sum_{s<h}\mu_s\|o_s-F_h(q)\|^2\right]\\
 \le P_hG_h(q)+\sum_{s<h}\mu_sG_{s-}(o_s)\le r_j .
\end{split}
\end{equation}
Indeed the sum of the conditional variances weighted by the probabilities of reaching the respective draws equals the variance of the list of final quotes with weights $P_h,\mu_s$. This calculation is along a fixed sequence of decision edges. It averages only the draws.

Apply the deterministic part of Lemma~\ref{lem:cone} at the start to $F_h(q)$, using \eqref{eq:affinelower}--\eqref{eq:affinedrift} and \eqref{eq:backAverage}. More explicitly, for $i\in I$ set $z_i=\widehat B_{h,i}-p_i-\eta$. Then $z_i\le F_h(q)_i-p_i$, and for $i\in H\setminus I$ the lower bounds at the start have not fallen. For each $e>0$ and sufficiently close start,
\[
 c_0\|F_h(q)-p\|\le e+\max_{i\in I}(p_i-F_h(q)_i)_+.
\]
Use Lemma~\ref{lem:potential} with floor $e$. At a draw every corrected label is nondecreasing. At each decision at most the designated coordinate can decrease and its conditional drift is nonnegative. The same maximal bound as in Lemma~\ref{lem:cone} gives $F_h(q)\to p$ in probability uniformly through stopping, including all affordable quotes. For empty $I$ use the displayed bound alone. The initial costs at these prices tend to $m$ by uniform continuity and the concentration of affordable prices at the starting history in \eqref{eq:lock}.

Now choose the minimizing $q$ for $J_j(h)$. By \eqref{eq:backAverage}, $P_h\ge1-2\delta$, and the definition of $J_j$,
\begin{equation}\label{eq:bothdeficits}
 \sup_h(r_j-J_j(h))\longrightarrow0,\qquad
 \sup_h\sum_{s<h}\mu_s\big(r_j-J_j(s-)\big)\longrightarrow0
\end{equation}
in probability and in mean on the auxiliary paths. The suprema run over the stopped prefix. To see the second assertion, bound the weighted cost deficits by $r_j-G_{h_0}(F_h(q))$ and the weighted squared distances to $p$ by twice the variance plus twice $\|F_h(q)-p\|^2$. All quantities are bounded. These arguments hold through arbitrary finite truncations and then through the full stopping time.

Return to the original law and stop also at the first less likely outcome, including its successor. Until that outcome, the probability of any prefix is its auxiliary probability times $P_h$. The probability of a first exceptional transition at $s$ is its auxiliary reach probability times $\mu_s$. Indeed, fix a clopen neighborhood $O$ of $K$. For all sufficiently large $j$, $r_j-J_j$ is bounded below off $O$ by some $\gamma>0$. Denote the auxiliary expectation by $\Exp^+$ and the two suprema in \eqref{eq:bothdeficits} by $D_1,D_2$. The probability of leaving $O$ through this augmented stop is bounded by
\[
 \Prb^+(D_1\ge\gamma)+
 \Exp^+\sum_{s}\mu_s\ind_{\{s-\notin O\}}
 \le\gamma^{-1}\Exp^+(D_1+D_2).
\]
The sum includes exactly the draws before the auxiliary rule stops, including the transition that may cause stopping. This treats the exceptional successor itself. Lemma~\ref{lem:stable}, applied relative to $K$ with zero charge, now gives retention of $E_0$ through the same stop.

Apply Lemma~\ref{lem:risk} at $p$ on $E_0$ through that stop. A unit direction in $W_0$ has nonpositive curvature, and $M^B\le p+\tau\ind/2$ on the menu. The probability of an exceptional outcome tends to zero. The probability of hitting the extra cutoff without an exceptional outcome also tends to zero, since $1-P_h\le\sum_{s<h}r(s)$ on that event and $\delta$ is fixed. In using the sum bound discard the event of leaving the fixed neighborhood in Lemma~\ref{lem:risk}, whose probability tends to zero. Removing the two extra stops proves the assertion.
\end{proof}

\subsection{From one restriction to the next}
I now prove the viability assertions used in Lemma~\ref{lem:successive}. Choose the common $p$ and the class $E_0$ first. I may then choose $\alpha$ from the curvature, the common nonzero derivatives, the uniform second derivative bounds and $b$. Recompute the child minimizers for this $\alpha$. Neither $K$ nor the menu defining $E_0$ depends on that choice. The fraction of the external variance retained in the last Taylor bound can be chosen from $b$ alone, since the row-specific constant in \eqref{eq:exitloss} is used only to absorb a little-oh error.

Cover the current equality set by finitely many decision-row neighborhoods of Lemma~\ref{lem:real} and neighborhoods of its draws. At an actual draw use its given law. For stopping and the drift estimates only, count both outcomes as passing every current cell test. Thus the bad-cell probabilities at this step are zero, and the expected change in every label is nonnegative by \eqref{eq:A}. This convention makes no assertion about where an exceptional successor lies. The menu bounds hold with slack at the centers and hence on small enough neighborhoods.

Choose one rule at each history in a small clopen neighborhood $N$ inside this cover. Stop on first leaving $N$ or just after the first draw of a decision cell outside the local $I_*$, whichever comes first. Call this time $T$. Starting close enough to the equality set, with probability tending to one play remains through $T$ in any preassigned neighborhood of $K$. Under positive curvature apply the maximal inequality to $r_j-J_j$, using \eqref{eq:J} at draws. Otherwise apply Lemma~\ref{lem:spine}. Lemma~\ref{lem:stable} now gives retention of $E_0$ through $T$.

Sum \eqref{eq:initialdrift} to $T\wedge m'$ freezing the label on a last transition outside $I_0$. This can occur only on the stopping step. The initial label of each $i\in H_+$ tends to $c_i=p_i+\eta$, and throughout $K$ the label is at most $c_i$. The stopped upper bound therefore holds up to an expectation error tending to zero, uniformly in $m'$, by boundedness. Let $m'$ tend to infinity to obtain
\[
 \Exp\sum_{t<T}\theta_0(H_t)=o(1).
\]
If $H_+$ is empty this holds directly. Applying \eqref{eq:labeldrift} to each such player and restoring the omitted cells shows that his expected total charge tends to zero.

Next take the remaining members of $H$ and then the later fixed players in order. For player $i$, freeze on a final transition outside $C_i\setminus L_i^-$. The preceding class is retained through $T$ and on it $B_i\le c_i$. The probability sum for $C_i^c$ already tends to zero. Thus \eqref{eq:labeldrift}, first stopped and then with the omitted bounded increments restored, gives
\[
 \Exp\sum_{t<T}\Prb_{x_t}(L_i^-)=o(1),\qquad
 \Exp\sum_{t<T}(B_i(H_t)-\Exp_t B_i(H_{t+1}))_+=o(1).
\]
At first downward passage below $c_i-\gamma$, stopped also at $T$ and a finite horizon, the expected label is at least $c_i-o(1)$ and at most $c_i-\gamma\Prb(\text{passage})+o(1)$. Hence the equality set is retained. Once a communicating subset has been chosen, the small total charge and Lemma~\ref{lem:stable} give its retention as well. Equation \eqref{eq:badcell} supplies the next exit probability sum. For the final set it gives $\Exp\sum_{t<T}\theta_*(H_t)=o(1)$. This bounds the probability of stopping on a bad cell. Retention of the current set bounds the probability of leaving $N$. Viability now follows, so the next application of Lemma~\ref{lem:stable} is justified. The same calculation with no newly fixed player proves viability for a menu renewal.

\begin{lemma}[First entry]\label{lem:entry}
At the first merger there is a declaration of rectangles on actual decision histories close to the final communicating class $E$. For a free controller the menu includes every distribution on the rectangle. For a fixed controller it prescribes one distribution. From sufficiently close to $E$, all strategies using these menus stay forever in a given sufficiently small neighborhood with probability arbitrarily close to one. At draws keep the given law. Every declared decision cell has successor in $E$ in the limit, even when its limiting probability is zero.
\end{lemma}
\begin{proof}
At each decision center take the selected rectangle and apply Lemma~\ref{lem:drift}. For a free controller each pure cell gives nondecreasing labels and inherits the upper bounds by the segment argument. For a fixed controller use the vanishing tilt when needed. This gives zero charge. At draws the labels are nondecreasing in expectation, and \eqref{eq:J} holds. Every limiting draw here is degenerate by Lemma~\ref{lem:drawsignal} at the merger, whose negative direction is supplied by Lemma~\ref{geo:motion}. Its more likely successor belongs to the class.

When the Hessian on $W_0$ is positive definite, repeat the expansion of Lemma~\ref{lem:real} with $\theta_0=0$. The child prices converge to $p$ throughout the rectangle. For $g_i>0$ the reset error is $\Delta_i$. For the controller use the square bound with sufficiently large $L_0$, and for the others use $\Exp|\Delta_i|\le C\Exp\Delta_i$ and $\max|\Delta_i|\to0$ on the used cells. The other signs and feasibility follow as before. With a free controller the drift may equivalently be checked separately at each pure cell.

Under failure of positive definiteness use the endpoint argument of Lemma~\ref{lem:real} on this rectangle. Every other initial binding player has strictly inferior alternative labels at the selected product and all controller actions stay in $I_0$. An endpoint tie on an initially safe alternative of a zero-gradient player would give a second signal: if it ever exits $I_0$ its exit probability is bounded below by $b$, and otherwise the alternative is safe against all the original support and the endpoint. In the latter case the two actions of each player form an internal rectangle. For a positive-gradient player the single signal already contradicts the curvature assumption. The decision edges therefore satisfy the hypotheses used in Lemma~\ref{lem:spine}. The preceding retention argument, with zero charge and exact mean inequalities, is uniform over these choices.

Here are the quantifiers for varying centers. At precision $1/m'$ choose a finite cover of $E$. At each decision center shrink the neighborhood until every declared cell $d$ is active and satisfies
\[
 r_j-J_j(hd)<1/m',\qquad |B_i(hd)-B_i(h)|<1/m'
   \quad(i\text{ fixed}).
\]
These equalities hold in the limit at every corner by successive membership of its successor in the class. Require all unilateral protection deficits at the actual choice to be less than $1/m'$ and all earlier menu bounds to hold with a common positive slack $\gamma$. The latter is possible by taking $2\gamma$ smaller than the least difference between the menu allowances and $\eta$. The finite price and cost data and the test comparisons used below can simultaneously be required to differ from their limiting data by less than $1/m'$. The exact drift requirements hold in the same neighborhoods. On tree $j$ use the highest applicable precision index $m'\le j$. It tends to infinity on approach to $E$. No error of size $1/m'$ is summed over dates.

For a limiting declared cell $d$ at $s\in E$ let $y$ be an actual choice in the limit. All cells of its rectangle have successors in $K$ by the displayed inequalities. The mixture $(1-\delta)y+\delta\delta_d$ is a product since only one player can vary. For $0<\delta<\gamma/2$ it meets every old menu bound strictly. Apply the one-step conclusion of Lemma~\ref{lem:stable} at $E_0$, then use each label equality, zero charge and the one-step conclusion successively. Every positive successor lies in $E$, in particular $sd\in E$. Thus all actual declared cells lead into any prescribed old neighborhood after shrinking the starting neighborhood. Formally, for the clopen indicator $R_d$ of declaration and the successor map $f_d$, intersect a neighborhood of $E$ with $\bigcap_d(R_d^c\cup f_d^{-1}(O))$ for the required clopen $O\supset E$. This proof also works for a net of covers with precision tending to infinity. It uses the wider menus of the first construction only for a one-step test.
\end{proof}

\section{Public draws at a merger}\label{sec:fold}

At the first merger the common cost has a negative direction at the meeting price $w$. I now replace each draw in a neighborhood of the class by its more likely edge. The price of the discarded outcome will enter every subsequent promise. I make this change of coordinates once. All later selections, including those made after returning from a new component, take place on copies of these trees.

\subsection{The trees used for the first transfer}

Let $E$ and the actual menus be those of Lemma~\ref{lem:entry}. Use the costs in force at the merger, including the changes of Lemma~\ref{geo:motion}. These changes leave costs at or below the actual cap $r_j$ unchanged. They preserve \eqref{eq:chancecost} by Appendix~\ref{sec:cost}. At $w$ the current threshold and the preceding menu give strict slack for Lemma~\ref{lem:risk}, as detailed in Appendix~\ref{sec:geometry}. In particular $B\le w+\eta\ind$ on $E$. Lemma~\ref{lem:drawsignal} implies $r=0$ there.

For a small $\delta>0$ take a clopen neighborhood $N$ of $E$ within the region of Lemma~\ref{lem:entry}. Require $r(h)<\delta$ there and that the more likely successor at a draw and all declared decision successors be active. The latter requirements follow by the one-step conclusions of that lemma. On a tree starting at an actual history close to $E$, retain all decision cells. At a draw retain just the more likely edge as a row with a single cell and no alternative action for any player. Use \eqref{eq:account} from that starting history. Take as the working region $\mathcal N$ the histories which have stayed in $N$ with $1-P_h\le\delta$ throughout. Keep the data at \emph{every} immediate successor of this region even if it lies outside. Only parents in $\mathcal N$ are needed. On these parents and their immediate successors $P_h\ge1-2\delta$. The menus are the declared decision menus and the compulsory single cells.

\begin{lemma}[Survival on the retained tree]\label{lem:foldsurvival}
The starting history can be chosen so that the probability of remaining in $\mathcal N$ forever is greater than $1/2$ uniformly over the retained menus. For any starting history $h$ in $\mathcal N$ and any strategy on this tree, the probability in the original tree of following the retained edges and remaining in $\mathcal N$ forever is at least $1-\delta$ times the corresponding retained-tree probability. This bound also holds with the further requirement of staying in any specified subset of $\mathcal N$.
\end{lemma}
\begin{proof}
Extend any choices to the original menus until exit from $N$. As the start approaches $E$, Lemma~\ref{lem:entry} gives retention through that exit in every prescribed neighborhood of $E$, uniformly. For clarity, one may stop at exit from a smaller neighborhood first. The probability of such an exit tends to zero by the same lemma. Lemma~\ref{lem:risk} at $w$ makes the probability of ever seeing a less likely outcome before or on exit tend to zero. The probability of reaching the risk cutoff before any such outcome tends to zero as well, by $1-P_h\le\sum_{s<h}r(s)$ and the sum bound. Thus, for a sufficiently close start, under the original law the probability of staying forever without either event exceeds $1/2$. Removing the factors for the more likely edges only increases this probability. Equivalently, on the event of staying through a finite horizon ending at $g$, the density of the original law restricted to retained paths relative to the new law is $P_g/P_h\in[1-\delta,1]$. Pass to the decreasing intersection of these events. This proves both claims.
\end{proof}

\subsection{Prices, labels and costs}

On each working tree put $R=r_j$, constant on the tree, and write
\begin{equation}\label{eq:folded}
 \widehat Q_h=[\widehat B_h-\eta\ind,\ind],\qquad
 \widehat G_h(u)=P_hG_h(F_h^{-1}u)+(1-P_h)R
\end{equation}
at active nodes, using the affine map and labels of \eqref{eq:account}. At a terminal use $\widehat z=\widehat B=F_h(z)+(1-P_h)\eta\ind$ and give this quote cost $P_hG_h(z)+(1-P_h)R$. Take $0<\delta\le 1/8$ and reduce it further as needed. Then $P_h\ge 1-2\delta\ge3/4$, so $3\tau/P_h\le4\tau$. The labels belong to $[0,1]^n$, since the original labels are in $[1/4,3/4]^n$ and $1-P_h\le2\delta$. All inverse prices needed on $[-1,2]^n$ lie in $[-2,3]^n$. We henceforth use $[-1,2]^n$ for relaxed comparisons after the change. All boxes and the small neighborhoods used below lie in this region.

\begin{proposition}[Exact comparison at the first cut]\label{prop:fold}
On $\mathcal N$ the new labels satisfy \eqref{eq:A}. The active prices of cost at most $R$ are exactly the affine images of the old ones. The same concentration near $p$ holds as the neighborhoods shrink to $E$ and $\delta\to0$. Every declared row has an original price table of cost at most $R$ in each child. For all rows \eqref{eq:cost} holds in the new coordinates with uniform positive constants, using the relaxed bounds with $3\tau$ in place of $4\tau$. On a retained draw use $D=0$. On decision rows use the old discrepancy at the inverse mean. These assertions about the cost inequality persist under the subsequent sufficiently small common changes of cost.
\end{proposition}

\begin{proof}
On decision rows the parent and all children have the same $P,Z$. Equation~\eqref{eq:A} is invariant under this common positive affine change of the labels. At a retained draw use \eqref{eq:affinedrift}. For active prices we have \eqref{eq:affinelower} and
\begin{equation}\label{eq:cutexact}
 \widehat G_h(F_h(q))-R=P_h(G_h(q)-R).
\end{equation}
The image of the old box is contained in the new box. Conversely the inverse of a new box price has the required lower bounds. If any coordinate exceeds one its cost is greater than two by Proposition~\ref{prop:cost}, also after the reserved small changes (choose the exclusion with a strict margin). Since $R<1$, this proves the exact assertion. In particular an enlargement at the upper face introduces no cheap price. Concentration follows from \eqref{eq:lock} since $F_h$ tends uniformly to the identity. At an active child take the image in that child's coordinates of its original minimizing quote. At a true terminal use the new payment. At a retained draw the original table has just the quote at $h+$.

For a decision row put $P=P_h$ and let $w_a$ be the inverse prices, using $z$ at terminals. If $u=\Exp w_a$, the new mean differs from $F_h(u)$ by $(1-P)\eta s\ind$. The relaxed hypotheses on the new data imply the old ones with $4\tau$ by \eqref{eq:affinelower} and the bound on $1-P$. With no terminal correction the price variance and $L$ are multiplied by $P^2$. The correction changes both by $O(\delta s)$, by boundedness and conditional expectation. Evaluating the parent cost and discrepancy at the shifted mean also costs $O(\delta s)$ by uniform Lipschitz continuity. Multiply the old inequality by $P$. We can reserve coefficient $1/2$ on the old $L$, and $P/2\le P^2$ for $P\ge1/2$. The errors are absorbed by the terminal premium $Pbs$, after decreasing the uniform constants. This proves the inequality including for arbitrary unused feasible quotes.

At a retained draw $h$ write $r=r(h)$, $q_+=F_{h+}^{-1}(u)$ and $o=o_h$. Then
\[
 F_h^{-1}(u)=(1-r)q_++ro .
\]
The old relaxed bound on $q_+$ follows from the new lower bound. The other quote satisfies $o\ge B_{h-}-\eta\ind$. Thus the old expected label bound holds too. Equation~\eqref{eq:chancecost} gives
\begin{equation}\label{eq:puredraw}
 \widehat G_{h+}(u)-\widehat G_h(u)
 \ \ge\ P_h r(R-G_{h-}(o))\ \ge\ 0 .
\end{equation}
This is exactly the required comparison on a single cell. It persists under any common transformation increasing in cost at fixed price.

On active decision edges the common affine coordinates and $P\ge1-2\delta$ preserve all discrepancy estimates of Appendix~\ref{sec:cost}, including \eqref{eq:grad}. For a small common change on the new tree apply the same Taylor estimate there, with terminal errors bounded by a constant times the size of the change times $s$. Keep fixed positive lower bounds on the constants. If necessary use a smaller lower bound for $b$ in all subsequent tests. The first selection and the curvature test at the first merger were made with the original constants.
\end{proof}

\subsection{Uniformity and the return to the original game}

I now explain how the change of coordinates in Proposition~\ref{prop:fold} affects the rest of the proof.

\emph{Uniform number of minima.}
Pull each coordinate box back under $F_h$ and divide the cost by $P_h$ after subtracting $(1-P_h)R$. Each later common change of cost pulls back to a change on the original fixed grid with a uniformly bounded multiple of its piecewise smooth norm, since the affine maps and their inverses have bounded derivatives. The working boxes pull back into $[-2,3]^n$. The same is true on a fixed small enlargement. Lemma~\ref{lem:rank} therefore gives the same uniform count, also for limiting affine maps. The costs are precompact in $C^2$ by recording $P_h,Z_h,R$ in addition to the old data. In applying higher piecewise norm bounds to a given row, always use its own pulled-back grid.

\emph{A derivative comparison along a prefix.}
Write $A_h^*=1-P_h$. This is a bounded, nondecreasing coordinate along every retained edge. The total variation of $Z_h$ in maximum norm on a prefix is at most the increase of $A_h^*$. At decision rows all uses of the discrepancy, in particular the signal and rare-change arguments, are unchanged. A retained draw has no alternative cell and cannot furnish an action signal. There we use only monotonicity and the following prefix assertion.

\begin{lemma}[Derivatives at the endpoints]\label{lem:foldjets}
Consider prefixes on copies of the retained trees, with active endpoints and active intervening nodes. Suppose that on every edge the pure fixed-quote comparison is available on a fixed ball about $q$, with slack in the original relaxed bounds. Suppose that along the sequence of prefixes the total increase of $A^*$ tends to zero and the endpoint costs at $q$ differ by a quantity tending to zero. Then the first and second derivatives at $q$ at the two endpoints differ by quantities tending to zero. This holds with all allowed common transformations on the copies.
\end{lemma}
\begin{proof}
Pass to a subnet on which the initial affine data and copy transformations converge. The affine data have the same limits throughout each prefix. By monotonicity and a uniform lower bound on the derivative in the cost variable we may first undo all common changes made after \eqref{eq:folded}. Put $q_h=F_h^{-1}(q)$. The sum of the changes in $q_h$ is $o(1)$ in total variation. At decision steps the change in the folded cost at $q$ bounds a fixed positive multiple of the discrepancy at $q_h$. At a retained draw, for each $\ell$ with $P_\ell(q_h)>0$,
\begin{equation}\label{eq:coeffdrop}
 U_{h+,\ell}-U_{h,\ell}\ge-Cr(h).
\end{equation}
Indeed the original more likely label allows the fixed quote $q_h$ within the relaxed bounds for all sufficiently late prefixes, since $q_h-q_{h+}=O(r(h))$. Use the label on the other branch. For each $t$ in the kernel support of this coefficient, quote $t$ on the more likely branch and that label on the other, with the common convolution shift. The change in the mean is $O(r(h))$. The translation comparison and uniform Lipschitz continuity give $V_h(t)\le V_{h+}(t)+Cr(h)$. Integration gives \eqref{eq:coeffdrop}.

Consequently the sum of $P_\ell(q_h)|U_{h+,\ell}-U_{h,\ell}|$ over $\ell$ is bounded by the signed weighted difference plus $Cr(h)$. The signed difference is the change in the original kernel average at $q_h$. The common additions cancel there. The common transformations before \eqref{eq:folded} have cost derivatives bounded above and away from zero. Since $P_h,Z_h$ change by $O(r(h))$, the last bound is at most
\[
 C\big(\widehat G_{h+}(q)-\widehat G_h(q)+r(h)\big).
\]
Now $\sum r(h)\le (A^*_{\rm end}-A^*_{\rm start})/(1-2\delta)$ on this prefix. All pure cost increments are nonnegative. Summing shows that every coefficient whose weight is positive at the limiting inverse price has vanishing total variation, since that weight is bounded away from zero throughout. The remaining weights and their first two derivatives vanish at that limit. The chain rule proves the assertion, also after reapplying the common transformations.
\end{proof}

\emph{Which class is selected.}
At each later entry I localize once more, at the maximum of $A^*$ on the compact set of types with concentrated prices. Appendix~\ref{sec:actions} gives the localization and checks the hypotheses of Lemma~\ref{lem:foldjets}. On any communicating class $A^*$ is constant by monotonicity and reachability. So are the affine data, by the variation bound above. Common costs and derivatives follow directly by the fixed-price argument of Lemma~\ref{lem:common}.

\paragraph{Order of selection.}
For the first transfer, index copies by shrinking neighborhoods of $E$, increasing required precisions in Lemma~\ref{lem:entry}, and $\delta$ decreasing to zero. For each fixed trial ceiling strictly below the merger choose the neighborhood small enough for the strict tests below, then choose a start by Lemma~\ref{lem:foldsurvival}. This works with a further decrease of $\delta$ and a further shrinking of the neighborhood. The working region and its menus on a given copy are fixed before the trial levels on that copy are varied. On it and on all its children the folded data converge uniformly to the original data in labels and in the $C^2$ norm of costs as $\delta\to0$. In particular tests at unused actions keep their own successor boxes in the limit. At a limiting draw the sole cell projects to the more likely child, whose limiting probability is one. All decision cells project to their actual action successors. Thus every limiting row used in the first transfer has exactly the decision data of the original class or a single compulsory cell with successor in that class.

For clarity, an active child outside the working region retains its price box and cost for comparisons. It need never act. One may extend successor maps arbitrarily beyond these boundary data. When several copies are used, regard each as a labeled copy of the retained subtree in its original tree, with the starting history recorded. In particular the preimage of any clopen set of original histories under this projection is clopen. Every later surviving set is inside the working region, and each selected history and its immediate successors are retained with their original projections. After taking a limit of copies keep the disjoint union of the actual copies. No affine map is undone on an actual row. This matters for comparisons at a strict cut. In the rest of the proof suppress hats on these trees. In \eqref{eq:cost} use the relaxed bounds with $3\tau$. Any inference from zero discrepancy to equality of derivatives on an individual edge concerns a decision row with alternative actions. At a compulsory row the fixed-price comparison is \eqref{eq:puredraw}, and the index of the unique action profile is one.

\paragraph{The final comparison.}
If retained choices keep play in the active region forever with positive probability and satisfy $M^{\widehat B}\le\widehat B+\rho\ind/2$ there, the original tree violates \eqref{eq:B} for sufficiently small $\delta$. At a decision node the original gain in labels is exactly the transformed gain divided by $P_h$. At a draw its vector is
\[
 M^B(h)-B_h
 =\frac{\widehat B_{h+}-\widehat B_h}{P_h}
   +r(h)(B_{h-}-o_h-\eta\ind)
 \le\frac{\widehat B_{h+}-\widehat B_h}{P_h}.
\]
Use $\delta<1/4$. On the original tree take the indicated decision choices and extend them arbitrarily off the retained paths. Lemma~\ref{lem:foldsurvival} gives positive probability of the required event from the designated starting history, which has a finite original prefix of positive probability under suitable actions. The affine construction is used to obtain this event. The incentives against all deviations are evaluated on the original tree in Theorem~\ref{thm:tree}.

\section{Moving to a second component}\label{sec:transfer}

The old component is the one containing the current center. The two local sides of the merger have representatives $q^-$ on the old side and $q^+$ on the new side. Only the selected rectangle will change its prices. I say a cell is \emph{marked} if its price is moved to the new side. The marking is a choice of a table for an index calculation. It does not change the feasible actions of any player.

\paragraph{Which cells must move?}
For a controller $k$ with two retained cells, the old strict component cannot meet the plane $q_k=w_k$ when both cells can use its prices at common cost. If $q$ were such a point, quote $w,q$ on the two actions with probabilities $1-t,t$. The label bound at the first action and slack in \eqref{eq:cost} suffice for small $t$. Then $L=0$ and
\[
 \nabla G(w)\cdot(q-w)\le G(q)-G(w)<0 ,
\]
contrary to the face signs. At an ordinary merger Lemma~\ref{lem:signal} gives $v_k\ne0$. Thus the two short arcs are strictly ordered in coordinate $k$. If $k$ was fixed, the old side approaches $\beta_k<w_k$ and is on the lower side. Hence the controller prefers $q^+$. More generally, when two cheaper arcs are separated locally and the Hessian on $v_k=0$ is positive definite, the coordinate is interior and the arcs lie on opposite sides. Indeed the fixed-coordinate slice has a strict local minimum at $w$. If the arcs approached on the same side, points on them with equal nearby coordinate could be joined below the critical level by strong convexity on that slice. I use the same observation for a later merger with a degenerate second derivative.

\begin{lemma}[Transfer of index]\label{lem:transfer}
Let $w$ be a constrained critical point of $G$ on the common box $Q$, with $G(w)=c$. Let each original cell price $o_f$ have cost at most $r<c$. Suppose each cell of the selected rectangle $D$ can quote $w$ at cost $c$ and share the two short arcs. At each corner $a\in D$ assume $M^B(a)\le w+\eta\ind$. Whenever $\partial_jG(w)>0$, assume $B_j=w_j+\eta$ at the parent and that $a$ protects $j$. For every outside unilateral change from $a$ to $f$ by $i$, suppose some feasible test price $u$ has $u_i<w_i$ and is connected to $o_f$ at cost strictly below $c$ in the child box. For a terminal use its payment. Then
\begin{equation}\label{eq:originalgap}
 w_i-o_{f,i}\ \ge\ \frac{c-r}{1+\|\nabla G(w)\|_\infty}.
\end{equation}
Choose $q^-$ and $q^+$ sufficiently close to $w$ along their respective arcs. For every $d\in D$ assume there is a path from $o_d$ to $q^-$ in the box of successor $hd$, with cost at most $c-\delta$ throughout for a common $\delta>0$. Suppose the original equilibrium group in the new component has index zero. If the controller prefers $q^+$, mark any one cell (separate marking). If he prefers $q^-$, mark all cells (simultaneous marking). A singleton is marked separately. There is a $b_0<c$ such that, at every trial level $b_0<t<c$ at which the representatives are separated, the equilibria paying in the new component after marking have index one. For each fixed $\bar c\in(b_0,c)$ the same conclusion holds at all sufficiently close actual rows for $b_0<t\le\bar c$, provided the projected representatives remain separated.
\end{lemma}
\begin{proof}
Consider a unilateral change by $i$ from $a$ to $f$. For each $j\ne i$ with $\partial_jG(w)>0$, protection at the pure corner and feasibility of the replacement price $q$ give
\[
 q_j\ge B'_{f,j}-\eta\ge B_j-\eta=w_j.
\]
If $\partial_jG(w)<0$, the upper face binds, so $q_j\le1=w_j$. Thus each other coordinate contributes nonnegatively to the scalar product in \eqref{eq:rare}. For any feasible $q$ with $q_i=w_i$, the own term and the right side vanish. Hence $G_f(q)\ge c$. The given connected set cannot cross this plane, so $o_{f,i}<w_i$. Apply the inequality again at $o_f$. With $d=w_i-o_{f,i}\in(0,1]$ it gives $c-r\le d^2+|\partial_iG(w)|d$, proving \eqref{eq:originalgap}.

The same conclusion applies when the label bound, protection and comparisons hold initially at a prescribed mixture on $D$, every outside change leaves with probability one, and the corresponding test prices are available cell by cell. For a protected $j\ne i$, take expectations in the first inequality above and use $\Exp B'_{f,j}\ge B_j$ under the change. Move its test prices to the original prices along the child paths. At a first expected tie \eqref{eq:rare} gives a contradiction by the same signs. Weak initial comparisons are strict by this argument as well. To extend them to pure corners vary the controller along a segment. The controller is interior, so his gradient vanishes. Before a first outside tie every positive-gradient player has a unique action and protection by the neighborhood argument using \eqref{eq:A}. Protection persists at a first tie and excludes it. For a singleton table perform the test in that table alone.

Whenever all prices in a homotopy lie below a trial cost $t$, every fixed point satisfies $L=0$, $M^B\le u+\eta\ind$ and $u\in Q_h$, so \eqref{eq:cost} gives $G_h(u)<t$. The fixed points paying in a designated component form a relatively open and closed part of the fixed-point graph. The index convention of Appendix~\ref{sec:initial} proves invariance. This also allows price changes within any of the child components after marking.

To specify how short the arcs must be, choose $\xi,e>0$ with
\[
 2\xi+2e<\frac{c-r}{1+\|\nabla G(w)\|_\infty}.
\]
Take both arcs inside $\|q-w\|_\infty<\xi$. With the representatives fixed, take the paths to $q^-$ and their common cost margin $\delta$. First move all cells of $D$ to $q^-$ along these paths. Then move just the marked cells along the arcs through $w$ to $q^+$. The other cells of $D$ temporarily quote $q^-$. During this second move, if $x(D^c)<e$, the probability that the opponents play outside their part of the rectangle is less than $e$. Changing the prices on $D$ and allowing for these opponents' actions reduces each payoff gap in \eqref{eq:originalgap} by at most $2\xi+2e$. Every outside action is therefore strictly inferior to the corresponding inside action. Thus fixed points either stay on $D$ or have $x(D^c)\ge e$. The latter satisfy
\[
 G_h(u)\le c-e(c-r)+o(1)
\]
uniformly along the middle motion, by \eqref{eq:cost}. The error permits projection of the arcs into nearby child boxes. Use a common projection into their intersection on $D$ and perturb the endpoints slightly inward when necessary. Strict endpoint preferences persist. Choose $b_0<c$ above this cost bound, both endpoint costs and the uniform path costs. For every $b_0<t<c$ with the required separation, the index outside the rectangle in the new component remains constant.

At a common price $w$ the projection map takes a neighborhood of the rectangle face into the face. In each simplex the projection threshold on the face is the common payoff of its actions and all other scores are strictly lower. This property persists in a neighborhood by compactness. Straight-line deformation to a constant in the face has no boundary fixed point there, so the local index is one. The same index holds for the nearby endpoints. Initially all fixed points on the face pay $q^-$. At the end they pay $q^+$, by the controller's strict preference and the marking rule. Return the unmarked cells to their old prices along the first paths. The gain in the new component is exactly one.
\end{proof}

At first entry use Lemma~\ref{lem:entry} on decision rows and the trees of Appendix~\ref{sec:fold}. At a retained draw the limiting rectangle has one cell. Its successor is in the class, so the original quote tends to $p$, and it has the same costs along the strict path and the short arcs. There are no outside actions. The unique equilibrium pays the assigned quote, with index one. The comparison of the two boxes follows from \eqref{eq:affinedrift} and \eqref{eq:puredraw}. Since the finitely many removal levels are strictly below $c$, choose
\[
 \max\bigl(\{m\}\cup\{\lambda_s:1\le s\le R\}\bigr)<\Gamma<c .
\]
The original external prices have cost at most $m$. The prices in \eqref{eq:removed} and their connected witnesses also have cost below $\Gamma$ before adjustment. The strict adjustments at each center can be undone in the same child box. At a pure corner a unilateral change outside $D$ is unsafe, so the adjusted comparisons and protection required for \eqref{eq:originalgap} hold. The resulting margin at original prices is uniform even if the adjustments are not. For a still free player the unadjusted expected comparison at his minimizing coordinate point has margin at least $(c-\Gamma)/(1+\sup\|\nabla G\|_\infty)$ by \eqref{eq:rare}. For a fixed player keep the weak comparison. Include these finite tests when shrinking the covers of Lemma~\ref{lem:entry}. The limiting connected witnesses may be taken in the Hausdorff metric.

The original internal prices converge to $p$. A fixed strict path from $p$ to $q^-$ projects to the actual boxes with a short segment at the starting end. All original equilibrium means are affordable and converge to $p$ by \eqref{eq:lock} and \eqref{eq:cutexact}, so the original index on the other side is zero. For each fixed $\bar c\in(b_0,c)$ close enough to $c$, separation at $\bar c$ persists on shrinking the neighborhood whenever the two sides are separated in the limiting parent boxes at $c$. Otherwise a compact connected limit of connecting paths at cost at most $\bar c$ connects them below $c$. The same argument, \eqref{eq:lock} and the exact cutoff in Proposition~\ref{prop:fold} exclude prices of cost at most the actual cap $r_j$ on the new side. The actual menu is fixed throughout the trial interval $(b_0,\bar c]$. This order of choices will matter when $\bar c$ increases to $c$.

\section{Choosing a common price on the new side}\label{sec:select}

What if the minimum cost in the new component barely exceeds the upper bound on the costs of the old quotes? I first select a price on one tree. I then show how to make the selection across copies of the tree even as this gap tends to zero.

\subsection{The set of histories used for the optimization}

Let $\mathcal N$ consist of active histories. At $h\in\mathcal N$ let $D_h$ be a rectangle of active cells on which at most one player has more than one action. The entry menu $\mathcal C_0(h)$ consists of a nonempty family of distributions on $D_h$ under separate marking and of all distributions on $D_h$ under simultaneous marking. Each such distribution is a product action. Suppose that from some actual history the probability of staying in $\mathcal N$ forever has a positive lower bound common to all strategies using these menus. Put
\[
 Y(h)=\inf_{\sigma}\Pr_{\sigma,h}\{\text{stay in }\mathcal N\text{ forever}\},
 \qquad W=\{h:Y(h)>0\},
\]
where $\sigma$ ranges over those strategies and $Y=0$ off $\mathcal N$. In particular $W$ is nonempty. For every $y\in\mathcal C_0(h)$,
\begin{equation}\label{sel:survive}
 Y(h)\le\mathbb E_yY(ha),\qquad
 Y(h)\le Y(hd)\quad\text{if the pure cell }d\text{ is allowed}.
\end{equation}
Indeed, follow $y$ by a continuation within $\epsilon$ of the infimum separately at every successor and let $\epsilon$ decrease to zero. Thus at $h\in W$ at least one declared cell leads to $W$ under separate marking, and every declared cell does so under simultaneous marking. The set $W$ is fixed before choosing a price or a trial level.

Here are the other data used in the selection. Let $r$ bound the costs of the old quotes, including the payments at terminals. Fix $b_0<\bar c$, $\zeta>0$ and, at each $h\in W$, a reference price $q_h^0\in Q_h$ with $G_h(q_h^0)\le b_0-\zeta$. For $b_0<t\le\bar c$ let $V_h(t)$ be the component containing $q_h^0$ of $\{G_h<t\}\cap Q_h$. I use the following two properties of entry.
\begin{enumerate}
\item $G_h>r$ on $V_h(\bar c)$ for every $h\in W$.
\item Under separate marking one may mark any single $d\in D_h$ with $hd\in W$. Under simultaneous marking one marks $D_h$. For each such table the index of the equilibria paying in $V_h(t)$ is nonzero when the marked prices are in $V_{hd}(t)$ and the other cells use their old quotes.
\end{enumerate}
The second property uses Lemma~\ref{lem:transfer} and continuation of the index from the representative prices. All actions remain available for deviations. I require the index only for actual parent histories and eligible markings. Each component here is relatively open and path connected, since intersections of sufficiently small balls with a box are convex. Its relative boundary has cost $t$. Consequently $G_h-r$ has a positive minimum on $\overline{V_h(t)}$ at each individual history.

I record $Q_h,q_h^0,G_h$ and $\overline{V_h(t)}$ in the type of a history, in addition to the row data used previously. Closed sets are recorded in the Hausdorff metric on nonempty compact subsets of the common price box. Costs are uniformly bounded and precompact in the uniform norm by Appendix~\ref{sec:cost}. Thus minima on the recorded sets are continuous in these data. A type attaining the supremum of the row minima will be called maximizing for that objective. Whenever a price in a recorded component has a fixed positive gap below the boundary cost, a relatively open ball of uniform radius about it belongs to the component at actual histories. This follows from uniform continuity and the segment to the center of the ball. For limiting data the corresponding relative ball lies in the recorded closed set, by coordinatewise projection into the approximating boxes.

\subsection{Selection on one tree}

Fix an integer $L\ge N+2$ with $N$ as in Lemma~\ref{lem:rank}. All smooth directions can be taken arbitrarily small through order $L+1$ on a fixed compact neighborhood of the price box. Let $\chi$ be a smooth function with values in $[0,1]$ equal to one up to $b_0-\zeta/2$ and zero from $b_0-\zeta/4$ onwards. I use it to leave an entire band below $b_0$ unchanged.

I recall a consequence of the derivative argument of Lemma~\ref{lem:rank}. Let $\mathcal T$ on the continuous functions of price be monotone, translation equivariant and $1$-Lipschitz in the uniform norm. Arbitrarily close to any smooth direction in the above smooth norm there is a smooth $\psi$ at which all directional derivatives exist and are given by a single probability measure $\mu$.

Indeed, add a random series of monomials with independent uniform coefficients, scaled to converge in every smooth norm and to have the required size. Conditional on the tail, Rademacher's theorem gives differentiability in every finite initial block almost surely. The resulting linear functional extends from the polynomials by the uniform bound on the change of any difference quotient when its direction is changed. Positivity and translation by constants give the probability measure. The same argument and Fubini's theorem give an arbitrarily small common translation of any smooth line segment for which this conclusion holds at almost every point on the translated segment. The differentiability conditions on each finite block are measurable by testing rational differences and using Lipschitz continuity.

If $\mathcal T(\psi')\ge\min_F(f+\psi')$ for a continuous $f$ on a compact $F$, with equality at $\psi$, then
\begin{equation}\label{sel:support}
 \operatorname{supp}\mu\subseteq\arg\min_F(f+\psi).
\end{equation}
Indeed, for each continuous direction $d$, the right derivative of the minimum is the minimum of $d$ over the minimizing set and the left derivative is its maximum there. This follows by taking limits of minimizing prices for the perturbed objectives. The derivative of $\mathcal T$ lies between these two values. Apply this comparison to the distance from the minimizing set.

\begin{lemma}[Concentration on actual histories]\label{sel:single}
Fix $t$ and write $P_h=V_h(t)$. By an arbitrarily small common change of cost one can arrange that all maximizing types for the minima on $\overline{P_h}$ have a common minimizing price $p$. Their common minimum strictly exceeds a uniform upper bound for the costs of unmarked quotes on this tree. There are further common changes tending to zero, with new suprema of minima tending to the first supremum, and actual histories $h_j\in W$ at which every price in $\overline{P_{h_j}}$ costing at most the new supremum converges to $p$, with cost converging to the first supremum. At every history in $W$ this set of prices is nonempty, compact and contained in $P_h$.
\end{lemma}
\begin{proof}
Put $g_h=G_h-r$ and $R_0=\sup_{h\in W}\min_{\overline{P_h}}g_h>0$. Apply the derivative argument to
\[
 \mathcal T(\varphi)=\sup_{h\in W}\min_{\overline{P_h}}(g_h+\varphi)
\]
near a small strictly negative constant. Choose $\varphi<0$ with $\|\varphi\|_\infty<\min(\zeta,R_0)/8$. Write $R=\mathcal T(\varphi)>0$. Every maximizing type gives a lower bound on $\mathcal T$ by its own minimum for all directions, by approximation with actual histories. Choose $p$ in the support in \eqref{sel:support}. At all nodes implement the change by adding $\chi(G_h)\varphi$ to the cost. The reference bound shows that all minima and all prices costing at most $r+R$ lie where $\chi=1$. Unmarked quotes still cost at most $r$.

Take smooth $f_j\ge0$ supported in the $1/j$-ball about $p$ with $a_j=\int f_j\,d\mu>0$. For sufficiently small $u_j>0$,
\[
 R_j=\mathcal T(\varphi-u_j f_j)<R-u_j a_j/2,
 \qquad \|u_j f_j\|_{C^{L+1}}<1/j .
\]
Choose an actual $h_j$ whose minimum before this last change exceeds $R-u_j a_j/4$ in the translated units. Outside the support of $f_j$ no price there can meet the new bound. All prices meeting it cost at least $R-u_j a_j/4-u_j\|f_j\|_\infty$ in those units. The reference and boundary bounds persist, giving the remaining assertions.
\end{proof}

\begin{lemma}[Localization and survival]\label{sel:product}
For the selection just obtained, or any selection with the same conclusions, translate costs by a fixed number between the upper bound for unmarked costs and the supremum of minima. Denote the translated costs on the perturbed copies by $G_h^j$ and their suprema by $R_j\to R>0$. Discard finitely many copies so all unmarked costs are nonpositive. With $0<\alpha<b/4$ define the affordable sets and the minima $J_j$ by \eqref{act:affordable} below. There are $0<s_j<R_j$ tending to $R$ such that
\[
 U_j(h)=Y(h)(J_j(h)-s_j)_+ \quad(h\in W),\qquad
 U_j=0\quad\text{off }W,\qquad M_j=\sup_h U_j(h)>0 .
\]
Under separate marking retain the entry menu. Under simultaneous marking allow every distribution $y$ on $D_h$ with $\mathbb E_y J_j(ha)\ge J_j(h)$. These choices are nonempty when $U_j>0$. Stopping at zero, $U_j$ is a submartingale for every such strategy. The compact class on the labeled copies specified by $1/j=0$ and $U_j/M_j=1$ is nonempty and stable for these choices. There all affordable prices tend to $p$ and their costs tend to $R$.
\end{lemma}
\begin{proof}
For each affordable $q$, the definition of the minimum gives
$\alpha\|q-p\|^2+R_j-G_h^j(q)\le R_j-J_j(h)$.
Concentration at $h_j$ gives $J_j(h_j)\to R$, so choose $s_j<J_j(h_j)$ tending to $R$. For a permitted marked set $S$ use minimizing child prices for $J_j$ there. Take an equilibrium paying $u\in P_h$ by the index property. It has $L(x,w)=0$ and $M^B\le u+\eta\mathbf 1$ by best response. From \eqref{eq:cost}, $u$ is affordable. Subtract $\alpha\|u-p\|^2$ and use
$\mathbb E_x\|w_a-p\|^2=\|u-p\|^2+\mathbb E_x\|w_a-u\|^2$.
The unmarked terms after subtraction are nonpositive. This gives \eqref{act:J} below, in particular
\[
 J_j(h)\le\sum_{d\in S} x(d)J_j(hd).
\]
For $J_j(h)>0$ it follows under separate marking that $J_j(hd)\ge J_j(h)$ on every declared edge leading to $W$, by testing each separately. Under simultaneous marking $x(D_h)>0$ and $x(\cdot\mid D_h)$ is a product distribution satisfying the required inequality. In the first case the second factor of $U_j$ is nondecreasing on each edge with $Y'>0$, and the first is nondecreasing in expectation by \eqref{sel:survive}. In the second case the first is nondecreasing on each edge, and the second in expectation by convexity.

The supremum on each copy is positive since $Y(h_j)>0$. Taking histories arbitrarily close to these suprema proves nonemptiness. By compactness every neighborhood of the stated class contains $\{1/j<e,\ 1-U_j/M_j<e\}$ for some $e>0$. The probability of ever reaching $1-U_j/M_j\ge e$ is at most its initial deficit divided by $e$, by the maximal inequality for nonnegative supermartingales. This proves stability for all the indicated strategies. On the class $J_j\to R$ since $s_j<J_j\le R_j$ whenever $U_j>0$. The price estimate gives the conclusion.
\end{proof}

In fact every limit of histories in $W$ with $j\to\infty$ and $J_j\to R$ projects to a maximizing type for the cost before the concentrating changes. The minimum of $G_h^j$ on $\overline{P_h}$ lies between $J_j(h)$ and $R_j$, since any minimizing price is affordable. Uniform convergence of the costs and continuity of the minimum on recorded sets give the claim. This argument requires no common positive lower bound on the $M_j$. Appendix~\ref{sec:actions} deals separately with the choice of actual distributions satisfying the protection requirements.

\subsection{A choice uniform in the size of the cost difference}

Index copies by $\nu$. The entry properties hold on each with the same $b_0,\zeta$, with $r_\nu,\bar c_\nu,W_\nu$ allowed to vary and with bounded costs and levels. Fix an integer $P>L+3$. Write $g_h=G_h-r_\nu$ on copy $\nu$, and define
\begin{equation}\label{sel:root}
 T_\nu(t,\psi)=
 \sup_{h\in W_\nu}\min_{q\in\overline{V_h(t)}}
       \big\{g_h(q)^{1/P}+\psi(q)\big\}.
\end{equation}
The functions $T_\nu$ decrease weakly in $t$ and are $1$-Lipschitz in the uniform norm of $\psi$. For all sufficiently small $\psi$ the minima occur where $G_h<b_0-\zeta/2$. In fact the root function has a uniformly positive increase for an increment of $\zeta/2$ in its argument on the bounded range in question. This gives a uniform comparison with $q_h^0$.

For $\lambda>0$ write
\[
 A_\lambda(g)=g^{1/P}-\lambda^2g^{-1/P}\quad(g>0),\qquad
 F_\lambda(v)=\left(\frac{v+\sqrt{v^2+4\lambda^2}}2\right)^P .
\]
The inverse $F_\lambda$ is strictly positive on the whole real line. Let $T_{\nu,\lambda}$ denote \eqref{sel:root} with $A_\lambda(g_h)$ in place of $g_h^{1/P}$. For each fixed $\nu,t,\psi$,
\begin{equation}\label{sel:pointwise}
 T_{\nu,\lambda}(t,\psi)\uparrow T_\nu(t,\psi)
                          \quad(\lambda\downarrow0).
\end{equation}
Indeed, first choose one actual history whose unregularized minimum is within $\epsilon$ of the supremum. On its compact set the positive minimum of $g_h$ gives uniform convergence. Monotonicity and the upper bound finish the argument.

\begin{lemma}[Change of cost]\label{sel:change}
Take $0<\lambda\le1$ so small that $\theta=T_{\nu,\lambda}(t,\psi)$ lies in a fixed bounded interval, as is possible by \eqref{sel:pointwise}. Put $d=F_\lambda(\theta)$ and use at every node, including terminals at their payments,
\begin{equation}\label{sel:transform}
 \widetilde G_h(q)=G_h(q)-\chi(G_h(q))
             \big[F_\lambda(\theta-\psi(q))-d\big].
\end{equation}
For sufficiently small $\psi$ this change satisfies the bounds of Appendix~\ref{sec:cost} uniformly in $\nu,t,\lambda$ and preserves every sublevel at and above $b_0-\zeta/4$. The supremum of the minima of $\widetilde G_h$ on the recorded components is $r_\nu+d$. Every old unmarked quote has transformed cost at most
\begin{equation}\label{sel:gap}
 r_\nu+d-\min_q F_\lambda(\theta-\psi(q))<r_\nu+d ,
\end{equation}
where the minimum ranges over the common compact price box. For fixed parameters the maximizing types and their minimizing prices agree for the two objectives $A_\lambda(g_h)+\psi$ and $\widetilde G_h$.
\end{lemma}
\begin{proof}
The identity $F_\lambda(v)=\lambda^P F_1(v/\lambda)$ and
\[
 |F_1^{(i)}(z)|\le C_i(1+|z|)^{P-i}
                 \qquad(0\le i\le L+2)
\]
bound these derivatives of $F_\lambda$ uniformly on compact intervals. For $z\ge1$ factor $z^P$ out of the formula for $F_1$ and use a smooth function of $1/z$. For $z\le-1$ rationalize the base as $2/(\sqrt{z^2+4}-z)$ and factor out $|z|^{-P}$. Thus the change as a function of price and cost has $C^{L+1}$ norm at most $C\|\psi\|_{C^{L+1}}$. It is increasing in the cost variable after addition to the identity, and is the identity above the cutoff. This proves the sublevel assertion and retains the cost inequality, with the common positive constants reserved there.

Comparison with the reference gives
$\theta\le A_\lambda(b_0-\zeta-r_\nu)+\|\psi\|_\infty$.
The argument of $A_\lambda$ is positive by entry. Applying $F_\lambda$ to $\theta-\|\psi\|_\infty$ gives
\[
 r_\nu+d\le b_0-\zeta+C\|\psi\|_\infty .
\]
Thus every price of transformed cost at most $r_\nu+d$, and every transformed minimizer by comparison with the reference, lies where $\chi=1$. The minimizers of the regularized objective lie there as well, since the increase of $A_\lambda$ dominates the increase of the root. In this region
\[
 \widetilde G_h(q)-r_\nu-d=g_h(q)-F_\lambda(\theta-\psi(q)).
\]
This has the sign of $A_\lambda(g_h(q))+\psi(q)-\theta$ on the component. For an unmarked quote use $G_h\le r_\nu$ directly to obtain \eqref{sel:gap}.

Every row has a price of transformed cost at most the asserted supremum by the sign comparison. If the regularized minimum is at least $\theta-\epsilon$, then at any transformed minimizer $q$ one has $g_h(q)\ge F_\lambda(\theta-\psi(q)-\epsilon)$. The transformed minimum therefore tends to the asserted supremum as the regularized minimum tends to $\theta$. Conversely if the regularized minimum is at most $\theta-\epsilon$, evaluating at its minimizer leaves a gap at least
\[
 \min_q\big[F_\lambda(\theta-\psi(q))
            -F_\lambda(\theta-\psi(q)-\epsilon)\big]>0.
\]
This proves equivalence of maximizing nets for fixed parameters. On such a net $g_h$ is bounded away from zero on the entire recorded set, since $A_\lambda(g)$ tends to $-\infty$ at zero and the regularized minima are bounded below. I may therefore pass to either objective in the limit. Equality in the sign comparison identifies both minimizing sets.
\end{proof}

In particular, at a direction where $T_{\nu,\lambda}(t,\cdot)$ has derivative measure $\mu_\nu$, any $p_\nu\in\operatorname{supp}\mu_\nu$ is a common minimizer for the transformed maximizing types. Indeed each such type furnishes a lower bound on the functional for all directions by the last paragraph of the proof, so \eqref{sel:support} applies. To obtain the actual histories of Lemma~\ref{sel:single}, perturb the direction by $-u_j f_j$ as in that lemma, now at $p_\nu$, and recompute both $\theta_j$ and $d_j$ in \eqref{sel:transform}. Choose an actual history with old regularized minimum above $\theta-u_j a_j/4$ while $\theta_j<\theta-u_j a_j/2$. By the sign comparison every newly affordable price there lies in the support of $f_j$. The old transformed minima tend to $r_\nu+d$ by Lemma~\ref{sel:change}. The new costs converge uniformly to the old transformed costs, so the new affordable prices have costs converging to the same number. The further changes tend to zero in $C^{L+1}$ for fixed $\nu,t,\lambda$. 

For fixed $\nu,t,\lambda$ put $\delta_*=\min_q F_\lambda(\theta-\psi(q))>0$. By \eqref{sel:gap} all unmarked costs are at most $r_\nu+d-\delta_*$. The supremum of the minima is $r_\nu+d$. Translate by $r_\nu+d-\delta_*/2$. For all sufficiently large $j$, uniform convergence leaves the unmarked costs negative and the translated supremum positive, as required by Lemma~\ref{sel:product}. This comparison is with the supremum over histories. An individual history may have a smaller minimum. This translation is only for comparing costs on that tree. All path statements below use untranslated costs.

\Needspace{12\baselineskip}
\subsection{Paths to the reference price}

\begin{lemma}[Choice from below]\label{lem:left}
Suppose $\bar c_\nu<c$ and $\bar c_\nu\to c>b_0$ along a given ultrafilter $\mathcal U$ on the copies. On each copy the entry conditions hold for $b_0<t\le\bar c_\nu$, with the same $W_\nu$ throughout that interval. I may repeat copies with additional integer labels. There are
\[
 b_0<c_\nu\le\bar c_\nu,\qquad c_\nu\to c,\qquad
 \psi_\nu\to\psi\ \text{in }C^{L+1},\qquad
 0<\lambda_\nu\to 0,
 \qquad p_\nu\to p
\]
with the directions arbitrarily small, such that on each copy the selection of Lemmas~\ref{sel:single} and~\ref{sel:product} is available at $t=c_\nu$ through \eqref{sel:transform}, with common price $p_\nu$. There is a $\delta_*>0$ such that on a $\mathcal U$-large set of copies every maximizing type on that copy admits a path in its private box joining its reference price to $p_\nu$ with both original and transformed cost strictly below $c-\delta_*$. The margin can be reduced to allow the subsequent concentrating changes and nearby actual histories with endpoints approaching the indicated prices.
\end{lemma}
\begin{proof}
Extend $T_\nu(t,\psi')$ constantly above $\bar c_\nu$ and define
\[
 T_\infty(t,\psi')=\lim_{\mathcal U}T_\nu(t,\psi'),\qquad
 T^-(\psi')=\lim_{t\uparrow c}T_\infty(t,\psi').
\]
The second limit exists by monotonicity. Both functionals of $\psi'$ are monotone, translation equivariant and $1$-Lipschitz. Choose $b_0<t_m\uparrow c$ and a countable uniformly dense family $(\psi_i)$ of continuous functions on the price box. For each $m$ the conditions
\[
 \bar c_\nu\ge t_m,\qquad
 |T_\nu(t_m,\psi_i)-T_\infty(t_m,\psi_i)|<1/m
                 \quad(1\le i\le m)
\]
hold on a $\mathcal U$-large set. If necessary replace the index by pairs of the original index and an integer with an ultrafilter projecting to $\mathcal U$ and with the integer tending to infinity. Such an ultrafilter extends the filter of products of large sets and integer tails. Use the largest $m$ bounded by this integer for which all conditions through $m$ hold. I can discard the exceptional set on which the first condition group fails. Then $m=m(\nu)\to\infty$ and $c_\nu=t_{m(\nu)}$ satisfies
\begin{equation}\label{sel:left}
 \lim_{\mathcal U}T_\nu(c_\nu,\psi')=T^-(\psi')
             \qquad\text{for every continuous }\psi'.
\end{equation}
Indeed this holds first on the dense family and then by the Lipschitz bound. All earlier limits are preserved under this repetition of actual copies.

Choose an arbitrarily small smooth $\psi$ where $T^-$ has derivative measure $\mu$, and $p\in\operatorname{supp}\mu$. I next select parameters on each tree so that
\begin{equation}\label{sel:regularlimit}
 \theta_\nu=T_{\nu,\lambda_\nu}(c_\nu,\psi_\nu)
                   \longrightarrow T^-(\psi)
\end{equation}
and the derivative measure at $\psi_\nu$ has a support point $p_\nu\to p$. Given $e>0$, choose a nonnegative smooth $f$ supported within distance $e$ of $p$ with $\int f\,d\mu>0$. For some $u>0$ with $u\|f\|_{C^{L+1}}<e/4$, the difference of $T^-$ between $\psi+uf$ and $\psi$ is strictly positive. By \eqref{sel:left} this remains true on a large set of copies for $T_\nu(c_\nu,\cdot)$. On each such copy use \eqref{sel:pointwise} at the two endpoints to choose $0<\lambda_\nu<\min(1,e)$ preserving this strict difference and changing the value at $\psi$ by less than $e$.

Translate the segment by a smooth function of norm less than $e/4$, keeping the strict difference and ensuring the simultaneous directional derivative property almost everywhere there. The restriction to the segment is Lipschitz, hence absolutely continuous. Its derivative in direction $f$ is strictly positive at some point $\psi_\nu$ with the simultaneous derivative property. The representing measure has a support point $p_\nu$ in $\{f>0\}$. Use the preceding integer construction for $e=1/m$ and the corresponding large sets. The Lipschitz bound proves \eqref{sel:regularlimit}, with $\psi_\nu\to\psi$ and $p_\nu\to p$. Lemma~\ref{sel:change} and the construction following it give the asserted choices on each fixed copy.

Consider now any choice of a maximizing type on each copy. Take its ultralimit $s$, writing $Q_s,q_s^0,G_s$ for the limiting data, $r=\lim_{\mathcal U}r_\nu$ and $g_s=G_s-r$. Let $V_s$ be the component of $\{G_s<c\}\cap Q_s$ containing $q_s^0$. I keep this component distinct from the Hausdorff limit of the recorded closed sets. I first claim that
\begin{equation}\label{sel:lower}
 g_s\ge0,\qquad g_s^{1/P}+\psi\ge T^-(\psi)
                            \quad\text{on }\overline{V_s}.
\end{equation}
For $q\in V_s$ take a path from the reference to $q$ in $V_s$. Its compact image has maximum cost strictly below $c$. Project it coordinatewise into the boxes of the chosen types, joining its starting points to their actual reference coordinates by short segments. These paths have cost below $c_\nu$ on a large set of copies. On any one copy the strict component of the reference in a limiting type is contained in its recorded closed set. Indeed the same projection and short segments along a fixed strict path in that type approximate its endpoint by points of the corresponding actual components. Thus the projected endpoints on the chosen types belong to their recorded sets. On these sets $g>0$ and $g^{1/P}+\psi_\nu\ge A_{\lambda_\nu}(g)+\psi_\nu\ge\theta_\nu$. Taking limits proves \eqref{sel:lower} first on $V_s$, then on its closure by continuity.

For the opposite comparison fix any continuous $\psi'$ and $b_0<t<c$. For each sufficiently late copy, approximate the chosen type by actual histories in $W_\nu$. At each such history take a minimizer of the unregularized objective on $\overline{V_h(t)}$. Its value is at most $T_\nu(t,\psi')$. Keep the minimizer and this compact connected set together, first taking a cluster point along the approximating histories on that copy and then the ultralimit across copies. Connectedness is preserved under Hausdorff limits, since disjoint open neighborhoods of a separation of a compact limit would separate every sufficiently close set meeting both. The resulting connected set contains $q_s^0$ and the limiting minimizer and has $G_s\le t<c$. It therefore lies in $V_s$. Passing to the cost bound gives
\[
 \min_{\overline{V_s}}(g_s^{1/P}+\psi')\le T_\infty(t,\psi').
\]
Letting $t\uparrow c$ gives the upper bound $T^-(\psi')$, with equality at $\psi$ by \eqref{sel:lower}. Consequently \eqref{sel:support} places $p$ in the minimizing set on $\overline{V_s}$. Comparison with $q_s^0$ as in \eqref{sel:root} gives $G_s(p)<b_0-\zeta/2$. Hence $p\in V_s$, since the component is relatively closed in the strict sublevel.

For uniformity, on each copy take the supremum over its maximizing types of the infimum, over paths joining their indicated endpoints, of the maximum original cost on the path. These numbers are bounded since the boxes are convex. Choose a type within a vanishing error of the supremum on each copy. The preceding argument gives a strict path for their limit. Projecting this one compact path and joining both endpoints by short segments gives a uniform strict margin for the chosen types on a large set of copies. The supremum has the same bound after reducing the margin. Choose $\delta_*<\zeta/8$ smaller still. The change \eqref{sel:transform} and its concentrating versions preserve the entire strict sublevel at $c-\delta_*$. The projection and segment argument also permits nearby actual data with nearby feasible endpoints. On a fixed copy this last assertion applies uniformly near the compact set of maximizing types, by a finite cover. The required proximity can depend on that copy.
\end{proof}

For an interior choice of a level in a common open interval of admissible levels, the same conclusion holds at any common continuity point $c$ of $T_\infty(\cdot,\psi')$. All but countably many levels qualify, by monotonicity for the dense family and the Lipschitz bound for the remaining directions. One may take $c_\nu\to c$ through continuity points on the individual copies, again avoiding a countable set on each. Squeezing between two fixed levels approaching $c$ from either side then gives \eqref{sel:left}. The endpoint argument in Lemma~\ref{lem:left} uses only the limit from below.

\paragraph{Unused prices and the order of the choices.}
A path to an arbitrary marked price in $V_{hd}(c_\nu)$ can have a maximum tending to $c$. The following weaker assertion suffices for such prices. Suppose that in the limiting successor box a separating slice $q_k=w_k$ has cost at least $c$ everywhere and the reference has $q_k^0<w_k$. For each fixed $\bar c<c$, first restrict the actual rows so that the slice has cost strictly above $\bar c$ in every relevant successor box and the reference is on the same strict side. Otherwise a cluster point of offending prices would contradict the limiting inequalities. Impose this restriction together with the entry requirements for that trial ceiling, then fix the menus, survival function and $W_\nu$, and only then select $c_\nu\le\bar c_\nu$ by Lemma~\ref{lem:left}. Any finite family of these restrictions can be imposed together. No restriction is needed on the probabilities assigned to the cells in the eventual play.

A path from the reference to the marked price below $c_\nu$ stays on the indicated side by the intermediate value theorem. The Hausdorff limit of its compact image joins the limiting endpoints in a compact connected set of cost at most $c$ in $q_k\le w_k$. The reversed inequality follows by the same argument. The slice bound used in this application is established in \eqref{geo:global} below.

When a uniformly bounded number of subsequent operations is performed on each copy, one may list their levels in order, padding the list with an isolated symbol for absent operations. Take limits of this finite list before choosing the last fixed interval below $c$. If $t_0<c$ is above all limiting levels strictly below $c$, every fixed interval $[t_1,t_2]\subset(t_0,c)$ contains no operation on a large set of copies. This is the order in which I will use strict components below $c$ while retaining the weak connections just described.

\section{Actions in a new component}\label{sec:actions}

Which actions does the controller actually take? Three choices enter the argument. A table of prices determines the index. A second set of prices bounds what a player can gain by deviating. A product distribution determines play. Selecting one cell in the first table leaves the probability of every action in the third choice unchanged.

\subsection{Entry and the limiting row}

Fix one tree in the selection of Appendix~\ref{sec:select}. Let $D$ be the declared rectangle of a row. If the cells in $D$ differ, they differ only in the action of one player, whom I denote by $k$. Identify distributions on $D$ with product actions. Write $Y$ for the infimum of the probabilities of staying in the prescribed neighborhood forever over all strategies using the entry menus. Set $Y=0$ outside the neighborhood. On $\{Y>0\}$ there are two rules.
\begin{enumerate}
\item With separate marking, every declared cell $d$ with $Y(hd)>0$ can be marked by itself. The actual menu consists of a specified distribution or of the entire simplex on a specified set of pure actions. For each allowed $y$, $\mathbb E_yY(hd)\ge Y(h)$.
\item With simultaneous marking, mark all of $D$. Every distribution on $D$ was allowed when defining $Y$. Thus $Y(hd)\ge Y(h)$ for each $d\in D$.
\end{enumerate}
These inequalities follow by continuing with a strategy arbitrarily close to the infimum separately at each successor. The second inequality also holds at every individually allowed pure action under the first rule.

Translate costs on this tree by a common constant so that the costs of unmarked quotes are at most zero and the new supremum of minima is $R>0$. The strict gap is needed only on this tree. Use the localizing perturbations indexed by $j$ of Appendix~\ref{sec:select}, with costs $G_h^j$ and suprema $R_j\to R$. The translation can be fixed with a strict margin before these perturbations. In the designated open component $P_h$, put
\begin{equation}\label{act:affordable}
 \mathcal A_j(h)=\{q\in P_h:G_h^j(q)\le R_j\},\qquad
 J_j(h)=\min_{q\in\mathcal A_j(h)}
       \big\{G_h^j(q)-\alpha\|q-p\|^2\big\}.
\end{equation}
Here $p$ is the selected common price and $0<\alpha<b/4$ may be decreased. At each marked successor choose a minimizing quote $q_d$ in \eqref{act:affordable}. At every other cell retain that cell's previous original quote. Call the resulting table the \emph{original table of this component}. Separate marking gives one such table per eligible cell. All statements about $Y(hd)>0$ refer to the clopen extension of the indicator of this event on histories.

In the compactification of the disjoint union let $K_0=\{1/j=0,\ J=R\}$ on the closure of $\{Y>0\}$, where $J$ extends $J_j(h)$. This compact set is nonempty by the concentrating histories of Appendix~\ref{sec:select}. For every affordable price,
\begin{equation}\label{act:lock}
 \alpha\|q-p\|^2+R_j-G_h^j(q)\le R_j-J_j(h).
\end{equation}
Consequently the definition of $K_0$ is the same for every fixed positive $\alpha$. At each of its types the price $p$ is a local minimum on the private box. Indeed, an affordable price converges to $p$, and the separation in cost from the component boundary and uniform continuity put a fixed small relative ball about that price inside $P_h$. Projecting any strictly cheaper nearby point into the approximating boxes would contradict \eqref{act:lock}. The minimum is isolated by Lemma~\ref{lem:rank}, since every other point of equal cost in a sufficiently small neighborhood would itself be a local minimum.

On this compact set put
\[
 a^*=\max_{K_0}A^*,\qquad K^{\max}=\{s\in K_0:A^*(s)=a^*\},
\]
where $A^*=1-P$ is the mass recorded in Appendix~\ref{sec:fold}. This coordinate is inherited on all copies. On a tree with no draws it is simply zero. A prefix with initial types approaching $K^{\max}$ and final types approaching $K_0$ has vanishing total increase in $A^*$ by monotonicity. I use the entry table on all of $K_0$ and select the stable class over $K^{\max}$.

\begin{lemma}[The entry table]\label{act:table}
At a type of $K_0$ under simultaneous marking put
\[
 D_0=\{d\in D:J'(d)=R\},
\]
where $J'(d)$ extends $J_j(hd)$. This set is nonempty. Its quotes equal $p$ and have cost $R$. There is an equilibrium on $D_0$ protecting $H=\{i:B_i=p_i+\eta\}$, with the corresponding label equalities on its support and strict comparisons against all unilateral changes leaving $D_0$. With separate marking the same conclusions hold for each eligible cell alone, in its own table.
\end{lemma}

\begin{proof}
At any equilibrium with mean $u\in P_h$, feasibility and best response give $M^B\le u+\eta\mathbf 1$ and \eqref{eq:cost} gives $G_h^j(u)\le R_j$. For the marked set $S$, subtracting $\alpha$ times the squared distance from $p$ and using the variance identity gives
\begin{equation}\label{act:J}
 J_j(h)+(b-\alpha)\mathbb E\|w_a-u\|^2+b\Pr(\text{terminal})
       +a_0\mathbb E D_a(u)\le\sum_{d\in S}x(d)J_j(hd).
\end{equation}
Unmarked terms after subtraction are nonpositive. Such equilibria exist by the transferred index. In the separate case, $J_j(h)>0$ implies $J_j(hd)\ge J_j(h)$ for the marked cell. In both cases all the indicated means approach $p$ by \eqref{act:lock}.

In the limiting table every cell outside $D_0$ has strictly positive $k_a$ of Lemma~\ref{lem:contact} at $p$. Indeed an unmarked cell costs at most zero. A marked cell with $J'(d)<R$ either quotes a different price or costs strictly less than $R$ at $p$. An equilibrium paying $p$ must have zero variance, no termination, and cost $R$ on each cell used, by \eqref{eq:cost}. The same reasoning applies to any equilibrium in a small ball about $p$, by local minimality. Shrink the ball to exclude the finitely many other cell prices. All approximating equilibrium means in this ball belong to $P_h$ by the relative ball property above, and all those in $P_h$ eventually lie in the ball. The equilibrium graph is closed and the boundary of the ball contains no limiting equilibrium mean. Index invariance on this isolating neighborhood gives nonzero index at $p$. Lemma~\ref{lem:protect} now applies. In the separate case the unique internal distribution is the pure marked cell.
\end{proof}

Here and below the following elementary consequence of \eqref{eq:A} is useful. If only one action of player $i$ can give expected label at least $B_i$, and every alternative gives strictly less, the same alternatives remain strictly inferior on a neighborhood of the opponents' distribution. The unique action gives at least $B_i$ throughout that neighborhood. If it gives exactly $B_i$ at the center, varying one opponent towards any pure action proves protection by linearity. An upper bound $B_i$ on all used successor labels gives the required equality and equality on the support. At nearby actual histories the strict inequalities give the exact weak drift $\mathbb E B'_i\ge B_i$.

With simultaneous marking, suppose first that $k\notin H$. Move the equilibrium of Lemma~\ref{act:table} towards any distribution on $D_0$. As long as the strict comparisons hold, every member of $H$ has a unique internal action and remains protected by the preceding argument. At a first tie protection persists by closedness, $M^B\le p+\eta\mathbf 1$, and the change goes outside with probability one. In \eqref{eq:rare} its own gradient term vanishes and the others are nonnegative. This contradicts strict positivity of the outside $k_a$. Thus all the pure cells qualify. At a nearby actual history their child minimizing quotes are feasible in the parent box by the exact drifts on $H$ and slack elsewhere. They are in $P_h$ by proximity to $p$. Applying \eqref{eq:cost} to the pure action at its own child quote yields
\begin{equation}\label{act:pure}
 J_j(hd)\ge J_j(h)\qquad(d\in D_0).
\end{equation}

If $k\in H$, put $D_*=\{d\in D_0:B'_{d,k}=B_k\}$. All other actions of $k$ give strictly smaller labels. Lemma~\ref{lem:drift} on $D_*$ gives actual mixtures with $\mathbb E\Delta_k\ge0$, where $\Delta_i(d)=B'_{d,i}-B_i$. Their limits protect $k$ and have the support equalities. On the segment from the equilibrium to any such limit the tests for $k$ are linear and remain valid. The preceding first-tie argument therefore gives the strict outside comparisons and the exact actual drifts for the remaining members of $H$. For any prescribed finite $L_0$, one may additionally arrange
\begin{equation}\label{act:tilt}
 \mathbb E\Delta_k\ge L_0\mathbb E\Delta_k^2 .
\end{equation}
Indeed, put $b_*=\max_{D_*}|\Delta_k|$ at the actual row. Transfer a fraction $2L_0 b_*$ of the distribution to a maximizer of $\Delta_k$ on $D_*$. This fraction tends to zero. If the maximum is $m_*$, the new mean is at least $2L_0b_*m_*$ and the mean absolute increment is at most $2m_*$. This proves \eqref{act:tilt}, including $m_*=0$.

\subsection{Stability of the new choices}

\begin{proposition}[Entry into the new component]\label{act:entry}
On labeled copies there is a nonempty stable compact class projecting into $K^{\max}$. With separate marking it retains the prescribed actual distribution or all the previously allowed pure actions and their mixtures. With simultaneous marking it admits all pure actions of $D_0$ locally at every type with $k\notin H$. At types with $k\in H$ it admits a specified actual mixture whose limits have the protection, support equalities and strict comparisons above. Every positive limiting support cell of these choices has its successor in the class. All assertions persist on passing to a communicating subclass with these menus.
\end{proposition}

\begin{proof}
Write $g=\nabla G(p)$, $W_0=\{v:v_i=0\text{ if }g_i\ne0\}$ at the type under consideration. A retained draw has only separate marking and uses the comparison \eqref{eq:puredraw}. On simultaneously marked rows all cells of $D_0$ have $D_d(p)=0$. To see this, give each a small positive mass by moving the controller alone from the entry equilibrium. The relaxed bound in \eqref{eq:cost} still holds. Quote $p$ throughout and use equality of the costs. In particular the first two derivatives agree on these cells, including those of zero mass at the equilibrium.

\emph{Positive curvature.}
Suppose first that $\nabla^2G(p)$ is positive definite on $W_0$ at every type of $K^{\max}$. Under simultaneous marking I claim that the specified actual mixtures can be chosen with
\begin{equation}\label{act:driftJ}
 \mathbb E_y J_j(hd)\ge J_j(h).
\end{equation}
For the pure choices use \eqref{act:pure}. For the other choices put $u_i=B_i(h)-\eta$ when $g_i>0$, $u_i=1$ when $g_i<0$ and $u_i=\mathbb E_y q_{d,i}$ otherwise. The exact drifts on $H$ and slack off the lower faces give $u\in Q_h$, and $u\to p$. Write $e_d=q_d-u=e_d^0+e_d^1$ according to $W_0\oplus W_0^\perp$. For a positive gradient coordinate write $e_{d,i}=\Delta_i(d)+s_{d,i}$ with $s_{d,i}\ge0$ tending uniformly to zero on the selected support. For the controller use \eqref{act:tilt}. For $i\ne k$ a fixed small shift of the mixture towards any one of its support cells preserves the strict comparisons of $i$. Applying \eqref{eq:A} to the shifted mixture bounds each negative increment in magnitude by a constant times the original expected increment. Hence $\mathbb E|\Delta_i|\le C\mathbb E\Delta_i$. As the support increments tend to zero, both arguments give $\mathbb E e_{d,i}\ge C_1\mathbb E e_{d,i}^2$ for any required fixed $C_1$ by first choosing $L_0$ large. Negative gradient coordinates satisfy $e_{d,i}\le0$.

At the common quote $u$, \eqref{eq:cost} leaves a surplus $a_0\mathbb E D_d(u)$. In expanding the child costs from $u$ to $q_d$, \eqref{eq:grad} and the inequality for a product of two real numbers bound the gradient error by half this surplus plus $o(1)\mathbb E\|e_d\|^2$. The quadratic terms are bounded below by $c_1\mathbb E\|e_d^0\|^2-C_2\mathbb E\|e_d^1\|^2$ for some $c_1>0$. Since $\mathbb E e_d^0=0$, the common linear term controls $\|\mathbb E e_d\|$ and absorbs the negative square term by the preceding choice of $C_1$. Consequently
\[
 \mathbb E G^j_{hd}(q_d)-G_h^j(u)
 \ge c_2\big(\mathbb E\|e_d\|^2+\|\mathbb E e_d\|\big)
\]
for some $c_2>0$. Thus $u$ is affordable in $P_h$. The difference of squared distances is $\mathbb E\|e_d\|^2+2(u-p)\cdot\mathbb E e_d$, proving \eqref{act:driftJ} for small $\alpha$.

The constants determining $\alpha$ can be chosen before the child minimizers. Around each type fix the nonzero gradient coordinates at that center. Their signs, a lower bound on their magnitudes and the curvature bound on the complementary subspace persist locally. A formerly zero gradient coordinate can still use the mean, so its linear term cancels. Compactness gives finitely many such choices. Local constants for the absolute increments affect only how small the subsequent row neighborhoods must be. Now fix $\alpha$, the child minimizers and the tables.

Under simultaneous marking allow all distributions on $D$ satisfying \eqref{act:driftJ}. Away from $K^{\max}$ when $J_j(h)>0$, conditioning the equilibrium in \eqref{act:J} on $D$ supplies one. Retain the entry menu under separate marking. Select actual histories with $Y>0$, $1/j\to0$, $J_j\to R$ and $A^*\to a^*$ by approximating $K^{\max}$. Pass to these copies, repeating them with new labels if necessary. Choose $0<s_j<R_j$ tending to $R$ and $t_j\to a^*$ strictly below the respective $J_j,A^*$ at those histories. Allow $t_j<0$. Then
\[
 U(h)=Y(h)(J_j(h)-s_j)_+(A_h^*-t_j)_+
\]
is a submartingale, set equal to zero off $\{Y>0\}$ and stopped at zero. The last factor is nondecreasing on every edge. Under separate marking the second factor is nondecreasing on every edge with $Y'>0$ when $U>0$, by \eqref{act:J}. Under simultaneous marking the first factor is nondecreasing on every edge and the second in expectation. On each copy $M_j=\sup U>0$. The maximal inequality for $1-U/M_j$ gives stability of $\{1/j=0,\ U/M_j=1\}$. Every neighborhood contains a set specified by sufficiently small $1/j$ and $1-U/M_j$. This class projects into $K^{\max}$ since $U>0$ forces $J_j>s_j$ and $A^*>t_j$.

\emph{A type without positive curvature on the tangent space.}
Otherwise fix such a type $s_0\in K^{\max}$. Write $B^0=B(s_0)$, $g^0=\nabla G_{s_0}(p)$, $Q^0=\nabla^2G_{s_0}(p)$ and $H^0=H(s_0)$. Use the compact set
\[
 S=\{s\in K^{\max}:\nabla G_s(p)=g^0,\ 
 \nabla^2G_s(p)=Q^0,\ B_i(s)=B_i^0\ (i\in H^0)\}.
\]
Let $I$ consist of the $i\in H^0$ with $g_i^0=0$ for which $v^\top Q^0v\ge b\|v\|^2$ whenever $v_i=0$. Decrease $b$ if necessary to use a common cost inequality. In a simultaneously marked row in $S$ with at least two cells of $D_0$, Lemma~\ref{lem:signal} forces $g_k^0=0$, since otherwise the hyperplane $v_k=0$ contains $W_0$. It also gives $k\in I$ if $k\in H^0$. Along a segment to any pure cell of $D_0$, all players in $H(s)\setminus\{k\}$ stay protected up to any first outside tie. The controller contributes zero to \eqref{eq:rare}. The first-tie proof therefore applies to the other players even if the controller is at his lower bound. Thus every pure cell of $D_0$ satisfies $M^B(d)\le p+\eta\mathbf 1$, and all other actions of every $i\in H(s)\setminus\{k\}$ give strictly smaller labels than $B_i$. With a single cell the strict label comparison holds for all of $H(s)$.

Choose a fixed closed ball about $p$ small enough for the cone estimate of Lemma~\ref{lem:cone} at $s_0$ and of radius less than $\tau/2$. On a neighborhood $N$ of $S$, require at each used cell with $Y'>0$ that $M^B(d)<p+2\tau\mathbf 1$ and that all affordable child prices lie in this ball. Under separate marking keep the entry distribution or simplex. Each such cell individually satisfies the requirements and has $\Delta_i\ge0$ for $i\in H^0$ by Lemma~\ref{act:table}. Under simultaneous marking allow distributions satisfying the cell requirements, with $\Delta_i\ge0$ cell by cell for $i\in H^0\setminus I$, and for $i\in I$ require this cellwise except for the controller, for whom $\mathbb E\Delta_i\ge0$ suffices. The preceding strict comparisons, \eqref{act:lock} at each child of $D_0$ and the actual controller choice prove local availability. A finite cover gives the neighborhood. The radius of the price ball stays fixed as $N$ shrinks.

For every such cell the relaxed bounds permit quoting any fixed $q$ in the ball there and using the pure action. Equation~\eqref{eq:cost} gives
\begin{equation}\label{act:fixed}
 G_{hd}^j(q)-G_h^j(q)\ge a_0D_d(q).
\end{equation}
Start at a history sufficiently close to $s_0$ and stop on first leaving $N$ or reaching $Y=0$. Along a path with $Y>0$, including its first exit if still positive, apply \eqref{act:fixed} along the prefix at the same final affordable price $q$. Then $G_{\rm start}^j(q)\le G_h^j(q)\le R_j$, and $q_i\ge B_i({\rm start})-\eta$ for $i\in H^0\setminus I$. For $i\in I$ put $Z_i=B_i(h)-B_i^0$ and $n(Z)=\max(\{r_0\}\cup\{-Z_i:i\in I\})$. The deterministic estimate of Lemma~\ref{lem:cone} gives, for any prescribed $r_0>0$ and sufficiently close start,
\begin{equation}\label{act:cone}
 Z_i\le q_i-p_i,\qquad \|q-p\|\le C n(Z).
\end{equation}
Indeed a sequence of displacements with a vanishing ratio of the largest lower-face deficit in $I$ to their norm would have a unit limiting direction zero in a violated coordinate of $I$. The linear term is nonnegative and the quadratic form strictly positive in that direction. Isolation handles displacements bounded away from zero. Compactness then gives the estimate with the additive tolerance $r_0$ for actual starting data.

For fixed $N$ there is $u>0$ such that at any first exit with $Y>0$, $n(Z)\ge u$ once $r_0$ is small and the start sufficiently close for \eqref{act:cone}. Otherwise take a net with starting data approaching $s_0$ and exit values of $n$ approaching zero. All affordable exit prices converge to $p$ by \eqref{act:cone} and their costs to $R$ by the prefix inequality. All labels on $H^0$ converge to their initial values by the lower bounds just proved and feasibility. Thus $J_j$ at exit converges to $R$, so every exit cluster point lies in $K_0$. By maximality at the start and monotonicity it belongs to $K^{\max}$, and the total increase in $A^*$ tends to zero. The endpoint costs at $p$ converge to $R$ by uniform Lipschitz continuity. The ball above gives strict slack for the original comparisons, reducing its radius if necessary. Apply Lemma~\ref{lem:foldjets} at $p$ to obtain convergence of the first and second derivatives to $g^0,Q^0$. The common translation used for the calculation on this tree cancels. Every exit cluster point is in $S$, contradicting exit from its neighborhood.

Use the decreasing separately concave function $\Phi$ of Lemma~\ref{lem:potential}, with exponent $a$ chosen using $C$ in \eqref{act:cone}. For empty $I$ put $\Phi=r_0^a$. Choose $r_0$ and $A$ with $2r_0^a<A<u^a/2$, and a start with $n=r_0$. The process
\[
 U=Y(A-\Phi(Z))_+
\]
has positive initial value and vanishes on exit. With separate marking, on successors with $Y'>0$ the second factor is nondecreasing cellwise. With simultaneous marking the first is nondecreasing cellwise and the second in expectation, by separate concavity and the one possible exceptional coordinate. This proves the submartingale inequality, including the step of exit. On histories reachable from the chosen start using any of these choices before exit let $M=\sup U>0$. All possible nonexit successors remain in that set. The maximal inequality for $1-U/M$ gives the asserted stability after taking labeled copies with $N$ shrinking to $S$ and selecting the compact class where the copy index tends to infinity and $U/M=1$. A sequence suffices for the finite data defining $S$, including $1/j$ and $R_j-J_j$. For arbitrary additional neighborhoods use their directed family. The zero set of $1-U/M$ on the limiting copies is nonempty by the definition of the supremum. No common positive lower bound for $M$ is needed.

\emph{Simultaneous choices.}
In either curvature case, if $k$ has slack at a fixed type, every cell of $D_0$ is eligible in a neighborhood. When $k$ binds on a simultaneously marked row, I impose the following inequality at the actual history:
\begin{equation}\label{act:exact}
 \mathbb E_y\Delta_k=\sum_{d}y(d)\big(B_k(hd)-B_k(h)\big)\ge0 .
\end{equation}
This includes $k\in H(s)\setminus H^0$ in the second curvature case. The choice on $D_*$ preceding \eqref{act:tilt} gives \eqref{act:exact}. In the first case use the tilted choice to obtain \eqref{act:driftJ} as well. In the second, retain the requirements for $H^0$ above, cell by cell where specified. If $k\in H^0\setminus I$ in that case, $D_0$ is a singleton, so the expected inequality is cellwise.

For each integer $m$ cover the compact set of binding types by finitely many row neighborhoods. In addition to these exact conditions, require the controller's protection deficits, the absolute increments of his label on the selected support, the distances of the support prices from $p$, and the gains from unilateral changes in the entry table each to be at most $1/m$. The local choices on $D_*$ and their limiting comparisons give these neighborhoods. On copy $j$ use the largest applicable $m\le j$. At every binding limit this precision tends to infinity. Thus the specified limits are equilibria on $D_0$ protecting $k$. The other binding players have the support equalities and protection by the segment argument following Lemma~\ref{act:table}. For the positive curvature case \eqref{act:driftJ} and $J_j(hd)\le R_j$ give $J'(d)=R$ on the limiting support. In the second case this follows from stability. In both cases one step under any allowed choice puts all positive limiting support successors in the stable set. Lemma~\ref{lem:stable} gives the last assertion.
\end{proof}

The menu used to establish stability at entry remains available until the initial equality set below has been fixed. A temporary prescription used to prove local existence places no additional restriction on a row whose controller is still free. At a free row keep every individually eligible action, even if one of the members of a finite cover happened to exhibit only a smaller set.

\Needspace{12\baselineskip}
\subsection{The menu and the inequalities carried by a class}

I return to untranslated costs. In a round, $P_h$ is the designated component below the upper level $b_h$ and $r_h$ bounds the original costs. These levels are constant on each copy. Write $r_h\to R$ and $b_h\to b_1$, where $R<b_1$. Near the selected class the sets
\begin{equation}\label{act:prices}
 \varnothing\ne\{q\in P_h:G_h(q)\le r_h\}
\end{equation}
concentrate at $p$, with costs approaching $R$, by \eqref{act:lock}. In the first round take the entire box. At a compact class $E$ write $\beta_i=\max_E B_i-\eta$ and $Q=[\beta,\mathbf 1]$. Let $l_i$ be the coordinate infimum of the part reached in this round. Write $\mathcal J$ for the players whose lower face has been reached and whose label has been fixed in this round. For each $i\in\mathcal J$ the parent label is $\beta_i+\eta$, the limiting distribution protects $i$, and every cell in its support has the same label for $i$. These are the exact requirements on the current class. Write $\mathcal J_{\rm old}$ for the corresponding records of rounds awaiting a return. A player in both lists is tested here at his current bound. Keep a previously attained bound $\beta_i$ for comparisons if a subsequent local change slightly raises the geometric infimum and the player has only a single internal action. Whenever the direction of a controller with several internal actions is used, retain an actual point of the strict component attaining that lower bound.

A separately marked row tests each declared cell $a$ whose successor is still in $E$ in its own table, with internal set $\{a\}$. A simultaneously marked row has one table. Its internal set $L$ consists of the still retained declared cells with successor in $E$. Until its controller binds, all of $\Delta(L)$ is available. After binding, use the specified actual distribution $y(h)$ and require that its positive limiting support be contained in $L$. Keep prices for testing a change by another player at every cell of $L$, including cells of zero limiting mass. At all internal cells the original quote tends to $p$.

For each unilateral change leaving the internal set, use a feasible test quote $u_f$ at each resulting cell $f$. Each such change leaves with probability one. Let $h_i$ be its expected quote to the changing player $i$. The required inequalities are
\begin{equation}\label{act:compare}
 h_i\le l_i,\qquad h_i<l_i\quad(i\notin\mathcal J).
\end{equation}
Test separately at every internal pure cell in a free row and at $y$ in a prescribed simultaneously marked row. For each test keep a compact connected set in the child box joining $u_f$ to the original quote $o_f$, of cost at most an already reached level. At terminals use the singleton payment. At entry $u_f=o_f$. Subsequent tests may use different quotes for different changes. Feasibility, the bound $B'\le\beta+\eta\mathbf 1$ on internal cells and \eqref{act:compare} give $M^B\le l+\eta\mathbf 1$. For prescribed mixtures under separate marking this follows by averaging the pure comparisons for $i\ne k$ and using independence of $M_k^B$ from the controller's own distribution.

\paragraph{Which restrictions pass to a new tree?}\label{par:order}
Suppose the current class is $E^A$. A new round uses copies indexed by $\nu$. On each copy retain the earlier indices, the projection of each history and its successors, the prescribed distributions, the indicators for permitted pure actions, the original price tables and the records of connections and edges. A prescribed distribution remains unchanged, including probabilities that tend to zero. Any menu chosen on a free row must be a subset of the earlier menu at that actual history. In particular it continues to satisfy every restriction imposed there, including the applicable bounds of the form \eqref{act:exit} below. The new round starts its own list $\mathcal J$.

Let $\pi$ forget the new index. The class $E_\nu$ on a fixed copy satisfies $\pi(E_\nu)\subset O_\nu$, where the $O_\nu$ run through shrinking clopen neighborhoods of $E^A$. A weak inequality on $E^A$ may fail throughout $O_\nu\setminus E^A$. I therefore impose the exact protection and support equalities for the current list only. When the round ends I take $E^B=[E_\nu]$ in the sense of Lemma~\ref{lem:limit}. Then
\begin{equation}\label{act:outer}
 \pi(E^B)\subset E^A,\qquad \pi(sd)=\pi(s)d .
\end{equation}
Indeed, for each clopen $O\supset E^A$, the inverse image of $O$ contains $E_\nu$ on a tail of the copies. It is closed, so it contains $[E_\nu]$. Intersect over $O$. The second equality holds on actual histories and extends by continuity.

At this limit the earlier tests apply to the projected row. For a prescribed distribution the label and all probabilities are the limits of the recorded data. On a previously free row with controller $k$, each permitted pure cell satisfied the earlier tests on $E^A$. A deviation by $k$ replaces his distribution altogether. The payoff from any other player's deviation is linear in the controller's distribution. Thus every mixture of the permitted cells passes the tests. For a fixed player $i$ the support condition can be written
\[
 x(d)\big(B_i(sd)-B_i(s)\big)=0\qquad(d\in A).
\]
It is closed and gives the required equality at every cell of positive limiting mass. An action of limiting probability zero still enters the deviation tests. The argument restores the protection of the actual mixture at the projected parent. It imposes no additional test on the individual tables used for separate marking.

For instance, with rounds $A$, $B_\nu$ and $C_{\nu,\mu}$, first hold $\nu$ fixed and take the limit over $\mu$. This restores the tests of $B_\nu$. Take the limit over $\nu$ only after returning to $B_\nu$. This restores the tests of $A$. The order matters even for a single inequality. A difference of $-1/\nu$ is negative on every copy and zero in the limit.

\subsection{Fixing labels on the actual tree}

On a free row retain the indicator of membership of every pure action in the actual menu. Write
\[
 D^{\rm f}(h)=\{d\in D(h):\delta_d\text{ belongs to the actual menu at }h\}.
\]
Take the whole simplex on this set. On a prescribed row retain the actual vector $y(h)$, including its probabilities tending to zero. The following construction ensures on free rows that
\begin{equation}\label{act:free}
 d\in D^{\rm f}(s)\quad\Longleftrightarrow\quad sd\in E
 \qquad (s\in E,\ d\in D(s)).
\end{equation}

\begin{lemma}[Adding a lower face]\label{act:guard}
Let $E$ be stable under the current menus. Fix $c_i=\max_E B_i$ and $K=\{s\in E:B_i(s)=c_i\}$. Suppose at these parents every change by $i$ outside the internal set has expected label strictly below $c_i$, tested as in \eqref{act:compare}. For a separately marked cell require this only when its successor is in $E$. Then one can restrict the actual menus near $K$ so that $K$ is stable, $i$ is protected on it with support equalities, and on a communicating subclass all previously free cells of controllers other than $i$ remain free. A simultaneously marked free row controlled by $i$ admits a specified actual distribution with these properties.
\end{lemma}

\begin{proof}
On a simultaneously marked row controlled by $i$ use the free set $D^{\rm f}$ before the restriction. Its successor labels are at most $c_i$ by \eqref{act:free}. Write $D_*=\{d\in D^{\rm f}:B'_{d,i}=c_i\}$. It is nonempty by \eqref{eq:A}. For each unilateral change $r$ by a different player write $b_d^r$ for the resulting label of $i$ minus the parent label and $b_d^0=\Delta_i(d)$. In the limiting row put arbitrary nonnegative weights of sum one on the changes. Let each opponent independently make each of his changes with probability $t$ times its weight. For small $t$, every best reply giving at least $c_i$ belongs to $D_*$ by the strict gap. Divide the inequality in \eqref{eq:A} by $t$ after subtracting $c_i$ and let $t\downarrow0$. This gives a nonnegative maximum of the weighted tests over $D_*$. Finite-dimensional separation gives a distribution on $D_*$ passing all tests. Empty test families require only a maximizer.

Here is a single actual selection valid also on copies where the size of the strict gap varies. Minimize
\begin{equation}\label{act:min}
 \max\left(\{0\}\cup\{-\mathbb E_y b^r:r\}
        \cup\{|b_d^0|:y(d)>0\}\right)
 \quad\text{over }y\in\Delta(D^{\rm f}(h)),\quad \mathbb E_y b^0\ge0 .
\end{equation}
The objective is lower semicontinuous. Near a fixed limiting row the finite set $D^{\rm f}$ is constant. For clarity, if the actual tables differ from the limiting ones by at most $\epsilon$, Lemma~\ref{lem:drift} gives a candidate on the fixed $D_*$ with all deficits tending to zero. Indeed for nonnegative weights $\alpha_0+\sum_r\alpha_r=1$, put $t=\sum_r\alpha_r$. For small $t$ the independent changes of probabilities $\alpha_r$ give a maximum of $\alpha_0 b^0+\sum_r\alpha_rb^r$ on $D_*$ of at least $-Ct^2$, since the strict gap excludes all other replies.

For any $t$ the limiting distribution gives at least $-\epsilon$. For $\delta\downarrow0$ with $\delta^2\ge C\epsilon$, split at $t=\delta/C$ to obtain a lower bound $-\delta t$. Separation gives $\mathbb E b^0\ge0$ and $\mathbb E b^r\ge-\delta$ simultaneously. Also $\max_{D_*}|b_d^0|\to0$. Thus \eqref{act:min} is feasible locally and its minimum tends to zero at every point of $K$. Compactness gives the neighborhood assertion. Every limiting choice protects $i$ and attains the label equality on its support. No uniform lower bound on the old gaps was used.

On a simultaneously marked row controlled by another player the unique internal action argument gives the exact expected drift on a prescribed mixture, or cellwise on the free choices. On a separately marked row the same argument works at each declared cell whose successor belongs to $E$. If two such cells differed in the action of $i$, the first comparison would give the second cell's label strictly below $c_i$, whereas the second cell's own comparison and \eqref{eq:A} would give at least $c_i$. Hence when $i$ controls such a row at most one cell has successor in $E$. This reasoning applies at the present contact even in a row already prescribed in an earlier round. The prescription itself stays unchanged.

More explicitly, there exist a clopen neighborhood $N_0$ of $E$ and a neighborhood of $K$ such that on every separately marked row there, $\Delta_i(d)\ge0$ for every declared cell with $hd\in N_0$. Otherwise shrink both neighborhoods and take a parent and successor limit contradicting the strict comparison. Thus each actual option satisfies
\begin{equation}\label{act:exit}
 \big(B_i(h)-\mathbb E_y B_i(hd)\big)_+
 \le \Pr_y(hd\notin N_0).
\end{equation}
Keep prescribed distributions. At free rows take all previously permitted pure cells satisfying the new restrictions, and all their mixtures. The right side of \eqref{act:exit} is linear, as is the expectation on the left before taking the positive part. The bounds on $M^B$ are convex in the controller's distribution. The restrictions of Proposition~\ref{act:entry} are preserved under these mixtures. For a parent in $K$ each previously free cell of a different controller qualifies throughout a neighborhood by the strict comparison at that cell. The prescribed options qualify by the arguments above. A finite cover therefore gives nonempty menus. Each positive limiting support successor is in $E$ by stability there, and has label $c_i$ by the equality argument, so it belongs to $K$.

Take any sufficiently small clopen $N\supset K$ inside $N_0$ and the domain of these rules. Stop at its first exit $T$. For every strategy using the restricted menus,
\begin{equation}\label{act:sum}
 \mathbb E\sum_{t<T}(B_i(H_t)-\mathbb E_t B_i(H_{t+1}))_+
 \le \Pr(T<\infty,\ H_T\notin N_0)=o(1)
\end{equation}
as the start approaches $K$. Only the exit step can leave $N_0$, and stability on $E$ applies through $T$. To see that $N$ itself is retained, choose $\gamma>0$ with $B_i<c_i-2\gamma$ on $E\setminus N$ if this set is nonempty. For any $e>0$ take a neighborhood of $E$ on which $B_i\le c_i+e$ and outside $N$ also $B_i\le c_i-\gamma$. The chance of leaving this neighborhood through $T$ tends to zero. At $T\wedge m$ the expected label is at least $c_i-o(1)$ by \eqref{act:sum} and at most $c_i+e-\gamma\Pr(T\le m)+o(1)$. Let $m\to\infty$ and $e\downarrow0$. If $E\subset N$, stability on $E$ suffices directly. This proves stability on $K$ uniformly over the restricted strategies. All earlier restrictions on actual actions persist by inclusion of menus. Apply Lemma~\ref{lem:stable} with zero charge to these menus. Its one-step assertion preserves every free pure cell and the positive limiting support of prescribed mixtures.
\end{proof}

To initialize this argument after Proposition~\ref{act:entry}, first take a communicating subclass of its stable set. Among the finitely many sets $H(s)$ choose one maximal by inclusion, say $H^*$. On the nonempty compact set where $B_i=p_i+\eta$ for $i\in H^*$ one has $H(s)=H^*$, with a uniform slack on all other coordinates. Use the entry prescriptions for binding controllers and all individually eligible pure cells for free controllers. At a free simultaneously marked row, a successor still in the class has $J'=R$, so its cell qualifies locally by Proposition~\ref{act:entry}. At a free separately marked row all its declared pure cells were permitted in defining $Y$. Conversely, any individually permitted cell at a limiting parent has successor in the class by stability. This proves \eqref{act:free} before the initial restriction. 

For $i\in H^*$ the entry choices give \eqref{act:exit} simultaneously. On a simultaneously marked row the binding controller has nonnegative conditional drift by \eqref{act:exact}. For a binding noncontroller every other action gives a strictly lower expected label at the limiting choice. This strict gap persists on a neighborhood, for each eligible pure cell on a free row and for the prescribed distribution otherwise. By \eqref{eq:A} his prescribed action therefore gives at least the current label at the actual history. On a separately marked row a negative increment is charged to exit from $N_0$ as in \eqref{act:exit}. In particular, \eqref{act:sum} requires no sum of the $1/m$ errors.

Apply \eqref{act:sum} to each $i$, stopping also when its label first falls below $p_i+\eta-\gamma$. The same expectation bound makes the probability of any such fall tend to zero. Compactness and stability of the preceding class give stability of the simultaneous equality set. Select a communicating subclass there. All remaining free choices retain \eqref{act:free}, by the local qualification just proved and one-step stability. This initialization avoids positing that arbitrary coordinate maxima occur together.

\begin{proposition}[Continuation within a round]\label{act:continue}
Along a continuous decrease of the geometric thresholds, the comparisons \eqref{act:compare}, actual protection and \eqref{act:free} persist until the next merger. When a lower face is reached, Lemma~\ref{act:guard} applies. A cell removed when its controller binds, or lost subsequently, has a test quote connected to its original quote at cost at most the level of that contact.
\end{proposition}

\begin{proof}
Fix a limiting row and keep the test prices fixed. At a first tie for a player $i\notin\mathcal J$ take a point $z$ realizing the coordinate minimum on the current closure. The other coordinates satisfy the first-order signs of Appendix~\ref{sec:geometry}. Positive lower-face derivatives other than the changing player's occur only at faces already protected in this round. For a componentwise first tie all weak comparisons still hold, so $M^B\le l+\eta\mathbf 1\le z+\eta\mathbf 1$. The test prices have cost strictly below $G(z)$, since they come from completed steps. The change exits with probability one. Protection and feasibility give nonnegative contributions to \eqref{eq:rare} from the other coordinates. This excludes the tie.

At the starting minimum strictness came from Lemma~\ref{act:table}. For a separately marked cell this proof only needs its successor in the class preceding the current contact. At each earlier contact that cell passed the strict label comparison, hence had the relevant protection by \eqref{eq:A}. For a prescribed simultaneously marked row only the positive limiting support needs to remain in the class.

At $l_i=\beta_i$ the strict comparisons give the label gaps required by Lemma~\ref{act:guard}. Just before a free controller $k$ binds, all his free cells have successors in the preceding class. On its reached closure the costs agree and these quotes are feasible in each such child box. Record for every such cell the contact price $z^k$, with $z^k_k=\beta_k$, and the connected closure joining it to $p$. At initial equality use $\{p\}$ on all cells of $D_0$, including those outside the chosen support. A later restriction of this class preserves the record. If the restriction uses new copies, apply \eqref{act:outer} on returning to this class. It certifies the weak controller comparison. The other players' tests are unchanged or averaged over previously free cells.

Even if several faces are reached together their initial strict gaps can be proved before restricting any of them. Fix labels one at a time and recompute the remaining maxima. A newly removed controller cell is used only for that controller's comparison. All other strict inequalities persist by linearity. A lowered maximum leaves slack until that face is actually reached.

When only the action bound is tightened, use $M^B\le l+\tau\mathbf 1/2$. The margin over $\eta$ and compactness preserve the entire actual menu on a neighborhood, checking free cells separately. Select the communicating subclass using this menu alone. Lemma~\ref{lem:common} then gives common costs on $[l-\tau\mathbf 1/2,\mathbf 1]$. Each restriction preserves \eqref{act:free}: the forward implication follows by playing one pure step, and a retained successor projects into the preceding class, where its pure action was already permitted and passes the new tests locally. A prescribed distribution may lose cells of zero limiting mass. Their actual probabilities are retained in that distribution.
\end{proof}

\subsection{Which cells must pass a test}

There are two distinct choices of copies. At the old class first prescribe finitely many old neighborhoods and numerical tolerances. Fix an upper test ceiling $\bar c<c$ above the uniform lower endpoint given by Lemma~\ref{lem:transfer}. Shrink the actual staying neighborhood to obtain separation and the slice bounds at $\bar c$. All the entry tests are then valid between the uniform lower endpoint and $\bar c$. Use the actual menus on this neighborhood to choose a starting history with positive survival value. Keep its entire labeled tree, restricting the new parents to $\{Y>0\}$ but recording every successor, including those with $Y'=0$.

Direct these choices by shrinking the neighborhoods and tolerances and by increasing $\bar c$ to $c$. Denote this outer index by $\nu$ and take an ultrafilter containing the tails. Apply Lemma~\ref{lem:left} on this family. Only after fixing $\nu$, its ceiling and its selected center do I introduce the copies $j$ in \eqref{act:affordable}. All selections on that tree, including the continuation up to its last interval below the limiting ceiling, precede the use of Lemma~\ref{lem:limit} across $\nu$.

Each successor carries every index of its parent. All members of a communicating class have the same ultrafilter on the full indices. Indeed the inverse image of any subset of indices is clopen and no actual path crosses its partition. If both parts met the class, the reachability assertion of Lemma~\ref{lem:stable} would fail. Lemma~\ref{lem:limit} gives the same assertion on taking the outer limit. In particular each common transformation and each ceiling depending only on the indices has one limit throughout the class. Forgetting an index preserves all earlier indices. The records identify the row at which to apply each test once the corresponding limit in \eqref{act:outer} has been taken. After obtaining the strict path margin of Lemma~\ref{lem:left} restrict further changes to preserve it. With only a copy-dependent strict margin, an increasing common transformation $H(q,v)$ fixing the ceiling $b_h$ and satisfying $\partial_v H\ge m>0$ gives $b_h-H(q,v)\ge m(b_h-v)$ for $v<b_h$. This preserves strictness on each copy.

In passing to copies, retain the label of the old tree and project each actual history and all its successors to their old counterparts. Shrink the old neighborhoods along the directed family of all required clopen neighborhoods, adding an integer tending to infinity for numerical errors. The projections commute with each successor map $f_d$. Thus a parent and child in $E=[E_\nu]$ project together into the preceding class by \eqref{act:outer}. Membership in a fixed $E_\nu$ only puts their projections in the chosen neighborhood. Lemma~\ref{lem:limit} applied to finite intersections and inverse images preserves \eqref{act:free} at the limit. This also preserves the positive support conclusion for prescribed choices, either directly by stability or by restricting to a positive lower bound on the probability of the specified cell.

For a prescribed row the set $L(s)=\{d\in D(s):sd\in E\}$ need not be locally constant. For each fixed $s$ choose clopen neighborhoods $V_s$ of $s$ and $U_s$ of $E$ such that $D$ is fixed on $V_s$ and
\begin{equation}\label{act:omit}
 f_d(V_s)\cap U_s=\varnothing\quad(d\in D(s)\setminus L(s)).
\end{equation}
This uses continuity and finiteness. By Lemma~\ref{lem:limit},
\[
 E\cap\bigcap_{d\in L(s)}f_d^{-1}(E)
 =\left[E_\nu\cap\bigcap_{d\in L(s)}f_d^{-1}(E_\nu)\right].
\]
For every smaller clopen neighborhood of $s$ inside $V_s$, the set on the right inside the brackets meets it on almost all copies, and $E_\nu\subset U_s$ there. Choose parents at these intersections. By \eqref{act:omit} the retained cell sets agree exactly with $L(s)$. Along the joint directed family take one limit of all the test prices, the original table, the prescribed distribution and the connected sets. The Hausdorff limit of connected compact sets is connected, since a separation of the limit would separate all sufficiently close sets meeting both separating neighborhoods. Feasibility, weak comparisons and common cost bounds pass to the limit. In particular membership cannot be regained through a later restriction after a successor has left an earlier class.

For a cell $d$ let $R_d$ be the set of actual histories where some allowed distribution gives $d$ strictly positive probability. The edges required for transferring a local connection backwards are exactly those in
\begin{equation}\label{act:actual}
 E\cap\widehat R_d\cap f_d^{-1}(E).
\end{equation}
Use the actual menus to select the communicating class before this test. Every positive-probability finite path used for communication then has only allowed edges. In \eqref{act:actual} the limiting probability of $d$ may vanish. For a table whose entry indices have already been taken to their limit, both ends project to the entry class by \eqref{act:outer}. In particular the successor projects into the clopen extension of the corresponding actual $\{Y>0\}$. For an entry still awaiting its limit retain the indicators at both ends. Apply the same test when that limit is taken. In a simultaneously marked table the edge belongs to the retained cell set by the parent and successor intersection.

\begin{lemma}[Pure edges at a two-sided contact]\label{act:edges}
Suppose $z\in Q$ is a constrained critical point of cost $c$ on the current closure, $z\ge l$, and all coordinates at their lower faces have been fixed. Assume that two continuous arcs in the strict lower sublevel approach $z$ on opposite sides of a coordinate slice through $z$, with no point of cost below $c$ on that slice locally. Suppose every internal cell can quote $z$ at cost $c$, the changes in \eqref{act:compare} have feasible test prices of cost at most $c$, and for every retained cell the other players' outside changes have such prices even when that cell has zero limiting mass. Then for every edge \eqref{act:actual},
\begin{equation}\label{act:edge}
 M^B(d)\le z+\eta\mathbf 1,\qquad
 B'_{(e_i,d_{-i}),i}<B_i\quad
 \text{if }B_i=z_i+\eta,\ e_i\ne d_i .
\end{equation}
\end{lemma}

\begin{proof}
First observe that a player $j$ with positive definite Hessian on $v_j=0$ must have $z_j$ interior. On the slice $q_j=z_j$, the first-order signs and positive definiteness give a strict local minimum. If $z_j$ were an endpoint, continuous arcs of cheaper points on both sides approaching $z$ would attain the same nearby $j$-coordinate. The segment between the two points has cost below $c$ by strong convexity on nearby parallel slices, crossing the separating slice. The two arcs here are the local ones of Appendix~\ref{sec:geometry}.

At the tested distribution any outside unilateral tie forces every positive-probability replacement cell to quote $z$ at cost $c$ with $D_f(z)=0$, by \eqref{eq:rare} and protection of positive lower-face derivatives. None is terminal. The original support also has zero discrepancy by \eqref{eq:cost}. A small positive probability of the tied action provides the signal of Lemma~\ref{lem:signal} for its player. That player is therefore interior. Thus at a lower face the comparison is strict. This proves \eqref{act:edge} for a singleton table, using $Q\subset Q_s$ to infer $z_i=\beta_i$ when $B_i=z_i+\eta$.

For several internal cells, mix a small amount into every retained action of $k$ and quote $z$ throughout. This proves zero discrepancy on every retained cell. The controller's signal gives interiority and $\partial_kG(z)=0$. Suppose another player $i$ has a tied change at the prescribed distribution. If at least two cells have positive mass, the change produces a rectangle with two independent signals. At every cell of positive probability after this change the common quote and second derivatives agree. The product of centered functions of the two actions therefore gives positive definiteness on the whole space by Lemma~\ref{lem:signal}, contradicting the cheaper sides.

If just one cell $a$ has positive mass, take any other retained cell $d$. Three corners, namely $a,d$ and the change by $i$ at $a$, quote $z$ at cost $c$. Write $f$ for the fourth. For every positive lower-face derivative $j$, one has $j\ne i,k$ and all alternative actions of $j$ are strictly inferior at $a$ by the endpoint argument. Let $i,k$ make their changes independently with small positive probabilities. The unique remaining action of $j$ must still give at least $B_j$ by \eqref{eq:A}. The first three corners give at most $B_j$, so $B'_{f,j}\ge B_j$. Apply the two-player case of \eqref{eq:rare} at $a$ with the first three corners internal and the available quote at $f$. Its left side is nonnegative, and equality forces $f$ also to quote $z$ at cost $c$ with zero discrepancy. The two signals again contradict the existence of cheaper points.

Now move the distribution to any retained pure cell. Up to a first tie by another player, each positive lower-face derivative has a unique internal action, with strict comparisons and hence protection. These tests persist at a first tie by continuity. The preceding argument excludes it. The controller's label bound is independent of his mixture. Thus all pure cells pass \eqref{act:edge}.
\end{proof}

In particular, on actual edges $(h,hd)$ with $h\in R_d$ and both $h$ and $hd$ sufficiently close to $E$, the child box near $z$ lies in the parent box. For coordinates binding at the parent use the strict comparison in \eqref{act:edge} and \eqref{eq:A} to obtain the exact weak label inequality, and for the other coordinates use slack. The pure action bound and \eqref{eq:cost} give $G_h(q)\le G_{hd}(q)$ there. Compactness of \eqref{act:actual}, followed by simultaneous shrinking of the parent and child neighborhoods, gives a common ball and neighborhood for all the edges. There is no error to sum over the length of a path.

\subsection{Entering another side}

At a merger $w$ of level $c$, let $A$ be the strict side containing the center of the round and $q^+$ a representative on the other side. For an ordinary merger all earlier test connections have cost strictly below $c$. For a connection lowered from an upper level use this step only after the strict bounds of Appendix~\ref{sec:geometry} have been obtained. In a separately marked table take the one cell as internal. In a simultaneously marked table take all of $L$. For the latter start at the prescribed distribution or any free cell.

By Lemma~\ref{lem:transfer} the original prices give strict comparisons at every relevant pure corner. To see why a change of test prices causes no ambiguity, join each of its prices to the original one inside the relative open child sublevel. The compact connected witness belongs to a single path component there, by local path connectedness. A tie in expected own price during this motion contradicts \eqref{eq:rare}. Moving the controller to any retained cell preserves the comparisons by the first-tie argument, since a controller with two cells is interior by the signal argument. At the original quotes a cost gap $c-R>0$ gives the uniform price gap
\begin{equation}\label{act:origgap}
 w_i-o_{f,i}\ge\frac{c-R}{1+\|\nabla G(w)\|_\infty}.
\end{equation}
Indeed with $d=w_i-o_{f,i}>0$, \eqref{eq:rare} gives $c-R\le d^2+|\partial_iG(w)|d$ and $d\le1$.

If $L$ has several cells, compare any two of them with one quoted at $w$ and the other at a common cheaper price $q$. For $q_k=w_k$ the prediction term for the rare change vanishes and all gradient contributions are nonnegative. Equation~\eqref{eq:rare} excludes this equality. Thus $A$ lies on one side of $q_k=w_k$. If $k\in\mathcal J$, the retained point with $q_k=\beta_k$ places $A$ on the lower side. In this case separate marking suffices and the specified distribution stays fixed. If the controller is free and prefers the new side, enter by marking separately while retaining the entire free simplex. If he prefers the old side, mark simultaneously. I mark a singleton separately. In particular a prescribed row with several cells never becomes a free simultaneously marked row on descent.

Here are the neighborhood details for this application of Lemma~\ref{lem:transfer}. Fix a test ceiling below $c$, sufficiently close to it. The two representatives are separated there and the new component lies in $P_h$ at nearby histories, by the strict old path through $w$ below the round's upper level and the box and separation arguments of Appendix~\ref{sec:geometry}. All equilibrium means of the original table in $P_h$ belong to \eqref{act:prices} by \eqref{eq:cost}. Thus the index on the new side before the transfer is zero, and all its prices cost strictly more than $r_h$. The old path from the center to the old representative can be projected into the child boxes and its endpoints adjusted by short segments, since internal original quotes tend to the center. The uniform gap \eqref{act:origgap} permits one lower endpoint of the interval of test ceilings.

For free rows the pure set is clopen data. For a prescribed row use \eqref{act:omit} and shrink each $V_s$ so that the transfer for the temporary rectangle $L(s)$ is valid there. Under separate marking, apply the transfer to each singleton table and intersect the finitely many resulting neighborhoods. For a finite subcover choose the common staying neighborhood inside the union of the $V_s$ and the intersection of their $U_s$. Whenever a declared actual successor stays in this neighborhood, its cell belongs to the chosen center's rectangle and its individual index test is valid. At the end all other quotes have returned to their original values.

No truncation of the prescribed law to that temporary rectangle occurs. This works for a whole compact interval of ceilings with upper endpoint below $c$. Take the successive intervals from below as in Lemma~\ref{lem:left}.

At the first merger the centers of the covers used in Lemma~\ref{lem:entry} may vary. At retained draws there is only the compulsory cell, with no outside tests. At decision rows I specify what is taken along with them. Choose $\Gamma<c$ above the original cost bound and all preceding removal levels. Before any strict adjustment, record each test price and a compact connected witness of cost at most $\Gamma$ joining it to the original quote. For an initially external cell take the original quote itself. For a later removal take the closure at its removal, where the original quote is $p$.

A unilateral change outside the selected rectangle must go entirely outside the final internal set at every pure corner. Otherwise it is safe at that corner and belongs to the rectangle by the rectangle argument of Appendix~\ref{sec:initial}. For a player still free, the point realizing $l_i^A$ has cost $c$, since the coordinate has slack. At that point \eqref{eq:rare} gives the uniform margin $(c-\Gamma)/(1+\sup\|\nabla G\|_\infty)$ below $l_i^A$ for the test expectation. For a protected player retain the weak bound. These assertions apply to each limiting prescribed mixture or to each free pure corner by the choice in Appendix~\ref{sec:initial}.

At precision $1/m$ make each row neighborhood small enough that the actual choices satisfy these comparisons on the center's table up to $1/m$, and the child activity flags agree while labels, original prices and entire child costs differ by at most $1/m$ in their respective uniform norms. Otherwise a limiting choice at this fixed center violates the comparison just proved. Take a finite cover after shrinking. Carry the center's test prices and connected sets but use the actual original prices. In every joint limit as the precision increases the endpoints agree, and feasibility and connectedness pass by Hausdorff convergence. The whole first rectangle has successors in the old class by Lemma~\ref{lem:entry}. On return the comparisons hold in the same limiting row even if the centers vary discontinuously.

On the neighborhood just constructed stability gives an actual starting history from which all continuing choices have a common positive probability of remaining forever. At the first merger use Lemma~\ref{lem:foldsurvival} for this assertion. Fix the menus before varying the test ceiling. The resulting $Y$ and Appendix~\ref{sec:select} give the next entry data. Apply Proposition~\ref{act:entry} separately on each selected tree before taking the upper limit. In particular no positive difference of component minima is passed through that limit.

\Needspace{12\baselineskip}
\subsection{Returning with the same actual choices}

\begin{proposition}[Return of the row data]\label{act:return}
Let $A$ be the old side and $V$ the completed new side of an entry through $w$ at level $c$. Write $l^A$ and $\alpha^V$ for their comparison thresholds. After processing the upper-level connections of Appendix~\ref{sec:geometry}, the original tables of the old round can be restored with thresholds
\begin{equation}\label{act:merged}
 l_i^*=\min(l_i^A,\alpha_i^V).
\end{equation}
The set of players fixed in the restored round is the union of the two sets fixed on its sides. The actual choices at the end of the inner calculation suffice. All necessary test prices connect to the restored original prices at cost at most $c$. For each unfixed player the comparisons have a common strict margin, so they persist at a sufficiently close regular level above $c$.
\end{proposition}

\begin{proof}
The proof has two stages. The row argument through \eqref{act:merged} uses only the absence of a lost cell of a still free simultaneously marked controller. A loss of this kind forces a further branch by Appendix~\ref{sec:geometry}, handled in the induction of Appendix~\ref{sec:induction}. The row argument supplies the child connections before any increase in cost at the upper level. For the final stage I use the preservation of these connections and localization of the merged component proved in Appendix~\ref{sec:geometry}.

Here the outer limit for this entry has been taken as in Lemma~\ref{geo:last}. The parent and the relevant successors project to the entry class. Equation~\eqref{act:outer} and the linearity argument there restore the protections of the immediately preceding round. The records of any earlier rounds remain in force until their respective returns. If a player is fixed on both sides, the two fixed labels agree because they are the label of the same projected parent. For a player fixed on either side the bound $\beta_i$ is attained as a comparison threshold there and the other threshold is at least $\beta_i$. The remaining players have slack on both sides.

First consider an old separate table for $a$. Throughout each descendant computation in which $a$ is tested individually, only its own quote is changed in that table. Thus every alternative cell retains that table's original quote. Return to the same table for every $a$ whose successor still lies in the class. For a prescribed law use its actual probabilities throughout. If the row used a free simplex, all its pure actions were included in defining $Y$ and so survived entry by Proposition~\ref{act:entry}. A contact by another player preserves all of them. A contact by the controller while two such cells remain is excluded by the two strict label comparisons in Lemma~\ref{act:guard}. The singleton case keeps its sole choice.

For an old simultaneous table distinguish three cases.
\begin{enumerate}
\item If $k$ was fixed, entry used separate marking and retained the prescribed mixture. A cell already outside at entry keeps its own previous test and connection whenever that test is needed for the controller at the fixed bound. For a cell internal at entry but now removed, use the old-side quote attaining $\beta_k$. If the entry set had several cells, the path from the old center to that quote in the strict old side was feasible in this child, whose successor was then in the class. This remains a record of that child even if its actual $Y'$ later vanishes. If the entry set was a singleton, its one positive support cell remains.
\item If $k$ was free and entry used separate marking, all the old free pure actions and their mixtures survive, as just proved. When restoring the old table, changes between these cells are internal.
\item If $k$ was free and entry used simultaneous marking, all old cells are retained if he is still free, by the upper-level branch conclusion. If he has become fixed, keep the new prescription. Each removed cell $d$ is a unilateral alternative for $k$ in the new round. Its test is a single quote $u$ with $u_k\le\beta_k$. At a loss on entry this is the child minimizing price, and a loss after contact uses the contact record or the record from an intervening return. The three pieces of its connection are described below.
\end{enumerate}
At the very first return the old table is the one table for the first selected rectangle, even if every new table marked only one cell.

At any earlier selection, $Y'=0$ places the child outside $W=\{Y>0\}$, though it may still lie in the neighborhood $\mathcal N$ used to define survival. A cell with $Y'=0$ keeps its original price. Since every cell of positive limiting mass on the stable class leads to $W$, such a cell has zero limiting mass even if its actual probability is positive. Under separate marking, another unmarked cell may lead to $W$ and have positive limiting mass. I stop the comparison at the first exit from $W$, or earlier on exit from a smaller staying set when one is in force. I charge the loss in the label estimate once, on the exit step.

I verify the comparisons for alternatives outside the entry rectangle, including a controller's change outside that rectangle. Associate to each table the set of cells marked in forming it. Along a descending chain testing a retained cell $a$ these sets are nested and contain $a$. At a passage from a table to one with marked set $S'$ one has, exactly on the actual tree,
\[
 o^{\rm child}_f=o^{\rm parent}_f\qquad(f\notin S').
\]
For $i\ne k$ the cell $f=(e_i,a_{-i})$, $e_i\ne a_i$, is outside the entire entry rectangle. Moreover $f$ identifies $a_k$, hence identifies $a$ in that rectangle. For separate ancestor tables always follow the chain of the same $a$. The controller's own change in a separate table is compared within that table alone. This proves that the two test quotes at the same external cell have a common original endpoint, even when separate tables differ on other cells.

For each deviator and each resulting cell, choose the test vector that pays the deviator less, breaking ties arbitrarily. Using the whole vector preserves feasibility. It uses a connection to the common original quote already supplied by the chosen side. At zero-mass cells lacking an expectation test, a feasible original quote suffices for a later segment argument. On the old side the prescribed law is unchanged or the comparisons held at every formerly free pure cell and can be averaged with the new weights.

On the new side the tests are either already for this law or hold separately at every cell of its positive limiting support. Thus the expectation of the chosen quotes is bounded by both previous expectations. For every player still free it is below both thresholds by their respective margins. The same reasoning works for a controller's external alternative, whose distribution on the resulting cell is degenerate. In the first case above, for the controller alone the old test at $\beta_k$ already suffices. This proves \eqref{act:compare} at \eqref{act:merged}.

The strict margins on the two sides follow from \eqref{eq:rare} at their minimizing coordinate points with the earlier strict cost bounds. For contacts only in a closure these estimates are taken before any new contact price is assigned. Fixing another player merely averages previously valid tests, and a new contact price is needed only for that player's own alternatives.

Here are the connection details in the third case. Write $p_A$ for the old center and $o_d^V$ for the original quote on entry into $V$. Join $u$ to $o_d^V$ by its recorded child connection. At the completed upper level this part costs strictly less than $c$, using the one-sided lowering of Appendix~\ref{sec:geometry} at a contact attained only in the closure. In particular, if the contact itself required a new quote, every then free cell shared the old closure. A point of the strict side sufficiently close to the lowered contact joins it by a short segment in each such child box, by convexity and uniform continuity, and then joins the center along the old strict side. No subsequent use of that cell as an actual pure action is required.

The second part joins $o_d^V$ to $q^+$. At the original simultaneous entry $Y(hd)\ge Y(h)>0$ on the actual histories, so the selected quote lay in the child's designated open component. Take Hausdorff limits of the actual paths in that component. Their limiting cost bound is $c$. The separation at the entry slice and the preservation of earlier strict paths in Appendix~\ref{sec:geometry} put this piece in $q_k\le w_k$. The first piece lies on the same side because its bound is strict and the child cost on $q_k=w_k$ is at least $c$.

The third part follows the short arc from $q^+$ to $w$ and the old path from $w$ to $p_A$. At entry this cell was internal, so the entire third part is feasible in its child box with the common cost. It is strictly cheaper away from $w$. The changes at other critical points preserve the first two pieces by the half-space separation in Appendix~\ref{sec:geometry}, and preserve the third by its strict margin off a neighborhood of $w$. The union is a compact connected set of cost at most $c$ ending at the restored original price. Restoring the earlier costs below the old price bound preserves this sublevel and \eqref{act:prices} as shown in Appendix~\ref{sec:geometry}.

For later use, a quote $u_k\le\beta_k$ obtained this way also gives the comparison at any subsequent merger $z$ of level $\lambda>c$ directly at the original quote. Indeed if $o_{d,k}\ge z_k$, the connected set contains some $q$ with $q_k=z_k$. Give the retained mixture price $z$ and change to $d$ at $q$. In \eqref{eq:rare} the own term vanishes and all other gradient terms are nonnegative by protection and the signs. This forces $G_d(q)\ge\lambda$, a contradiction. At intermediate thresholds feasibility of $u$ already gives $B'_{d,k}\le\beta_k+\eta$. No comparison of $o_{d,k}$ with the whole intervening range of thresholds is needed.

Before selecting a smaller class, also retain the lower-face path for every still internal cell of a controller now fixed with several cells. If fixed on the new side, join that path to the old center through $w$ at cost at most $c$. All such cells still have successors in the current class and share the path on the new side. If the controller was already fixed, use the earlier path. This supplies the required record even for a first loss upon the next restriction.

Finally $M^B\le l^*+\eta\mathbf 1$ for the limiting actual options. Continuity of the prescribed vector and the clopen pure-action indicators give $M^B\le l^*+\tau\mathbf 1/2$ on a neighborhood for every actual option. Select a communicating class using only those options. Stability and all free cells persist, and Lemma~\ref{lem:common} gives common costs on the entire enlarged box $[l^*-\tau\mathbf 1/2,\mathbf 1]$. This step is needed even with common costs separately on both former boxes. The localization of the merged component in Appendix~\ref{sec:geometry} permits a regular level just above $c$ at which any fall in a free threshold is less than both $\tau/8$ and half its strict comparison margin. The retained lower-face paths are then strict, and every compact connected witness of cost at most $c$ lies in a single relative open path component at the new level. This restores the data for continuation. At no point has a pure cell excluded from the actual menu been reinstated by virtue of its price.
\end{proof}

\section{Following an unused action across a change of trees}\label{sec:cross}

Suppose a cell received a continuation price on entering a component
and the controller subsequently stopped using that cell. I still
have a path of prices in its successor box on the actual tree. The
maximum cost along these paths may converge to the cost of the
merger. I first identify where the limiting connected set must
cross a specified slice. I then transfer a short piece of the
actual path back to its parent, and from there to the whole class.

\subsection{A unilateral change at the boundary}

In a limiting row let $G$ be the parent cost, $G_a$ the cost in
successor box $Q_a=[B'_a-\eta\mathbf 1,\mathbf 1]$, and $B$ the
parent label. Fix the pure actions of all players other than $k$,
and identify an action of $k$ with the resulting cell. Let $y$ be
a distribution on active cells and let $d$ be another active cell
outside its support. Quote $q$ throughout the support of $y$ and
$w$ at $d$, with both quotes feasible in their respective boxes.
Set $c_y=\sum_a y(a)G_a(q)$ and $r=G_d(w)$. If
$M^B(y)\le q+3\tau\mathbf 1$ and $M^B(d)\le w+3\tau\mathbf 1$,
then for $0\le u\le1$,
\begin{equation}\label{cross:chord}
 G((1-u)q+uw)\le (1-u)c_y+ur+
 u(1-u)\big((q_k-w_k)^2-b\|q-w\|^2\big).
\end{equation}
Indeed, $M_k^B$ is independent of $k$'s own action and every other
$M_i^B$ is convex in that distribution. The mixture is a product
action. Its only possibly nonzero contribution to $L$ in
\eqref{eq:cost} is $u(1-u)(q_k-w_k)^2$, and its price variance is
$u(1-u)\|q-w\|^2$. Unused cells can quote their labels. If the
segment lies in the parent box, $c_y,r<\Lambda$, and its endpoints
are in different components below $\Lambda$, an interior point has
cost at least $\Lambda$. Dividing by $u(1-u)$ and minimizing
$(\Lambda-c_y)/u+(\Lambda-r)/(1-u)$ gives
\[
 (q_k-w_k)^2-b\|q-w\|^2
 \ge \big(\sqrt{\Lambda-c_y}+\sqrt{\Lambda-r}\big)^2 .
\]
For a derivative at $u=0$ only the strict slack of the first
endpoint in the relaxed price conditions is needed.

\begin{lemma}[Crossing a slice in an unused cell]\label{lem:cross}
Let $G(z)=c$, $g=\nabla G(z)$, $M^B(y)\le z+\eta\mathbf 1$,
and suppose every cell used by $y$ can quote $z$ at cost $c$.
For $j\ne k$, require $z_j=1$ if $g_j<0$, and
$z_j=B_j-\eta$, $B'_{d,j}\ge B_j$ if $g_j>0$. Then
\begin{equation}\label{cross:lower}
 G_d(q)\ge c+g_k(q_k-z_k)+b\|q-z\|^2
              -(q_k-z_k)^2+a_0D_d(z)\qquad(q\in Q_d).
\end{equation}
Suppose a compact connected $F\subset Q_d$ has $G_d\le c$ and
$\min_F q_k<z_k<\max_F q_k$. Then
\begin{equation}\label{cross:equality}
 F\cap\{q_k=z_k\}=\{z\},\qquad
 G_d(z)=c,\qquad D_d(z)=0,\qquad g_k=0 .
\end{equation}
The parent, the cells used by $y$, and $d$ have the same first
two derivatives at $z$. Moreover
$v^\top\nabla^2G(z)v\ge2b\|v\|^2$ if $v_k=0$.

Suppose further that for each $i\ne k$, changing his action to
any other pure action against each cell of the support and against
$d$ has a feasible test price of cost strictly below $c$. Suppose
the mean test price to the deviator against $y$ is strictly below
$z_i$. Then those strict comparisons persist all the way from $y$
to the pure cell $d$, with $M^B\le z+\eta\mathbf 1$ throughout.
For every $i\ne k$ with $B_i=z_i+\eta$,
\begin{equation}\label{cross:label}
 B'_{(e_i,d_{-i}),i}<B_i\qquad(e_i\ne d_i).
\end{equation}
If one cell used by $y$ can quote every point in a set $C$ at
the parent cost, and $q_j\ge z_j$ there for every $g_j>0$, then
\begin{equation}\label{cross:reverse}
 G(q)\ge c+b\|q-z\|^2-(q_k-z_k)^2
 \qquad(q\in C\subset[0,1]^n).
\end{equation}
\end{lemma}
\begin{proof}
Starting with the common quote $z$, let $k$ switch to $d$ with
small probability $u$ and quote $q\in Q_d$ there. In the derivation
of \eqref{cross:chord} retain the term $a_0uD_d(z+u(q-z))$ on the
left. For fixed $q$, \eqref{eq:cost} holds for all sufficiently
small $u$ by the slack at $y$. Subtract $c$, divide by $u$ and
let $u\downarrow0$. Every gradient contribution except that of
$k$ is nonnegative, since at a positive derivative
$q_j\ge B'_{d,j}-\eta\ge z_j$. This gives \eqref{cross:lower}.

The projection of $F$ is an interval. For $q\in F$ on the center
slice, \eqref{cross:lower} implies $q=z$, $G_d(z)=c$ and $D_d(z)=0$.
For projected displacements $s=q_k-z_k$ of either sign near zero
the same inequality gives $g_ks\le s^2$, so $g_k=0$. Quoting $z$
throughout the support of $y$ gives $\sum_a y(a)D_a(z)=0$ by
\eqref{eq:cost}. Each discrepancy is nonnegative. The vanishing
weight derivatives in Appendix~\ref{sec:cost} give the asserted
derivative equalities, also after a common cost change.

Give $d$ a fixed small positive probability $u$. For $v_k=0$
quote $z+(1-u)tv$ there and $z-utv$ on the original support.
These quotes meet the relaxed bounds in \eqref{eq:cost} for small
$|t|$, including when $z$ is on a face of an exact price box.
The mean is $z$ and $L=0$. Taylor expansion, after dropping the
nonnegative discrepancy and dividing by $u(1-u)t^2$, gives the
Hessian inequality.

For the strict comparisons, vary the law of $k$ on the segment
from $y$ to $d$, quoting $z$ at all its cells. The bound on
$M_k^B$ is unchanged. Up to and including a first tie by some
$i\ne k$, the label bound for every other player follows from
feasibility and the weak price comparisons. For each $g_j>0$,
before this tie the alternative actions of $j$ each give expected
label strictly below $B_j=z_j+\eta$. The same holds in a neighborhood
of the current opponents' actions. By \eqref{eq:A} the prescribed
action of $j$ must give expected label at least $B_j$ there, with
equality at the current law because its cells all quote $z$.
Giving any one opponent a small probability of a pure change and
using linearity proves protection of $j$ against that change.
The protection inequalities persist at a first tie by continuity.

At such a tie the deviator's gradient contribution in
\eqref{eq:rare} is zero. The others are nonnegative by protection
at positive derivatives and the upper price bound at negative
derivatives. A change by $i$ leaves the tested cells with
probability one and all the affected cells have cost strictly
below $c$. This makes the left side strictly positive and the
right side zero. Hence the comparisons are strict also at $d$.
Feasibility gives \eqref{cross:label}. Finally start at $d$ with
quote $z$ and switch with a small probability to the indicated
original cell quoting $q\in C$. The directional estimate preceding
\eqref{cross:lower} applies. The coordinate assumptions on $C$ and
$g_k=0$ give \eqref{cross:reverse}.
\end{proof}

\begin{corollary}[Separation at entry]\label{cross:entry}
Let $w$ be a meeting point at cost $c$ with the constrained
gradient signs on $Q=[\beta,\mathbf1]$. Let a rectangle have at
least two choices of $k$, with $\beta_k<w_k<1$. Suppose each
cell can quote $w$ at cost $c$, satisfies
$M^B(a)\le w+\eta\mathbf1$, and protects every positive-derivative
player $j$ with $B_j=w_j+\eta$. Assume this label equality for
each positive derivative. Then for every cell $d$ in this rectangle,
\begin{equation}\label{cross:entryslice}
 G_d(q)\ge c+b\|q-w\|^2-(q_k-w_k)^2\qquad(q\in Q_d).
\end{equation}
If the new reference has $q^+_k<w_k$, its strict component at
cost $c$ in any such successor box containing it lies in $q_k<w_k$.
The reversed statement holds on the other side.
\end{corollary}
\begin{proof}
Use for $y$ another pure cell of the rectangle. The change to $d$
preserves the required lower labels by protection. Apply
\eqref{cross:lower} with $g_k=0$. The entire central slice costs
at least $c$. For every fixed $\bar c<c$, the same slice on nearby
actual successor boxes has cost strictly above $\bar c$. Otherwise
take a cluster point of violating prices and use
\eqref{cross:entryslice}. First choose $\bar c$, then shrink the
neighborhood for the finitely many such comparisons. Any actual
cut at most $\bar c$ preserves the side of the projected reference,
whose coordinate has strict slack. With $\bar c\uparrow c$, a
Hausdorff limit of actual path images connecting selected prices
to the reference is compact and connected, has cost at most $c$,
and lies in the corresponding closed half-space. This order of
choice is compatible with Lemma~\ref{lem:left} since the neighborhood
and survival set are fixed before choosing the actual cut in the
admissible interval.
\end{proof}

\Needspace{12\baselineskip}
\subsection{The local geometry of the crossing}

\begin{lemma}[Two sides of a slice]\label{lem:slice}
Let $z\in Q=[\beta,\mathbf1]$ with $\beta_k<z_k<1$, $G(z)=c$,
and suppose $G$ satisfies the finite stationarity conclusion of
Lemma~\ref{lem:rank}. Suppose the Hessian at $z$ is positive
definite on $v_k=0$ and $z$ satisfies the first-order minimum
conditions on the slice $q_k=z_k$ in $Q$. Suppose points of
strict cost below $c$ approach $z$ from both sides. Then on either
side there is a continuous arc to $z$ in $Q$, strictly monotone
in coordinate $k$, of cost strictly below $c$ except at $z$.
Two sufficiently close strict points on the same side can be joined
at strict cost in any given neighborhood of $z$. Locally the weak
sublevel is contained in the union of the closures of the two strict
sides. If another coordinate $j$ has the analogous positive slice
Hessian and first-order slice minimum conditions at $z$, then
$\beta_j<z_j<1$ and the arcs approach $z_j$ from opposite sides.
\end{lemma}
\begin{proof}
Write $q=(t,y)$ with $t=q_k$. Intersect a small closed box centered
at $z$ with $Q$. The slice costs are uniformly strongly convex.
Let $\gamma(t)$ be the unique minimizing $y$ on this fixed
transverse box and $m(t)=G(t,\gamma(t))$. The first-order
conditions give $\gamma(z_k)=z_{-k}$. Compactness and uniqueness
give continuity. Shorten the interval of $t$ so the minimizer
avoids the artificial transverse walls. Compare at $\gamma(t)$
and at $\gamma(t+h)$ to bound the difference quotient of $m$
between the two partial difference quotients. Consequently
$m'(t)=\partial_kG(t,\gamma(t))$. A zero of $m'$ in the open
interval gives stationarity in every free coordinate of the
minimal face of $Q$. There are finitely many such points. On
shortening again, $m'$ has constant nonzero sign on each open
side. The assumed strict points force $m$ to increase on the
left and decrease on the right. The graph of $\gamma$ gives the
two arcs. Join a strict point to this graph in its own slice by
a segment, then follow the graph. For weak points off the central
slice the segment immediately enters the strict set unless the
point is already strict. The only weak point on the central slice
nearby is $z$ by strong convexity.

The same uniqueness holds on the central $j$-slice whenever the
additional hypotheses hold. Each arc therefore approaches $z_j$
from a definite side. If the sides coincide, choose a common
$j$-coordinate on both arcs arbitrarily near $z_j$, by continuity.
The segment between the chosen points has strict cost throughout
by convexity on this slice, yet crosses the central $k$-slice.
This is impossible. Thus the sides are opposite and $z_j$ is
interior.
\end{proof}

\subsection{Putting the two ends of an edge in the same class}

The following result concerns closed subsets of the compactified
trees. The event of positive probability under an actual menu is
recorded on the discrete tree before compactification. This order
keeps edges whose probabilities converge to zero.

\begin{lemma}[Limits of classes and edge tests]\label{lem:limit}
Let $\mathcal H=\coprod_\nu\mathcal H_\nu$ with an ultrafilter
$\mathcal U$ on the indices. Identify $X_\nu=\beta\mathcal H_\nu$
with its clopen copy in $X=\beta\mathcal H$. For closed
$F_\nu\subset X_\nu$ define
\begin{equation}\label{cross:bracket}
 [F_\nu]=\bigcap_{I\in\mathcal U}
       \overline{\bigcup_{\nu\in I} F_\nu}^{\,X}.
\end{equation}
This operation preserves finite intersections and unions and
commutes with inverse images under successor maps preserving the
indices. If the nonempty classes $E_\nu$ are viable and satisfy
the reachability conclusion of Lemma~\ref{lem:stable}, then
$E=[E_\nu]$ has these properties under the menus of the respective
copies. The same conclusion holds for the version of survival
uniform over all permitted strategies, and for the respective
expected charge bounds.

Let $R_a$ be the set of actual histories where some allowed choice
uses cell $a$ with positive probability, $R_{\nu,a}$ its restriction
to a copy, and $f_a(s)=sa$. Then
\begin{equation}\label{cross:both}
 E\cap\widehat R_a\cap f_a^{-1}E
 =\big[E_\nu\cap\widehat R_{\nu,a}\cap f_a^{-1}E_\nu\big].
\end{equation}
Consider such an edge at a point $z$ with the two-sided geometry
of Lemma~\ref{lem:slice}, the constrained critical signs and
$Q\subset Q_s$. The pure comparisons
\begin{equation}\label{cross:pure}
 M^B(s,a)\le z+\eta\mathbf1,\qquad
 B'_{(e_i,a_{-i}),i}<B_i(s)\quad
 \text{if }B_i(s)=z_i+\eta,\ e_i\ne a_i
\end{equation}
hold in either of the following tests.
\begin{enumerate}
\item Test $a$ alone at $z$, with child cost $c$. Every unilateral
change has a feasible quote of cost strictly below $c$ and gives
the deviator at most $z_i$.
\item Test cells in a rectangle with just one possible controller
$j$, all quotable at $z$ at cost $c$. Under a distribution $y$ on
this rectangle every unilateral change leaving it gives the
deviator at most $z_i$ in expectation. All cells reached by such
changes have feasible test quotes of strict cost below $c$,
including changes by another player against each retained cell
of zero mass.
\end{enumerate}
In both tests, assume that every player $i$ with $\partial_iG(z)>0$ satisfies
$B_i(s)=z_i+\eta$ and is protected at $a$ in the first test and at $y$ in the second. In the
second test \eqref{cross:pure} holds for every cell of the rectangle.
\end{lemma}
\begin{proof}
For a clopen $O\subset X$, $[F_\nu]\subset O$ holds exactly when
$F_\nu\subset O$ on a set of indices in $\mathcal U$. If the latter
fails, choose points outside $O$ on the complementary large set.
Compactness gives an ultralimit in $[F_\nu]\setminus O$. The other
direction follows from closedness of $O$. Similarly $O$ meets
$[F_\nu]$ exactly when it meets $F_\nu$ on a large set. These
criteria also allow empty members of the family. Arbitrarily
chosen clopen sets $D_\nu\subset X_\nu$ extend simultaneously by
taking the clopen extension of
$\bigcup_\nu (D_\nu\cap\mathcal H_\nu)$ in $X$.

Finite unions follow from the clopen criteria and the ultrafilter
property. Suppose $O$ is clopen and contains
$[F_\nu\cap L_\nu]$. On a large set of indices, the compact sets
$F_\nu\setminus O$ and $L_\nu\setminus O$ are disjoint. Separate
them by clopen sets on those copies and extend the separators
simultaneously. The criteria imply
$[F_\nu]\cap[L_\nu]\subset O$. Intersect over all such $O$ to
obtain the nontrivial inclusion for intersections. For a successor
map $f$, if $O$ contains $[f^{-1}F_\nu]$, the compact sets
$f(X_\nu\setminus O)$ and $F_\nu$ are disjoint on a large set.
Choose and extend a clopen separator $D$ containing the latter
sets. Then $[F_\nu]\subset D$ and $f^{-1}D\subset O$ on those
copies. To see the latter implication on the limiting fiber,
intersect with the clopen extension of the union of these copies.
The fiber $[\smash{X_\nu}]$ is the set of types projecting to
$\mathcal U$, and any preimage of $[F_\nu]$ lies in that fiber
because $f$ preserves indices. Thus $f^{-1}[F_\nu]\subset O$.
The reverse inclusion follows by continuity of $f$. Taking
$F_\nu=\widehat R_{\nu,a}$ gives
$[F_\nu]=\widehat R_a\cap[X_\nu]$ by the clopen criteria, proving
\eqref{cross:both}.

For survival, give a clopen neighborhood of $E$ and a positive
tolerance. On a large set it contains $E_\nu$. Choose a smaller
starting neighborhood on each such copy for this same tolerance.
Use the empty set on the remaining copies and extend simultaneously.
The resulting set contains $E$ and the prescribed survival and
charge bounds hold from each actual starting history in it.
The universal quantifier over permitted strategies passes by
exactly the same construction. For communication shrink the target
to a clopen set meeting $E$ and the staying neighborhood to a
clopen neighborhood of $E$. The target meets $E_\nu$ and the
neighborhood contains $E_\nu$ on the same large set. Apply the
copywise reachability assertion and combine starting neighborhoods
as above. The horizon can depend on the starting history.

For the tests, feasibility first gives the weak label bound under
the tested distribution. A unilateral change outside the tested
set that ties in own payment has zero contribution from its own
derivative in \eqref{eq:rare}. All other terms in the scalar
product are nonnegative by the signs and protection. Each cell
reached has strict cost below $c$, contradicting the inequality.
The strict alternatives in the first test now imply
\eqref{cross:pure} by feasibility. In the second test only the
case of at least two cells remains. Give every cell a small
positive weight, preserving the relaxed bound $M^B\le
z+2\tau\mathbf1$. At the common price \eqref{eq:cost} gives
zero discrepancy for every cell. Lemma~\ref{lem:signal} gives
positive definiteness on the slice $v_j=0$. By
Lemma~\ref{lem:slice}, $z_j$ is interior, so $\partial_jG(z)=0$
and $B_j(s)<z_j+\eta$. Move the distribution from $y$ to any
pure cell of this rectangle. The first-tie argument in the proof
of Lemma~\ref{lem:cross} applies to the other players since their
replacement prices are specified even against that cell and
have strict cost. The controller's own label bound is independent
of his action. This proves \eqref{cross:pure} at every pure cell.
\end{proof}

For clarity, a whole limiting table can be recovered even when
the set of retained cells is only closed cell by cell. If $s\in E$
and $L(s)$ consists of the declared cells with $f_a(s)\in E$,
intersect \eqref{cross:both} for their successor conditions using
the finite intersection identity, omitting the factor $\widehat R_a$
when only the successor is required. For every other declared cell
separate $f_a(s)$ from $E$ by a clopen neighborhood of $E$.
On sufficiently small clopen neighborhoods of $s$ these successors
remain outside the respective neighborhoods of $E$, which contain
$E_\nu$ on a common large set of indices. Thus one can approximate
$s$ with the same membership pattern on the whole table, taking
the limit jointly in the finitely many prices, connected sets and
the actual distribution. Weak payment comparisons and a uniform
strict cost margin then imply the strict label tests above. If
only a weak cost bound is available one may use Lemma~\ref{act:edges}
under its stated hypotheses. The strict version just proved
uses only the row inequalities and the geometry of the slice.

\subsection{Transferring a connection along actual histories}

Let the actual cost $G_h^0$ be the cost in use at the time of
the following test, and let $b_h$ be the cut on its copy, with
$b_{ha}=b_h$. Suppose $E$ is a compact class with the reachability
property of Lemma~\ref{lem:stable}, $b_h\to c$ near $E$ and
$Q\subset Q_s$ for $s\in E$. Suppose the parent costs have a
common limit $G$ in $C^2$ near $z$ on $E$ and satisfy
\eqref{eq:cost} on the actual copies. Assume the two-sided
conditions of Lemma~\ref{lem:slice} and \eqref{cross:pure} on
every edge in the left side of \eqref{cross:both}.

\begin{lemma}[Transferring a strict path to the parent]\label{lem:pullback}
Suppose some $s\in E$ and an unused cell $d$ satisfy the hypotheses
of Lemma~\ref{lem:cross}, including those for the strict comparisons.
Assume $B_k(s)<z_k+\eta$. Suppose $s$ is approached by actual
parents $h$ with paths in $Q_{hd}$ at $G_{hd}^0<b_h$ whose
limiting endpoint coordinates strictly straddle $z_k$. The
limiting child cost on these histories is the $G_d$ of
Lemma~\ref{lem:cross}. Then in a sufficiently small ball $U$
about $z$ there are fixed prices $z^\pm\in U\cap\operatorname{int}Q$
with $z^\pm_k=z_k\pm\theta$ and $G(z^\pm)<c$ for some $\theta>0$,
such that every actual history sufficiently close to $E$ admits
a path from $z^-$ to $z^+$ in
\[
 Q_h\cap U\cap\{G_h^0<b_h\}.
\]
The successor $sd$ need not belong to $E$.
\end{lemma}
\begin{proof}
For any limiting edge in \eqref{cross:both}, a coordinate satisfying
$B_i(s)=z_i+\eta$ has a strict label comparison in
\eqref{cross:pure}. On nearby actual histories the competing
actions of $i$ against $a_{-i}$ all have labels below $B_i(h)$.
Equation~\eqref{eq:A} therefore gives $B_i(ha)\ge B_i(h)$.
All remaining coordinates have slack in the parent box at $z$.
The bound on $M^B(s,a)$ has strict slack for the relaxed
inequality in Proposition~\ref{prop:cost}. Consequently on actual
edges near this edge, for a sufficiently small ball $U$,
\begin{equation}\label{cross:monotone}
 Q_{ha}\cap U\subset Q_h,\qquad
 G_h^0(q)\le G_{ha}^0(q)\quad(q\in Q_{ha}\cap U).
\end{equation}
For the cost comparison play the pure cell, quote $q$ there
and labels elsewhere, and drop the nonnegative discrepancy.
For each of the finitely many cells the limiting edge set is
compact, so take a common smaller ball from a finite cover.
There is a clopen neighborhood $N$ of $E$ such that
\eqref{cross:monotone} holds whenever a cell used with positive
probability by an actual menu has parent and successor in $N$.
Otherwise shrinking the two neighborhoods and taking a cluster
point gives an edge in \eqref{cross:both} outside its covering
neighborhoods. This uses the closure of possible use, regardless
of the limiting probability.

At the specified row the same argument applies to the special
cell $d$ by \eqref{cross:label} and the slack for $k$. This is
a separate neighborhood of $s$ with no restriction on the
successor other than convergence to $sd$. Shrink the common ball
again, with radius $r>0$, so the actual parent costs are uniformly
strongly convex on the transverse slices there near $E$.
Choose $\theta>0$ so small that $\theta^2<br^2$, both endpoint
margins exceed $\theta$, and the arcs of Lemma~\ref{lem:slice}
meet both indicated slices within $U$. At these arc points move
only the transverse coordinates slightly into the interior of
$Q$, preserving the strict costs. This gives the fixed $z^\pm$.
After shrinking $N$, both belong to every actual parent box in
$N$ and have costs strictly below its own cut.

On the specified approaching histories the whole portion of the
child path in $|q_k-z_k|\le\theta$ lies in $U$ eventually.
Otherwise take a limiting price outside the ball with
$G_d(q)\le c$. Equations~\eqref{cross:lower} and
\eqref{cross:equality} give $b\|q-z\|^2\le\theta^2$, a
contradiction. Here convergence of child costs at varying prices
follows from the compact cost data and uniform continuity.
Orient the path from low to high coordinate. Stop at its first
hit of the upper slice and start at the last hit of the lower
slice before that time. This subpath lies between the slices.
By \eqref{cross:monotone} for $d$ it transfers unchanged to the
actual parent, with strict cost below $b_h$. On each end slice
join to $z^\pm$ by a segment. Convexity of the box, the ball and
the slice cost preserves the strict inequality.

Let $P$ be the set of actual histories with the asserted joining
path. The preceding paragraph shows $\widehat P\cap E\ne\varnothing$.
For every allowed actual edge staying in $N$,
\eqref{cross:monotone} and $b_{ha}=b_h$ imply
$ha\in P\Rightarrow h\in P$. By reachability, from every sufficiently
nearby actual history there is positive probability of reaching
$\widehat P\cap N$ in finite time before leaving $N$. On the actual
tree this is a visit to $P\cap N$. Choose one positive-probability
finite history of that event and apply the implication backwards
along its edges. This proves the claim with no bound on the number
of edges and with the strict margin allowed to vary across copies.
\end{proof}

If $z^+$ is joined to an earlier reference by a compact path
strictly below $c$ on a common cost region, projection to nearby
boxes and short endpoint corrections preserve this path. The
lemma then puts $z^-$ in that same actual component at $b_h$.
Every strict component from $z^-$ at a lower cut for these costs
is contained in it. In applying the lemma after a cost change one
must keep the child paths strict on each copy and use the current
costs on both sides of \eqref{cross:monotone}. I establish these
two facts in Appendix~\ref{sec:geometry}.

\subsection{Two consequences for fixed controllers}

A controller can have a fixed label even when the currently
attained prices stay strictly above his lower face. I distinguish
the price comparison used to test deviations from the geometric
infimum of the component.

\begin{corollary}[A lower-face price retained in the limit]\label{cross:record}
Let $E=[E_\nu]$, let $p_\nu\to p_B$ and
$\beta_{\nu,k}\to\beta_k$. Suppose two distinct cells of one
simultaneously marked table controlled by a fixed $k$ still
have both successors in the class at $s\in E$. Assume that in
the corresponding rows on the copies a compact connected set
joins $p_\nu$ to a point with $k$-coordinate $\beta_{\nu,k}$
in the parent price box at cost at most $t_1<c$. Then the strict
component of $p_B$ at $c$ in the limiting parent box contains
a point with $k$-coordinate $\beta_k$. The same conclusion holds
in a common box when its component is a full component in that
private box.
\end{corollary}
\begin{proof}
Apply the finite intersection and inverse image statements of
Lemma~\ref{lem:limit} to the parent and these two successors,
including their common table designation. Take the resulting
approximating rows together with the connected sets and their
marked endpoints. Their Hausdorff limit contains the two limiting
endpoints and has cost at most $t_1<c$, hence is in the specified
component. In using this assertion one records the initial center
at initial contact, the closure of the component at a later first
contact, or a path retained upon a return. If subsequent changes
keep these connections at the levels already reached, a bound on
those completed levels strictly below $c$ gives the required
$t_1$. The two cells must come from the same simultaneous table.
Two separate tests of a previously prescribed distribution do not
supply this premise.
\end{proof}

\begin{corollary}[Which coordinate gap to use]\label{cross:gap}
Let $V$ be a strict component at $c$ in $Q$, let $q^+\in V$, and
put $\alpha_k=\min_{\overline V}q_k$. Assume $V$ contains no point
with $q_k=\beta_k$. Let $z\in\overline V$ attain $\alpha_k$.
Suppose the price and label hypotheses for \eqref{cross:lower}
hold there. For a dropped cell $d$ let $u\in Q_d$ satisfy
$u_k\le\alpha_k$ and be connected to $o_d$ in that box at a
strict cost bound below $c$. Suppose $o_d$ is connected to $q^+$
at weak cost $c$ in $Q_d$. Then
\[
 u_k<z_k,\qquad o_{d,k}<z_k<q^+_k .
\]
Equations~\eqref{cross:equality} and the positive slice Hessian
conclusion hold. If $\alpha_k>\beta_k$, then $B_k(s)<z_k+\eta$
whenever $Q\subset Q_s$, including for a controller fixed earlier
with just one remaining cell. If $\alpha_k=\beta_k$, the same
strict endpoint comparisons and slice curvature apply at the lower
face.
\end{corollary}
\begin{proof}
A strict point in $V$ at $\alpha_k>\beta_k$ could be moved a
little lower. At $\alpha_k=\beta_k$ strict attainment is excluded
by hypothesis. Thus $G(z)=c$ and $q^+_k>z_k$. On $q_k=z_k$ the
right side of \eqref{cross:lower} is at least $c$ regardless of
the unknown $g_k$. Hence $u_k<z_k$ and the strict first connection
stays on that side. Apply Lemma~\ref{lem:cross} to the union of
the two connections. The slack assertion follows from
$B_k(s)-\eta\le\beta_k<\alpha_k$. In particular a comparison
$u_k\le\beta_k$ retained from an earlier restriction suffices in
both cases.
\end{proof}

\section{Geometry at the upper level}\label{sec:geometry}

A move into a second component changes the table of continuation
prices. It also changes the class of histories on which costs agree.
To move back, I need two facts. I must connect the prices used to
test deviations to the original table in the appropriate successor
boxes. I must also keep the component used to select prices on
each actual tree. I prove both facts, including the case in which
several connections have the same limiting cost.

\subsection{Components, boxes, and regular levels}

Write $\mathbf 1$ for the vector of ones. On a communicating class $E$ set
\[
 \beta_i=\max_{s\in E}B_i(s)-\eta,\qquad
 Q=[\beta,\mathbf 1],\qquad Q_s=[B(s)-\eta\mathbf 1,\mathbf 1].
\]
In particular $Q\subset Q_s$. Given a price $p$ and a common cost $G$,
write $A(t)$ for the component containing $p$ of $\{G<t\}\cap Q$
when $G(p)<t$, and $\ell_i(t)=\inf_{q\in A(t)}q_i$.
Open sets and closures in a box are relative to that box. Open
components are path connected. A connection at weak cost $t$ means
a compact connected subset of the specified box on which the cost
is at most $t$. Such a connection gives a path at strict cost $t'$
for every $t'>t$.

\begin{lemma}[Enlarging the box]\label{geo:box}
Suppose $G_s=G$ on $\overline{A(t)}$. Whenever $A(t)$ meets the face
$q_i=\beta_i$, suppose $B_i(s)=\beta_i+\eta$. Then $A(t)$ is a full
component of $\{G_s<t\}\cap Q_s$. Suppose two points with costs below
$t$ are in distinct components in every limiting private box under
consideration. For any fixed lower level strictly between both costs
and $t$, their projections remain separated at that level on nearby
actual histories. The latter assertion holds uniformly over compact
data with a common strict cost margin.
\end{lemma}
\begin{proof}
A path leaving $A(t)$ has a first boundary point. At a relative
boundary point in $Q$ its cost is $t$. At a point of $A(t)$ every
binding lower face is unchanged, so locally $Q_s$ is contained in $Q$.
Both possibilities preclude exit at strict cost below $t$.
For separation, a contrary net of paths has a subnet whose compact
images converge in Hausdorff distance. The limit is connected and
lies in the limiting box at cost strictly below $t$. It contains both
limiting points, a contradiction. Conversely, a fixed compact path
of strict cost projects coordinatewise to nearby boxes with strict
cost, by uniform convergence and uniform continuity. Nearby endpoints
can be joined to the projected endpoints by short segments. These
arguments apply to varying endpoints by including them among the
compact data.
\end{proof}

I call $z$ constrained critical if $\partial_iG(z)=0$ at interior
coordinates, $\partial_iG(z)\ge0$ at lower endpoints and
$\partial_iG(z)\le0$ at upper endpoints. At any other point there is
a fixed feasible inward direction of strict descent, which can be
taken strictly inward on the binding faces. In a sufficiently small
neighborhood it gives strict descent at a rate bounded away from zero.
Translate nearby points a common short distance along this direction,
then join the translated points in a small convex neighborhood at
strictly lower cost. Consequently near such a point of level $t$,
all strict sublevel points are joined locally in a slightly larger
neighborhood and all weak sublevel points are in their closure.

\begin{lemma}[Motion between events]\label{geo:motion}
Suppose a level $a$ has been reached and the open upper level is
$b_1>a$. On a representative box one can make an arbitrarily small
common cost change, fixing costs at and below $a$ and at and above
$b_1$ in the limit, with the following properties on $(a,b_1)$.
Each point stationary on its minimal face has a nonsingular tangential
Hessian, nonzero normal partial derivatives, and a cost distinct from
those of all other such points. The functions $\ell_i$ are nonincreasing
and left continuous. They are right continuous except possibly where
the closure of a second strict component meets $\overline{A(t)}$.
At such a merger there is one meeting point and there are precisely
two local strict sides. A first contact with a lower face occurs at
a different level from any merger and from first contact with any
other lower face.
\end{lemma}
\begin{proof}
For a real copy let $b_h$ be its upper level and $r_h$ its original
price bound, both constant along successors, with $b_h\to b_1$ and
$\lim r_h\le a$. Put $\theta(x)=\exp(-1/x)$ for $x>0$ and zero
otherwise. Use
\begin{equation}\label{geo:regularize}
 H_h(q,v)=v+f_h(v)(u_0+u\cdot q),\qquad
 f_h(v)=\theta(v-\max\{a,r_h\})\theta(b_h-v).
\end{equation}
Small parameters give strict increase in $v$ and fix the actual cuts
$r_h,b_h$. The limiting factor $f$ is positive throughout $(a,b_1)$.
At any point of the band, varying $(u_0,u)$ varies the value and all
first derivatives independently. Indeed one can first prescribe
$u_0+u\cdot q$ and then prescribe $u$. For each relative face interior
the joint map giving the tangential gradient is therefore a submersion.
Its zero set is a $C^1$ manifold of dimension $n+1$. By the equal
dimension case of Sard's theorem, almost every parameter is a regular
value of its projection, equivalently the tangential Hessian is
nonsingular. Requiring one more normal partial derivative to vanish
gives a manifold of smaller dimension whose parameter image is null.
At distinct stationary points $q,q'$ the derivatives of the critical
values along the local implicit branches are $f(G(q))(1,q)$ and
$f(G(q'))(1,q')$. These differ. Equality of costs thus holds on a
null set locally. Use a countable cover of the branch pairs and all
faces, including vertices. Finiteness follows from Lemma~\ref{lem:rank}.

Any strict path from $p$ is contained in a lower strict level by
compactness. This proves left continuity. At an isolated local
minimum $p$ the component shrinks to $p$ as $t\downarrow G(p)$,
by the positive minimum cost difference on small relative spheres.
At a constrained critical point in the band, projection to its
minimal face along the normal coordinates lowers cost locally.
On that face the Morse lemma gives the form
$G-t=-\|x\|^2+\|y\|^2$ in local coordinates. With no negative
directions the point is isolated in the local weak sublevel. With
at least two, the local strict sublevel is connected. With one, there
are two sides. In the latter two cases the local weak sublevel is
in the closure of the strict sides, also in the full box by normal
projection. Together with the descent observation this shows that,
absent a merger, $\overline{A(t)}$ is open and closed in $\{G\le t\}$
relative to $Q$. Limits of compact paths at levels decreasing to $t$
then stay in $\overline{A(t)}$, giving right continuity. Distinct
critical values give uniqueness at a merger.

If $z\in\overline{A(t)}$ minimizes coordinate $i$ and
$z_i>\beta_i$, then $G(z)=t$. A strict descent direction fixing
coordinate $i$ would allow a small further decrease in that coordinate,
in the same component by the local descent observation. Thus all
other coordinates satisfy their constrained critical signs.
The same signs hold at a first contact $z_i=\beta_i$ with no such
point in $A(t)$, since strict descent in the face would give a strict
contact. A lower coordinate that is reached only in the closure
has a nonpositive partial derivative, since moving nearby strict points
to that face would decrease cost all the way. In particular at first
contact $\partial_iG(z)\le0$, hence it is strictly negative by the
normal derivative condition. Two first contacts at the same point
would require each of their partial derivatives to be both nonnegative
and strictly negative. First contacts and mergers at distinct points
are separated by the critical value condition.
\end{proof}

At a first contact the partial derivative just obtained gives a
feasible direction of strict descent that persists after other faces
are relaxed. At a merger any binding lower face is met on both strict
sides, by the negative direction in the minimal face. Once its label
is fixed, that face stays fixed. These facts allow a new application
of Lemma~\ref{geo:motion} above the level reached after a restriction.
Indeed a point on the old boundary with a strict descent direction
still has one, and near a previously reached regular level the old
component stays isolated in the weak sublevel. Lemma~\ref{geo:box}
applies to the strict component itself. At a first contact I first
fix the label of the contacting player. At a merger I use the return
argument below before making a new regularization.

\paragraph{The region of common costs.}
At a threshold $l$, impose the action bound
$M^B\le l+\tau\mathbf 1/2$ and take a communicating subclass using
the choices of Appendices~\ref{sec:initial} and~\ref{sec:actions}.
Lemma~\ref{lem:common} supplies common costs on
$[l-\tau\mathbf 1/2,\mathbf 1]$. Use a representative cost on the
rest of the box for Lemma~\ref{geo:motion}. Between mergers renew
the bound when a free threshold first reaches $l_i-\tau/4$.
At a first contact renew the bound after fixing the label.
The choices with $M^B\le\ell+\eta\mathbf 1$ have strict slack for
the new bound.
As long as the closure of the component is in the common region,
a path leaving it must reach cost $t$ on its relative boundary or
leave through a lower face. Lemma~\ref{geo:box} rules out the latter.
This justifies using the representative without any agreement on
the unvisited region. At each renewal update all thresholds.
Between mergers each player can reach his lower face at most once.
After the first renewal, each further renewal triggered by the same
free coordinate requires a fall of at least $\tau/4$ in that
coordinate. Thus at most $1+\lceil4/\tau\rceil$ such renewals per
player suffice, including the first one after a return.

\Needspace{7\baselineskip}
\paragraph{A renewal at a merger.}
If a renewal falls due just as two components meet at cost $c$,
keep the old class and its menus through the transfer. Let $l$ be
the last menu thresholds. For the old strict component $A$ put
$\ell_i^-=\inf_{q\in A}q_i$ for a free player and
$\ell_i^-=\beta_i$ for a fixed player. Then
\[
 l-\tfrac{\tau}{4}\ind\le\ell^-\le l+\tfrac{\tau}{8}\ind,
 \qquad M^B\le\ell^-+\eta\ind<l+\tfrac{\tau}{2}\ind .
\]
The lower bound follows from the renewal rule. For the upper
bound, the geometric infima decrease weakly between mergers.
At an ordinary renewal they equal the new bounds on free
coordinates. Immediately after a return they can exceed those
bounds by at most $\tau/8$, as shown in Lemma~\ref{geo:return}.
The old closure lies above $\ell^-$ coordinatewise. In particular
the meeting point $w$ has a margin of at least $\tau/4$ above the
lower boundary of the common cost region. Choose both short arcs
within distance $\tau/8$ of $w$. They lie in that region, and the
old menu bound still has slack. Restricting the class at $c$ before
entry could remove a cell whose only available connection has cost
$c$. Keeping the class preserves the strict cost bound on all
earlier removals. The new side has its own region of common costs.
On return, combine the tests and renew the bound at $l^*$ in
\eqref{geo:joined} before continuing above $c$.

\subsection{Data carried through a merger}

I collect the conditions needed at a merger. A
round has an upper level $b_h$, a component $P_h$ of $\{G_h<b_h\}$
in the actual box, and an original table of feasible successor
prices of cost at most $r_h$. At the root take the upper level above
all costs. Near the current class, $b_h\to b_1$, $r_h\to R<b_1$ and
\begin{equation}\label{geo:lock}
 \varnothing\ne K_h=\{q\in P_h:G_h(q)\le r_h\},\qquad
 \sup_{q\in K_h}\big(\|q-p\|+|G_h(q)-R|\big)\longrightarrow0.
\end{equation}
This follows at the root from \eqref{eq:lock} and in a new component
from Appendix~\ref{sec:select}. Each table is retained on the actual
copies. In particular an original price is retained at an unused
cell. At a one-period equilibrium for such a table the mean belongs
to $Q_h$ by \eqref{eq:A}, and has cost at most $r_h$ by
\eqref{eq:cost}. Thus a component inside $P_h$ separated from $K_h$
contains no equilibrium payoff for the original table.

Write $J$ for the players fixed in this round. Only these players
must have exact protection and support equalities on this class.
Keep the actual menu restrictions and the records of earlier rounds
as specified before \eqref{act:outer}. At the corresponding return
the restored protection applies to the actual mixture, even if
separate tables mark its cells one at a time. Before the first merger I use
Appendix~\ref{sec:initial}. Thereafter each row uses a subrectangle
of the first chosen rectangle. At most one player, the controller,
has more than one action. Appendix~\ref{sec:actions} gives the following
description.
\begin{enumerate}
\item With separate marking, test each declared cell whose successor
is in the current class separately, using its own original table.
Its price tends to $p$. Keep the specified actual mixture, or all
permitted pure choices and their mixtures if these were retained.
\item With simultaneous marking, write $L$ for the retained cells, with
original prices tending to $p$. Until the controller is fixed one
may use all pure cells of $L$ and all their mixtures. Subsequently
use the specified mixture, whose positive limiting support is in $L$.
Keep the list of eligible cells immediately before fixing the
controller.
\item A unilateral change leaving the tested set has feasible
test prices in all the cells reached. The deviator's mean test price
is at most the comparison threshold, strictly less for a free
player. Each test price is connected to the corresponding original
price in the successor box at a cost no higher than the level
already treated. The test is made separately at each permitted
pure choice of a free controller, and at the specified mixture of a
fixed one. In unused cells of $L$ one retains feasible low prices
for changes by the other players, even at zero limiting probability.
\end{enumerate}
Under separate marking the internal set in each test is a singleton. Under simultaneous marking
the controller's changes within $L$ are internal. All other changes
being tested leave with probability one. Hence $M^B\le\ell+\eta\mathbf1$.
For a player in $J$ I can keep the comparison threshold $\beta_i$
even when the geometric infimum is higher, provided the player has
only one retained action in every row. Whenever a fixed controller
still has several cells, I retain a point of the component at his
lower face and a strict path to it. Initially at contact this path
may be a weak connection at the contact cost. It is strict at any
higher level. The endpoint case will be handled separately below.

\begin{lemma}[Comparison along an interval]\label{geo:threshold}
At a boundary level $t$, let $z$ minimize coordinate $i$ on the
closure of the component, with $z_i=\alpha_i$. Suppose $G(z)=t$,
the other coordinates have their constrained critical signs and
the positive lower derivatives among them concern protected players.
If the mean price $h_i$ of a tested change is at most $\alpha_i$,
all its cells have cost at most $\Gamma<t$, and the internal
action satisfies $M^B\le z+\eta\mathbf 1$, then
\begin{equation}\label{geo:gap}
 \alpha_i-h_i\ \ge\
 \frac{t-\Gamma}{1+\|\nabla G(z)\|_\infty}.
\end{equation}
\end{lemma}
\begin{proof}
Quote $z$ on the retained cells. Protection and feasibility make
each other positive derivative contribute nonnegatively to the
scalar product in \eqref{eq:rare}. The same holds for negative
derivatives at upper endpoints. Dropping the nonnegative penalty
terms gives $t-\Gamma\le(\alpha_i-h_i)^2+
|\partial_iG(z)|(\alpha_i-h_i)$. Prices lie in $[0,1]$.
\end{proof}

As a free threshold decreases continuously, the first weak tie
would meet all the hypotheses of Lemma~\ref{geo:threshold}. At
that instant all other comparisons are still weak, which suffices
for the bound on $M^B$. The test prices were chosen at strictly earlier
levels. At the start of an interval use the strict comparisons
already obtained. This proves persistence until the next event.
At first contact, use the restriction and support results of
Appendix~\ref{sec:actions}. A cell removed when its controller is
fixed can be assigned the contact price as its test price. The
closure of the component at contact connects it to $p$ in that
successor box, because before the restriction every eligible
successor belongs to the class. Retain this information for cells
removed later as well.

\paragraph{Entry at cost $c$.}
Let $A$ be the strict side containing the old center $p_A$, let
$w$ be the meeting point, and choose $q^-,q^+$ on the two short
strict arcs with $q^-\in A$. I use $q^+$ as the reference on the
new side. The first rectangle is supplied by Lemma~\ref{lem:entry}.
Subsequent transfers use the single cell or the set $L$ just
described. The test connections now cost strictly less than $c$.
At the constrained critical point $w$, any positive partial derivative
puts the coordinate on a lower face. Its player has been fixed on
the current class, so $B_j=w_j+\eta$ and the prescribed choices
protect $j$. At the first merger these conclusions follow from
the restrictions in Appendix~\ref{sec:initial}. At subsequent entries
use the tests of Appendix~\ref{sec:actions} for this round. A strict
path in $A$ from the center to $q^-$ is feasible in every retained
successor box and projects to nearby boxes with a strict margin.
Lemma~\ref{lem:transfer} therefore allows the original table on
every unmarked cell. When the controller has several cells, the two arcs have
opposite strict rankings in his coordinate. A controller who has
already reached his lower face on $A$ prefers the new side. To see this, suppose $q\in A$ and $q_k=w_k$.
Use one retained cell as the sole internal cell in \eqref{eq:rare}, quote $w$ there, and let $k$ switch to another retained cell quoting $q$. The right side is zero. Since $q\in Q$, the constrained gradient signs give $\nabla G(w)\cdot(q-w)\ge0$, so the left side is at least $c-G(q)>0$.
Thus $A$ misses the plane $q_k=w_k$. Since $A$ contains a point at $q_k=\beta_k<w_k$, it lies on the lower side.
Thus a prescribed mixture with several cells passes to separate
marking. A free controller who prefers the new side can retain
every eligible pure choice under separate marking. If he prefers
the old side use simultaneous marking.

For $t<c$ sufficiently close to $c$, the actual component of
$q^+$ at level $t$ lies in $P_h$ on nearby histories. Indeed a
fixed path via $w$ to the old center costs at most $c<b_1$ and can
be projected. The old center connects to $K_h$ by a short segment
using \eqref{geo:lock}. Lemma~\ref{geo:box} separates the two sides
at the fixed level $t$. Hence the new component has minimum strictly
above $r_h$ on each actual history. The original index there is zero.
Lemma~\ref{lem:transfer} gives index one after marking. The actual
neighborhood can be chosen simultaneously for the finitely many
cell tests. Otherwise shrink both the parent and successor
neighborhoods to the class and take a limiting edge contradicting
the corresponding test. Here one must distinguish the indicators
of actual eligibility from the limiting condition $f_d(s)\in E$,
where $f_d$ is the successor map. In a specified mixture the latter
condition for cell $d$ need only be closed. For each $s$ choose
clopen neighborhoods $U_s\supset E$ and $V_s\ni s$ so that all
declared cells outside $L(s)$ have $f_d(V_s)\cap U_s=\varnothing$.
Shrink $V_s$ for the tests with the temporary rectangle $L(s)$.
Cover $E$ by finitely many such $V_s$ and choose the common
neighborhood in their union and in the intersection of the
corresponding $U_s$. Every actual edge staying in this neighborhood
then qualifies for the test at its covering center. Separate marking
restores the other prices at the end of the homotopy.

Use the positive survival conclusion of Appendices~\ref{sec:initial}
and~\ref{sec:actions} and then the selection of Appendix~\ref{sec:select}.
More explicitly, direct the choices by shrinking clopen neighborhoods
of the old class, increasing accuracy for finite lists of retained
conditions, and trial upper levels $\bar c\uparrow c$. At a fixed
trial level above the uniform lower bound in Lemma~\ref{lem:transfer},
shrink the neighborhood to give separation and the slice inequalities
there. Choose a single actual copy with positive survival and keep
its entire positive survival set, together with every action
successor for the price tests. Take an ultrafilter containing the
tails of this directed family. Forgetting the new index commutes
with each successor on the actual histories and therefore on their
compactifications. After the outer limit the retained parents project into the
old class. For an edge between retained types both ends do so.
For nested entries these inclusions hold successively, from the
innermost limit outwards, by \eqref{act:outer}. No countable
neighborhood base for the class is required.
All retained pure choices of a free row enter the infimum defining
survival. With a specified mixture only the mixture is required.
Fixing each actual copy and its survival set precedes choosing its
upper level. Lemma~\ref{lem:left} supplies levels $c_\nu<c$ tending
to $c$, new centers $p_\nu$, and a common strict margin below $c$
on their connections to $q^+$. Price selection and the action
construction are performed separately in each copy. Their required
positive cost differences may depend on that copy. The new original
tables use the selected successor prices on marked cells and the
old original prices elsewhere. The new round satisfies
\eqref{geo:lock} and the row conditions above by
Appendices~\ref{sec:select} and~\ref{sec:actions}.

\Needspace{12\baselineskip}
\subsection{The last interval below the upper level}

\begin{lemma}[Limit from below]\label{geo:last}
Suppose the preceding rounds on the new side have been continued
up to their open upper levels $c_\nu$, with a uniform finite bound
on the number of changes of class and on the number of entries and
returns on this round's own sequence of levels. At each merger at
$\lambda_\nu$ require the return level $a_\nu$ to satisfy
\[
 \lambda_\nu<a_\nu<
 \lambda_\nu+(c_\nu-\lambda_\nu)/3.
\]
Then one obtains a class $E$, a common cost on a neighborhood of
the closure of the strict component $V$ of $p_B=\lim p_\nu$ at $c$,
and $q^+\in V$. All the earlier test connections needed on this
interval have a common upper bound $\Gamma<c$. Writing
$\alpha_i=\inf_V q_i$, the test comparisons hold weakly at $\alpha$
and every face met in $V$ already has its label fixed. Conversely,
if a controller $k$ is fixed in this round and two of his cells
are retained in one simultaneously marked table, some $v\in V$
has $v_k=\beta_k$.
\end{lemma}
\begin{proof}
Order events within each round, counting a nested entry and its
return at their two respective levels. Fill empty positions with a
separate symbol and take the ultralimit of this finite list. An
entry tends to $c$ if and only if its return does. Stop immediately
before the first event tending to $c$. Choose $t_0<c$ above all
smaller limiting event levels, the limiting original price bound
and the bound for the center connections of Lemma~\ref{lem:left}.
For each fixed $t_0<t_1<v<c$ the same class $E_\nu$ works throughout
$[t_1,v]$ on an ultrafilter-large set of indices. No unfinished
nested computation occurs there. The original prices and all test
connections from completed operations have costs bounded away from
$c$. At a return the weak connections cost at most the entry level,
and later changes can be fixed below the level already reached.
Include their compact images among the data. In recording the
last interval use the data before the discarded events, including
the cost before those events.

Take $E=[E_\nu]$ as in Lemma~\ref{lem:limit}. This is the limit
that restores the conditions of the calling class in \eqref{act:outer}.
The two sets of tests now refer to the same parent. In particular the
coordinate maxima defining $Q_\nu$ converge to those defining $Q$.
The upper inequalities follow by neighborhoods and the lower
inequalities by choosing maximizers. Let $V_\nu(u),V(u)$ denote
the components at $u$ of the corresponding centers, using
representative costs on whole boxes and their limit. For
$t_1<u<v<c$,
\begin{equation}\label{geo:squeeze}
 \lim_{\mathcal U}\overline{V_\nu(u)}\subset V(v),\qquad
 V(u)\subset\lim_{\mathcal U}\overline{V_\nu(v)} .
\end{equation}
The first inclusion follows from connectedness of the Hausdorff
limit and the strict inequality $u<v$. For the second project a
fixed compact strict path and adjust its endpoints. Since there
has been no renewal, the fall from the preceding action bound is
at most $\tau/4$ in each free coordinate. Thus the second inclusion
places the whole limiting component, with a neighborhood of its
closure, in the common region. The two inclusions and compactness
of each strict path give
\begin{equation}\label{geo:alpha}
 V=\bigcup_{t_1<u<c}V(u),\qquad
 \alpha_i=\lim_{u\uparrow c}\lim_{\mathcal U}\inf_{q\in V_\nu(u)}q_i .
\end{equation}
A strict path reaching $\beta_i$ in $V$ projects at its endpoint
to the corresponding lower face by additionally setting coordinate
$i$ to $\beta_{\nu,i}$. The small correction preserves its strict
margin at some fixed $v<c$. Thus this player was fixed before $v$.
Lemma~\ref{geo:box} makes $V$ a full component in every limiting
private box. The connection from Lemma~\ref{lem:left}, initially
known in those private boxes, now puts $q^+$ in $V$. Indeed its
strict upper bound can be kept under the subsequent changes by
choosing their total size smaller than half its margin.

To pass the tests to the limit, intersect the recorded cell
conditions with membership of both parent and successor in $E_\nu$
before taking the limit. Lemma~\ref{lem:limit} gives exactly the
same intersection in $E$. For a prescribed mixture, to obtain a
whole table at $s$ intersect simultaneously over $d\in L(s)$.
For the remaining declared cells use the neighborhoods $V_s,U_s$
above. Almost all $E_\nu$ are inside $U_s$, so parents approximating
$s$ in $V_s$ at those intersections have exactly the prescribed
membership pattern. Let the clopen neighborhood of $s$ shrink and
take a joint cluster point of the finite table and its compact
connections. In particular the indicator that a pure
choice is allowed and the condition that its successor remains
in the class are equivalent on the declared free rectangle whenever
they were equivalent on each copy. Mixtures have positive limiting
support within the class by one-step survival. For a tested change
take its whole finite table together and first apply the earlier
comparison at fixed $u$, then use \eqref{geo:alpha}. Price feasibility,
support equalities and the protection inequalities are closed.

For a fixed controller with two retained cells of the same
simultaneously marked table, the initial contact price, the closure
at a later first contact, or the lower-face path recorded at the
last return gives a compact connected set in the private box on
each approximating copy. It joins $p_\nu$ to a point at
$\beta_{\nu,k}$. Subsequent continuous changes fix the attained
levels, and every intervening return keeps a path to this face
as long as multiple cells remain. Since I use only completed
events with limiting levels below $t_0$, these sets have cost at
most $t_1<c$ on a tail. Apply Corollary~\ref{cross:record} to the
parent and the two retained successors. Fullness in the private
box gives the asserted $v\in V$. This assertion concerns two cells
of a single table. When there is only one retained cell an earlier
increase in cost can move the former contact point outside $V$.
I keep $\beta_k$ for the payment comparison and use the actual
infimum $\alpha_k$ for the geometry, including when
$\alpha_k>\beta_k$.
\end{proof}

\subsection{Local changes at the upper level}

I will need an operation near a point $z$ of cost $c$. In the
two-sided case the hypotheses of Lemma~\ref{lem:slice} hold with
coordinate $k$ in the interior. In the one-sided case $z_k=\beta_k$,
$z\in\overline V$, $V$ has no point on this face, $z$ minimizes
locally on its slice, and the Hessian is positive definite on
$v_k=0$. Put $t=q_k-z_k$ and $y=q_{-k}$.

\begin{lemma}[Lowering a connection]\label{geo:lower}
In the one-sided case an arbitrarily small nonpositive common change
puts $z$ in the strict component at $c$ without connecting distinct
components outside its neighborhood. In the two-sided case the
connection can be made at $c-\delta$ for arbitrarily small
$\delta>0$. For levels close to $c$ the only new connection outside
the neighborhood then joins the two specified sides, and only above
$c-\delta$.

Suppose in addition that binding lower faces at $z$ are fixed on
the class and that the end prices of the relevant sides are already
in the same actual $P_h$ at $b_h\to c$. Then after recomputing $P_h$
with the new costs, its points outside the neighborhood are exactly
as before, for all sufficiently close actual parents. In particular
\eqref{geo:lock} is preserved if the neighborhood is chosen above
the original price bound.
\end{lemma}
\begin{proof}
Use a small cylinder $|t|\le r$, $\|y-z_{-k}\|\le R_0$ intersected
with $Q$. First choose $R_0$, then $r$. Strict convexity in the slice
is uniform. Its minimizer $\gamma(t)$ is continuous by compactness
and uniqueness, and stays within radius $R_0/3$. Its value $m(t)$
has derivative $\partial_kG(z_k+t,\gamma(t))$ by comparing at the
two minimizers. A zero derivative gives stationarity on a face.
Lemma~\ref{lem:rank} therefore gives strict monotonicity sufficiently
near zero on each open side. Each side under consideration has
strictly cheaper points tending to the center, so $m$ decreases away
from zero. This also proves the one-sided assertion about the
original function. On the lateral region of radius at least $R_0/2$
the cost is above $c+2\kappa$, whereas at the minimizing endpoints
it is below $c-2\kappa$ for some $\kappa>0$. The first estimate uses
the strict slice minimum at zero and the order of choice of the radii.

Use smooth cutoffs $\chi_0(t),\chi_1(y)$ between zero and one,
equal to one in a central neighborhood and zero near the walls,
with $\chi_1=1$ up to transverse radius $R_0/2$. Add respectively
\[
 -\epsilon(2r+t)\chi_0(t)\chi_1(y)
 \quad\hbox{or}\quad -\delta\chi_0(t)\chi_1(y).
\]
Use a further cutoff in the cost variable, equal to one throughout
the range on the common cylinder, supported in an arbitrarily small
band about $c$ after shrinking the cylinder. The single-sided formula
extends to $-r<t<0$ on actual boxes and remains nonpositive there.
The minimizer is unchanged, slice convexity persists and the strict
monotonicity persists. On the transition region $|m'|$ has a positive
minimum, and near zero the first change makes the right derivative
strictly negative while the second subtracts a constant.

At levels $c-\kappa<a\le c$, strict points can be joined within
their slices to the minimizing curve and along that curve to their
own end. At the center one can pass between ends exactly when
$a>c-\delta$ in the two-sided case. The strict parts of the end
faces are convex and unchanged. Only these faces lead outside.
One may use overlapping open collars in the unchanged part and
subdivide any compact path by a Lebesgue number of that cover.
Thus the description does not rely on a finite number of crossings
of a face by the given path.

At a limiting parent its private box agrees locally with $Q$, since
all binding lower faces are fixed. Shrink the cylinder away from
the other lower faces. On nearby actual boxes the lateral barrier
persists, as do strict convexity and the strict end margins. In
the one-sided case any extra part in the negative direction has
width tending to zero, so there is no exit there. Every strict
point of an end face can be joined on the old end face to the
projected strict anchor. After the decrease the projected minimizing
curve connects the required anchors at strict cost below $b_h$,
since for the fixed decrease its maximum is strictly below $c$.
If a new path from an anchor ends outside, use its last exit from
the cylinder. The exit point was already joined to an anchor on
the old face, and the rest of the path is unchanged. The reverse
inclusion follows from nonpositivity. This proves the assertion
about actual parents.
\end{proof}

\paragraph{Costs on all successors.}
I record the order of the cost changes, since an unused successor
need no longer belong to the current class. At entry into the round
write $G^{\rm in}_h$ for the costs before its price selection.
Write $G_h^0$ for current costs immediately before any new local
decrease. For each copy use the same transformation of $(q,v)$
on all histories of that copy, including successors outside the
retained region. Retain the projections onto earlier copies with
their action successors. During the treatment of level $c$ the
following inclusions and equality of low prices hold:
\begin{align}
 \{q\in Q_{ha}:G^{\rm in}_{ha}(q)<b_h\}
 &\subseteq\{q\in Q_{ha}:G^0_{ha}(q)<b_h\}
                    &&\text{on every active edge},\label{geo:oldpaths}\\
 \{q\in P_h^0:G_h^0(q)\le r_h\}
 &=K_h &&\text{on the retained parents}.\label{geo:oldcheap}
\end{align}
Here $K_h$ refers to the end of the initial price selection in this
round, and $P_h^0$ is recomputed from its original reference. The
second equality is asserted after any lower computation has returned.

Indeed the selection changes in Appendix~\ref{sec:select} fix the
upper cut, and \eqref{geo:regularize} fixes the individual cut.
Local decreases are nonpositive on every successor and preserve
\eqref{geo:oldcheap} by Lemma~\ref{geo:lower}. Any computation entered
at $\lambda<c$ can have its transformations supported below
$\lambda+(c-\lambda)/3$, after restricting to actual copies with
larger $b_h$. When working separately in a fixed copy use its own
strict gap. I postpone all increases at $c$ until the final return.

More precisely, suppose a computation at $\lambda$ has applied the
composite $H(q,v)$ to the calling round's costs $v$. Before it starts
choose $a_0<a_1<\lambda$ above the calling round's original price
bound and previously treated test costs. Use a smooth $\chi$ equal
to zero below $a_0$ and one above $a_1$. On return use
\begin{equation}\label{geo:restore}
 H_{\rm ret}(q,v)=v+\chi(v)\big(H(q,v)-v\big).
\end{equation}
Choose the internal size bound after fixing the cutoff, so that
$a_1+\|H-v\|_\infty<\lambda$ and the returned transformation is
strictly increasing in $v$. This restores the lower costs exactly
and gives the same strict and weak sublevels as $H$ near $\lambda$.
It is between the old and the last cost pointwise and preserves
\eqref{geo:oldpaths}. The upper support bound preserves the whole
higher cut. This proves \eqref{geo:oldpaths}--\eqref{geo:oldcheap}
inductively for completed operations. The same argument applies to
any finite list of previously separated prices below the higher cut:
make supports of decreases at that cut lie above all these prices.

All the size bounds here can be imposed in a common fixed smooth
norm. Take $L\ge N+2$ with $N$ from Lemma~\ref{lem:rank} and bound the
$C^{L,1}$ norm of the change from the identity on a compact price
and cost box, where the last derivatives have bounded Lipschitz
constants. In the selection construction use the power larger than
$L+3$ and directions small through order $L+1$. Such transformations
are precompact in $C^L$ and their limits have the same Lipschitz
bound. By the chain rule the composite is within the piecewise
bound of Lemma~\ref{lem:rank} for a sufficiently small total change.
I also keep the common positive lower bounds in \eqref{eq:cost}
as in Appendix~\ref{sec:select}. Each cutoff in \eqref{geo:restore}
has a fixed finite norm before its internal computation. Thus one
can prescribe arbitrarily small bounds on all the returned changes.
The composite along a copy can be recorded as a compact coordinate.
If needed restrict the class to a single limiting value of this
coordinate, since the copy index is constant along all actual edges,
so communication already forces any continuous copy coordinate to
be constant on the class. Equality of two transformed costs on a
set implies equality of the preimages there by strict increase.
Consequently \eqref{geo:restore} also preserves common costs.

At the original meeting point $w$, any original cell $d$ of a
multiple-action controller $k$ continues to satisfy, on its entire
limiting successor box,
\begin{equation}\label{geo:global}
 G^0_d(q)\ge c+b\|q-w\|^2-(q_k-w_k)^2 .
\end{equation}
To see this choose another cell $d_0$ of that rectangle. The
original pure comparison gives $M^B(d_0)\le w+\eta\mathbf 1$ and
the other positive-gradient coordinates are protected against
the change to $d$. The cost at $w$ and its first derivatives are
unchanged. Earlier transformations fix the limiting upper cut with
identity first derivatives, and the decreases below will be away
from $w$. Apply \eqref{eq:rare} anew to the current costs, starting
at $d_0$ and quoting $q$ at $d$. Here $g_k=0$. This argument uses
the original labels even if both cells have since ceased to be
chosen. In particular the inequality holds for the costs used in
Lemma~\ref{lem:pullback}.

\subsection{First contacts in the closure}

Apply Lemma~\ref{geo:last} before altering the level $c$. For every
$i\notin J$ take $z^i\in\overline V$ minimizing coordinate $i$.
Its cost is $c$. At a cheaper point with slack one could decrease
that coordinate, and at a cheaper point on the face the player
would already be in $J$. The descent argument in
Lemma~\ref{geo:motion} gives the required signs for all other
coordinates, also at a degenerate endpoint. No lower coordinate
reached only in the closure can have positive derivative there.
Lemma~\ref{geo:threshold} now gives a uniform strict gap for every
free player's external tests, using the single $\Gamma<c$ of
Lemma~\ref{geo:last}. Obtain these inequalities for all such players
before changing any of the tests.

For $\alpha_i=\beta_i$ restrict to the set maximizing $B_i$ and
apply the action selection of Appendix~\ref{sec:actions}. In a free
row controlled by $i$, every action outside the recorded pure menu
has label strictly below $\beta_i+\eta$ by \eqref{geo:gap}. The
eligible pure cells have labels at most $\beta_i+\eta$ because
their successors belong to the class. Thus the selection is made
within this menu. In the other rows use the strict inequalities
cell by cell for separate marking and under the specified mixture for
simultaneous marking. The expected negative drift on actual edges is
charged to the first exit as in Appendix~\ref{sec:actions}.
Obtain survival on the maximizing set before taking the next
communicating subclass.

Repeat one player at a time, recomputing the maxima defining
$\beta$ after each restriction. A coordinate whose maximum has
fallen has a relaxed lower bound. Its old face did not meet $V$,
so Lemma~\ref{geo:box} leaves the whole strict component unchanged.
In particular $\alpha$ has not changed. Replacing one controller's
pure menu by a mixture averages the existing inequalities for every
other player. The new price of cost $c$ is needed only for the
controller's own move to a removed cell. Other players' changes
lead outside the former rectangle and retain the same strict gap.
Previously fixed tests hold by linearity on any remaining free menu,
or for the unchanged specified mixture. Positive limiting support
remains in the class. After at most $n$ restrictions all coordinates
with $\alpha_i=\beta_i$ have been fixed. This construction does not
require a common maximizer of several labels.

Here an old cell means a cell of the rectangle used to enter this
round. For a row simultaneously marked at entry with a free controller $k$
preferring $A$, every old cell $d$ received a new original price
$o_d^B$ in its actual successor component. Consequently there is
a connection
\begin{equation}\label{geo:second}
 o_d^B\ \longleftrightarrow\ q^+
 \quad\text{in }Q_d,\qquad G_d^0\le c,\qquad q_k\le w_k .
\end{equation}
In choosing the cuts from the left, the whole separating slice
$q_k=w_k$ had cost above the actual cut in that successor box.
This follows from Corollary~\ref{cross:entry} by
first fixing a cut below $c$ and then shrinking the neighborhood,
as in Lemma~\ref{lem:left}. Take the Hausdorff limit of the actual
paths, which persist by \eqref{geo:oldpaths}. The projected
reference has a strict coordinate margin. This proves
\eqref{geo:second} even for a subsequently dropped successor.

\begin{lemma}[Making the contact prices strict]\label{geo:touch}
After these restrictions an arbitrarily small common nonpositive
change preserves \eqref{geo:oldpaths} and \eqref{geo:oldcheap}
and puts all test connections needed in this round below a common
bound $\Gamma'<c$. A controller fixed at this endpoint with
several eligible cells just before restriction has a strict path
in $V$ to his lower face after the change. The same conclusion
holds whenever $\alpha_k=\beta_k$ and the controller has lost an
old simultaneously marked cell, including when he was fixed earlier.
Free players retain uniform strict comparisons.
\end{lemma}
\begin{proof}
First consider a player $j$ who had two eligible cells in a row
before restriction. Both successor costs agree with the parent
at $z^j$ and on $\overline V$. Lemma~\ref{lem:signal} gives positive
definiteness on $v_j=0$. This concerns the common cost and persists
if the row generating it is later dropped. A lower face relaxed
later had zero partial derivative at $z^j$ whenever it was binding
there, by the two sign observations above. Thus the constrained
slice minimum persists.

Next suppose the controller $k$ has lost an old simultaneously marked
cell $d$, $\alpha_k=\beta_k$ is attained only in the closure,
and the preceding case does not apply. This includes a controller
fixed at a previous event with only one remaining cell. The lost
cell was outside the menu before this group of restrictions.
Indeed a cell first lost at the present restriction would have
been eligible together with a retained cell, since the sole
eligible cell must survive. Hence $d$ has a test price $u$ joined
to $o_d^B$ at cost at most $\Gamma<c$. For a newly fixed player
\eqref{geo:gap} gives $u_k<\beta_k$. For an earlier restriction
I only need the recorded $u_k\le\beta_k$.

Choose $z^k\in\overline V$ with $z^k_k=\beta_k$. At fixed
coordinate $k$ the other derivatives satisfy the constrained
minimum signs, since a strict descent on this face would give
a point of $V$ there. Quote $z^k$ on the retained mixture.
Every other positive lower derivative has protection against
the switch to $d$. Even before the sign of $g_k$ is known,
\eqref{cross:lower} excludes equality $u_k=\beta_k$ by the
strict cost bound on $u$. Using \eqref{geo:second},
Corollary~\ref{cross:gap} gives $g_k=0$ and positive definiteness
on $v_k=0$. If only one cell was ever eligible and none was lost,
there is no additional price to assign.

Use the one-sided change of Lemma~\ref{geo:lower} at each distinct
point just obtained. At a shared point one change suffices. Such a
point differs from the entry $w$. For an ordinary entry the negative
direction fixing all endpoint coordinates contradicts the positive
slice Hessian, and for an entry made by lowering a two-sided point
use the endpoint exclusion of Lemma~\ref{lem:slice}. The same
exclusion separates these points from two-sided crossing points.
The cylinders can be disjoint and avoid all untouched faces.
For free coordinates make the cylinders smaller than half both
their strict comparison gaps and their distances to the lower
faces. New prices there preserve the comparisons and cannot create
a new contact. A sole retained choice remains the sole choice.

For a removed cell the path to the contact price must work in its
own box at the time of restriction. Choose $z_m\in V$ approaching
the contact price in the original component. After the decrease
join one sufficiently close $z_m$ to that price by a short segment.
It lies in every relevant successor box by convexity and costs
strictly less than $c$ uniformly by the common strict drop and
uniform continuity. Join $z_m$ to $p_B$ by a fixed compact path
in the original $V$. Each of these successors had the common cost
there, and the change is nonpositive. This argument also works if
the current common box has been enlarged. Finitely many contact
paths and the previous bound $\Gamma$ give the asserted $\Gamma'$.
\end{proof}

\subsection{A forced second side at the same cost}

Recompute $V$ and its infima after the one-sided changes. I may
use the actual menus to take a communicating subclass before
inspecting the old cells. Indeed they have the uniform survival
property against every selection, and the limit actions satisfy
$M^B\le\alpha+\eta\mathbf 1$. Intersect with
$M^B\le\alpha+\tau\mathbf 1/2$ and apply Lemmas~\ref{lem:stable}
and~\ref{lem:common}. Every retained free pure action remains
available near its type and its successor stays in the subclass.
The same holds for the positive limiting support of a specified
mixture. A newly lost eligible cell of a fixed controller implies
that at least two cells were retained before passing to this
subclass. Lemmas~\ref{geo:last} and~\ref{geo:touch} give the
recorded lower-face path for precisely those successors.
The component remains full by
Lemma~\ref{geo:box}. I thus have communication using only the
declared menus and common costs on a neighborhood of $\overline V$.

\begin{lemma}[A dropped cell with geometric slack]\label{geo:branch}
Suppose $k$ was free and preferred the old side at entry, the
rectangle was simultaneously marked, a cell $d$ has since been dropped,
and $\alpha_k>\beta_k$. This includes a controller fixed after
entry with only one remaining cell. Then there is a two-sided
point $z$ of cost $c$ with
$z_k=\alpha_k>\beta_k$. Its two anchors belong to the same actual
component $P_h$ at $b_h$ on all sufficiently close histories.
One can make a new merger at $\lambda<c$ arbitrarily close to $c$
with all the hypotheses of the entry construction at $\lambda$.
\end{lemma}
\begin{proof}
A change by $k$ to $d$ gives a single cell. By the test data it has
a price $u$ with $u_k\le\alpha_k$ connected to $o_d^B$ at cost
at most $\Gamma'<c$. If $d$ was dropped at initial selection this
connection can consist of the original price alone. By
\eqref{geo:global} and \eqref{geo:second} the first connection is
in $q_k<w_k$. Adjoin \eqref{geo:second} to obtain a compact
connected set $F$ in $Q_d$ at weak cost $c$.

Take $z$ minimizing coordinate $k$ on $\overline V$. The other
derivatives have the constrained signs, and all binding lower
coordinates there have fixed labels. On the retained mixture
quote $z$. If $k$ is already fixed, the retained comparison gives
$u_k\le\beta_k<\alpha_k$. If $k$ is free,
\eqref{cross:lower} excludes equality $u_k=\alpha_k$ by the
strict cost gap. In both cases Corollary~\ref{cross:gap} gives
\[
 u_k<z_k<q^+_k<w_k,\qquad B_k(s)\le\beta_k+\eta<z_k+\eta .
\]
Lemma~\ref{lem:cross} gives $g_k=0$,
$G_d^0(z)=c$, the strict comparisons for the other players and
the reverse inequality on the common region where the retained
cells can quote the common price. In particular
\begin{equation}\label{geo:cone}
 b\|q-z\|^2\le(q_k-z_k)^2\quad(q\in F),\qquad
 G(q)\ge c+b\|q-z\|^2-(q_k-z_k)^2\quad(q\in\overline V).
\end{equation}
For clarity, the other players' changes at the retained mixture
leave the rectangle with probability one, and at equality their
own derivative contributes zero. The other terms in
\eqref{eq:rare} have the required signs by protection. The
individual replacement cells against $d$ are outside the old
rectangle and still have their original low prices. These are
the comparisons required to move to the pure cell in
Lemma~\ref{lem:cross}.

Near $z$, points of $F$ belong to $Q$. For a binding lower
coordinate the label at $d$ is at least the fixed parent label by
the pure comparison and \eqref{eq:A}, and all remaining lower
coordinates have slack. Applying \eqref{eq:cost} to the pure
cell $d$ gives $G\le G_d^0$ there. The projection of $F$ onto
coordinate $k$ contains the interval between the two endpoints.
The first inequality in \eqref{geo:cone} places the relevant
slices arbitrarily close to $z$. Their local minimum costs are
therefore at most $c$ on both sides. Slice convexity and the
finite-stationarity argument of Lemma~\ref{geo:lower} make each
strictly below $c$ off the center. The higher-coordinate side is
in $V$ by local slice connectivity. The lower side is outside by
the definition of $\alpha_k$. This verifies the two-sided geometry
even when the crossing direction has zero second derivative.

I next verify the actual path requirement of
Lemma~\ref{lem:pullback}. The connection from $u$ to $o_d^B$
cannot cross $q_k=z_k$, by the first inequality in
\eqref{geo:cone} and $G_d^0(z)=c$. Thus $o_d^B$ and $q^+$ are
strictly on opposite sides. The indicator of a path on the actual
successor from its selected original price to its projected
reference at cost below $b_h$ was one at entry. It is a clopen
coordinate on the compactification. By \eqref{geo:oldpaths} this
path still works for the current cost. In particular parents
approximating the specified row have actual successor paths with
the requisite endpoint margins.

For every edge used in communicating, intersect the closure of
positive-probability actual use with membership of parent and
successor in the class, as in Lemma~\ref{lem:limit}. In a separate
table the retained cell can quote $z$. In a simultaneous table the cells
whose successors remain can all quote $z$, and the specified
mixture has support there. All changes outside the tested set
have mean price at most the corresponding coordinate of $z$,
with cell costs strictly below $c$ by Lemma~\ref{geo:touch}.
Lemma~\ref{act:edges} thus gives
$M^B(a)\le z+\eta\mathbf1$ and strict inferiority in label of
every other action of each player with $B_i=z_i+\eta$.
In particular this applies to a cell of vanishing probability.
For $d$ itself I have the same assertion by Lemma~\ref{lem:cross}
and the slack of coordinate $k$. Thus on the requisite actual
edges near the class, the successor box locally lies in the
parent box and $G_h^0\le G_{ha}^0$ there. These comparisons and
the actual path use the same current costs. Lemma~\ref{lem:pullback}
puts the two anchors in the same actual component. The high anchor
is already joined to $p_B$ along a fixed strict path in $V$,
so this component is $P_h$.

Use Lemma~\ref{geo:lower} at $z$. Before fixing $\delta$, take
strict paths in $V$ from $p_B$ to the high anchor, to all retained
prices of the current component, and to a lower face for each
fixed controller still having several cells. Above their maximum
cost and $\Gamma'$ choose $\lambda=c-\delta<c$. Take $\delta$
small enough that away from the cylinder there is no other
face-stationary value at $\lambda$, using Lemma~\ref{lem:rank}.
Inside, the two sides remain separated at the strict level
$\lambda$ and meet at its center. For any other controller with
several cells, Lemma~\ref{lem:signal} gives a positive slice
Hessian. The arcs must lie on opposite sides of that coordinate:
if both approached from one side, choose points at the same
coordinate and join them by a segment in its strictly convex slice.
This would connect the two local strict sides. The same argument
excludes an endpoint coordinate.

All earlier tests have cost strictly below $\lambda$. The
high-coordinate component at $\lambda$ lies in $V$ outside the
cylinder, and the cylinder can be chosen smaller than the strict
comparison and face margins of the free players. Thus those
comparisons still hold, while the fixed players use their recorded
lower prices. The actual original low set is unchanged by
Lemma~\ref{geo:lower}. I now have the data for the entry construction
at $\lambda$, including the side ranking and the separation on
nearby boxes. This supplies an internal merger without imposing a
nondegenerate second derivative at its center.
\end{proof}

\subsection{Joining the two price tables}

At an entry the old side $A$ stays a full strict component in all
subsequent limiting boxes. I give the details to isolate the role
of the previous local decreases. At ordinary entry a binding lower
face on $\overline A$ is already fixed. A first contact at this
level was excluded in Lemma~\ref{geo:motion}. At an entry made by
Lemma~\ref{geo:branch} the free faces were avoided by the strict
margins there. Thus near $\overline A$ the relaxation of other faces
does not change the box. In the old box the only point of
$\overline A$ meeting another strict component at the entry level
is $w$, by distinct critical values or the cylinder construction.
More explicitly, at any other boundary point of $A$ all sufficiently
nearby strict points belong to $A$, by the local descent argument.
The strict layer at $c$ and these facts are preserved by the lower
transformations fixing that cut. Subsequent decreases at $c$ can
be made off $\overline A$, since their centers are limits of strict points
of $V$ and differ from $w$. For a contact this follows from
Lemma~\ref{geo:touch}, and for a two-sided decrease from
$z_k<q^+_k<w_k$. Shrink each support before making the change.
This proves the assertion successively and justifies keeping the
entry point and its derivatives fixed in \eqref{geo:global}.

When no further application of Lemma~\ref{geo:branch} is needed,
the stopping condition for a rectangle simultaneously marked at entry is
\begin{equation}\label{geo:cleared}
 \text{some old cell has been lost}
 \quad\Longrightarrow\quad
 k\in J,\qquad V\cap\{q:q_k=\beta_k\}\ne\varnothing .
\end{equation}
Indeed a positive geometric gap would require another merger
regardless of when the controller was fixed. With gap zero the
label was fixed in the strict component or at its closure and
Lemma~\ref{geo:touch} supplies actual attainment if necessary.
Thus a controller who remains free retains all old cells.
I now show how to return to a level $a>c$ in the calling round.
Write $C=\overline A\cup\overline V$. Take the union
of the two sets of fixed players and the componentwise minimum
\begin{equation}\label{geo:joined}
 l^*_i=\min\{\ell_i^A,\alpha_i\}
\end{equation}
of the comparison thresholds, retaining the convention for a fixed
player with just one action. The projection in \eqref{act:outer}, taken at the limit of
Lemma~\ref{geo:last}, restores the calling class's label equalities. All unfixed coordinates have strict
slack from their current lower faces.

\begin{lemma}[Combining tests]\label{geo:combine}
At the threshold \eqref{geo:joined} the actual menus give
$M^B\le l^*+\eta\mathbf 1$. They admit tests connected to the
calling round's original prices at weak cost $c$. For free players
the comparison is strict with a uniform margin. All connections
can be kept below a common bound strictly less than $c$, except
for the following ones for a controller $k$ fixed on the new side:
\begin{equation}\label{geo:route}
 u\ \longleftrightarrow\ o_d^B\
 \longleftrightarrow\ q^+\ \longleftrightarrow\ w\
 \longleftrightarrow\ p_A .
\end{equation}
In such a route $u_k\le\beta_k$, the first part has strict cost,
the second lies in $q_k\le w_k$, and the last two parts use fixed
arcs and paths of strict cost except at $w$.
\end{lemma}
\begin{proof}
Restore the original table of the calling round. If that round
used separate marking, keep its actual mixture or its permitted
pure choices. For each cell whose successor is still in the class
use its own table on both sides. This is legitimate even at zero
limiting probability. Projecting this edge through each entry
puts its successor in the corresponding recorded positive survival
set. Every other cell in that separate table kept its original price.

For simultaneous marking with a previously fixed controller use the old
specified mixture. Multiple cells passed to separate marking.
Write $L_{\rm in}$ and $L_{\rm ret}\subseteq L_{\rm in}$ for the
retained sets at entry and on return. Previously removed cells
outside $L_{\rm in}$ keep their earlier tests. Only for cells in
$L_{\rm in}\setminus L_{\rm ret}$ use the old side's strict
path from $p_A$ to the controller's lower face. Their successors
belonged to the class at entry. If $L_{\rm in}$ was a singleton,
the positive limiting support keeps it in $L_{\rm ret}$.
For an initially free
controller preferring the new side all eligible pure choices
entered the survival calculation under separate marking. They remain
available by Appendix~\ref{sec:actions}. If two survived until first
contact by this controller, the separate table for either would
give the other a label strictly below the maximum by
\eqref{geo:gap} and feasibility. Its own table and \eqref{eq:A}
would give at least that maximum. Thus no such first contact
removes a choice.

For an initially free controller preferring the old side, every
cell is retained if the controller is still free, by hypothesis.
Otherwise use the new specified mixture. A removed cell $d$
has a current test $u$ with $u_k\le\beta_k$ and the first two
connections in \eqref{geo:route}. At entry all cells of that
rectangle were eligible. Hence the old strict path from $p_A$
to the short arc and the two arcs via $w$ are feasible in $Q_d$
with the common cost. They retain the asserted bounds under
\eqref{geo:oldpaths} and the changes away from $w$. This gives
the full route. For the first merger, on return use the first
selected rectangle in the root's single original price table,
with the same cases for its controller. A singleton needs only
the single-cell test.

For every other player's change and every controller change outside
the entry rectangle the original cell price is common to the two
tables. Take the entire test vector with the lower deviator
coordinate, separately in each cell. Both choices have connections
to that same original price. A comparison valid at each free pure
cell holds after averaging with the new mixture. An old specified
mixture has not changed. A comparison from separate marking can first
be applied separately to each cell still in the class and then
averaged on the positive limiting support. This yields precisely
the minimum threshold in \eqref{geo:joined}, including for changes
by a controller in a separate table. Each free player's gap is uniform
by \eqref{geo:gap} on both sides. At the first merger use the
external prices of Appendix~\ref{sec:initial} at the selected pure
corners or specified mixture. A unilateral change outside that
rectangle leaves the internal set with probability one, so the
same estimate applies. All the ordinary connections used above
are from earlier levels with a common strict bound or finitely
many fixed paths.
\end{proof}

Restrict actual menus to $M^B\le l^*+\tau\mathbf1/2$ and take a
communicating subclass by Lemma~\ref{lem:stable}. This has strict
slack at the class for each actual choice by Lemma~\ref{geo:combine}.
Lemma~\ref{lem:common} now gives agreement on the entire box
$[l^*-\tau\mathbf1/2,\mathbf1]$. This step is needed since agreement
on separate price regions does not in general imply agreement on
the box generated by their coordinatewise minima. Free cells and
positive support are retained. For each fixed controller keep the
earlier records on cells already lost. If another cell is lost at
this restriction, its successor was in the class immediately before
restriction and the corresponding lower-face path is available.
When the lower face was obtained on the new side, use a fixed path
there to $q^+$ and then the last two parts of \eqref{geo:route}.
The first path lies in $q_k<w_k$ by \eqref{geo:global}. In particular
\eqref{geo:cleared} still holds after this last restriction.
A free menu remains intact. A singleton is retained by positive
limiting support. If several cells preceded a loss, the lower face
was reached in the strict component by Lemma~\ref{geo:last} or
Lemma~\ref{geo:touch}, and the path works at all successors
retained immediately before this restriction.

\begin{lemma}[Isolating the return]\label{geo:return}
Under the hypotheses of Lemma~\ref{geo:combine}, one can return
to any sufficiently close regular level $a>c$, after an arbitrarily
small common change. The resulting component contains the retained
prices of both sides, admits the restored tests at strict cost
below $a$, and satisfies the row and price conditions of the
calling round.
\end{lemma}
\begin{proof}
I first locate all other constrained critical points $z\in C$
of cost $c$. For each route \eqref{geo:route} I claim
\begin{equation}\label{geo:avoid}
 z\ne w\quad\Longrightarrow\quad z_k>p_{A,k}>w_k .
\end{equation}
The old side has $q_k>w_k$ and the new side $q_k<w_k$ by
\eqref{geo:global}, applied on a retained successor with common
cost. Suppose $z_k\le p_{A,k}$. At $z$ quote $z$ on the retained
mixture. The bound on $M^B$ holds by \eqref{geo:joined}. Every
positive lower derivative has the required protection. The
inequality \eqref{eq:rare} excludes $z_k=p_{A,k}$ and $z_k=u_k$
because both endpoint prices have strict cost in $Q_d$. Hence
$u_k<z_k<p_{A,k}$. The route crosses the slice $q_k=z_k$.
Lemma~\ref{lem:cross} gives $g_k=0$ and
\[
 G(q)\ge c+b\|q-z\|^2-(q_k-z_k)^2\qquad(q\in C).
\]
Indeed the other players use changes outside the rectangle with
strictly lower cost, so a tie is excluded by \eqref{eq:rare}.
Against $d$ the same external cells have feasible original low
prices. The retained successors agree with the parent on $C$.
If $w_k<z_k<p_{A,k}$, a path in $A$ from near $w$ to $p_A$ crosses
this slice at strict cost. If $z_k=w_k$, substitute $w$ to obtain
$z=w$. Finally if $z_k<w_k$, the strict path in $V$ from the fixed
controller's lower face to near $w$ crosses the slice. This includes
the possibility $z_k=\beta_k$, by using the lower-face point
itself. Existence of that path follows from earlier contact or
Lemma~\ref{geo:touch}. This proves \eqref{geo:avoid}.

There are finitely many such critical points by Lemma~\ref{lem:rank},
and only finitely many controller coordinates. Raise the cost a
little at every one except $w$ by smooth nonnegative cutoffs in
price and cost. Choose disjoint supports away from $w$ and every
half-space $q_k\le w_k$ required by \eqref{geo:avoid}. The strict
first parts of \eqref{geo:route} are in $q_k<w_k$ by
\eqref{geo:global}. The second parts stay in the corresponding
closed half-spaces. The final arcs away from $w$ have a uniform
strict margin on their remaining compact pieces. Keep all earlier
strict connections by using a sufficiently narrow cost band.
Before the increase also retain fixed strict paths in each side
to the prices to be recorded and to any required lower-face point.
For every free $i$, choose $v^i\in A\cup V$ with
$v_i^i<l_i^*+\tau/8$, using \eqref{geo:joined}. Retain a strict
path in that side from $q^-$ or $q^+$ to $v^i$. These finitely many
compact paths have a common cost bound strictly below $c$. Choose
the band above that bound. Each route still has weak cost at most
$c$, and the paths to the $v^i$ survive the increase.

Write $\widetilde G$ for the increased cost. The set
$C\cap\{\widetilde G\le c\}$ is relatively closed and open in
$\{\widetilde G\le c\}$ locally in the common region. For openness,
at strict old points use openness of the old component. At a
noncritical old point of level $c$ use the local descent observation.
At $w$ use the two local sides and their closures. The other
constrained critical points in $C$ have been raised above $c$.
Given a relative open neighborhood $O$ of $C$ with closure in
the common region, the component of $w$ at $\widetilde G<c+e$
is therefore contained in $O$ for all small $e>0$. Otherwise
stop paths on first reaching the complement and take a Hausdorff
limit. A weakly feasible connected set would meet both $w$ and
the complement, contradicting the relative separation.

Choose $O$ small enough that the free coordinates stay away from
their lower faces and their possible decreases from $l^*$ are
less than both $\tau/8$ and half the strict test margins. Fixed coordinates keep
their comparison threshold. When a fixed controller still has
several cells, the retained path reaches the lower face.
Apply \eqref{geo:restore} at $\lambda=c$, with the calling bound
below the cutoff. It preserves every strict and weak sublevel in
a band about $c$, all the retained connections at cost at most
$c$, and restores \eqref{geo:lock} for the calling round. The
calling cut is strictly higher, so the support of this return
can be kept below it. Take $a>c$ within the band, below the calling
cut and avoiding the finitely many face-stationary values. At
this level every test connection is strict, and
Lemma~\ref{geo:box} applies to the new component. It lies in $O$
and contains every $v^i$, by the retained paths and the two arcs.
Consequently its geometric infima satisfy
\[
 l_i^*-\tau/8\le\ell_i(a)<l_i^*+\tau/8
 \qquad(i\text{ free}).
\]
Thus each free coordinate still lies above its next renewal threshold $l_i^*-\tau/4$. For a newly fixed controller with several retained cells record,
at this level, the path from $p_A$ via $w$ and $q^+$ to his
lower-face point on the new side. It costs at most $c<a$ and
works for each presently retained cell, since these successors
belong to the current class and have the common cost. The path
can be used for any of these cells lost upon a later restriction.
Earlier losses retain their own tests, which were proved in their
respective successor boxes. The same construction works with an
arbitrarily small prescribed bound on $a-c$.
\end{proof}

\section{Finite induction}\label{sec:induction}

Why must the procedure end? Successive choices of prices may use different trees, and a later comparison may take place at a lower cost. I count the prices that are separated from one another at the same time in a single box on an actual tree.

\begin{lemma}[Separated prices]\label{geo:count}
Let $F$ be an allowed cost on one actual box and let
$u_1,\ldots,u_m$ be points in that box. For each $i\ne j$ suppose
there is $t_{ij}=t_{ji}$ strictly above both costs such that the
points are in different components of $\{F<t_{ij}\}$. Then
$m\le M$ for the uniform bound of Lemma~\ref{lem:rank}.
\end{lemma}
\begin{proof}
For $m=1$ use a global minimum. Otherwise take
$t_i=\min_{j\ne i}t_{ij}$. Minimize on the closure of the
component containing $u_i$ at $t_i$. The minimum is attained
inside that component, since its relative boundary has cost
$t_i$ and $F(u_i)<t_i$. This gives a local minimum $x_i$ in the
box. At level $t_{ij}$ the point $x_i$ is still joined to $u_i$
and $x_j$ to $u_j$, so the two minima are distinct.
\end{proof}

\paragraph{Keeping the comparisons on one tree.}
I retain a finite list of prices. The active prices are joined
to the current center at costs strictly below the next merger.
The others belong to earlier rounds awaiting return. For each
such price record a higher actual cut and the component at that
cut which contains the present calculation and excludes the
recorded price. Both the price and the current active prices
have strict cost margins below the relevant higher cut.
Initially there is just the center. At each new comparison keep
two levels $s<t$ with both prices below $s$ and still separated
at $t$. A total subsequent change smaller than $(t-s)/3$ in
uniform norm preserves separation at $(s+t)/2$. A new path at
that level would give an old path below $t$. For each existing
pair reserve this bound on the sum of future changes. Newly
created pairs impose only further upper bounds on the remaining
sizes. All the preceding constructions permit this order of choice.

At a merger of height $\lambda$ choose $q^+$ strictly inside the
new side. The active prices and $q^+$ have costs strictly below
$\lambda$ and are separated across the two sides in every
limiting private box by Lemma~\ref{geo:box}. Choose a fixed closed
interval of separating levels above their costs and below
$\lambda$. Its upper endpoint can be taken as close to $\lambda$
as necessary. For nearby actual histories the separation persists.
When choosing cuts tending to $\lambda$ from below, impose this
separation also at the varying cut by first fixing each trial
cut and then narrowing the actual neighborhood, as in
Lemma~\ref{lem:left}. The previous active prices are now outside
the new actual component. In the internal computation use its
center $p_\nu$ in place of $q^+$. The connection of
Lemma~\ref{lem:left} has maximum uniformly below $\lambda$,
so the interval can be taken above this maximum as well.
Only one new price has been counted.

The separation bound used upon return is set with the fixed
reference $q^+$ before selecting $p_\nu$. At entry, the price
selection and the further perturbation concentrating prices leave
a full band immediately below $\lambda$ unchanged. After learning
the uniform path margin $\delta_*$ of Lemma~\ref{lem:left}, choose
a second interval inside that band, above both the path maximum
and the first interval, but strictly below $\lambda$. Separation
there follows again from Lemma~\ref{geo:box} on a tail of the copies.
The already applied perturbation preserves that interval exactly.
Use this second interval only while counting $p_\nu$, and impose
on all subsequent internal changes the additional bound
$\delta_*/4$ and the bound from this interval. Before restoring
the calling costs replace the temporary point by $q^+$, for which
the first bound applies. In particular the initial perturbation
size need not anticipate the margin produced by that perturbation.

For an ordinary merger the path through the meeting point lies
strictly below each higher cut. For a two-sided merger brought forward from $c$ to $\lambda<c$ by Lemma~\ref{geo:branch},
apply Lemmas~\ref{lem:pullback} and~\ref{geo:lower}. Recompute the
component at the present cut $b_h$ after lowering the cost.

Which earlier prices must stay outside the cylinder in
Lemma~\ref{geo:lower}? Consider first those whose recorded cut is
$b_h$. Their costs lie below this cut with a strict margin, by the
interval reserved when each price was set aside. There are only
finitely many such prices. Taking the minimum of their margins and
restricting to sufficiently close parents, choose the cylinder
so that its costs exceed theirs by a positive margin. The prices
are outside the cylinder, so Lemma~\ref{geo:lower} preserves their
exclusion from the updated component.

For a price with a strictly higher recorded cut, keep the entire
sublevel set at that cut unchanged. This is possible by restricting
the cost change to a band below those higher cuts, using the
corresponding strict gaps on the copy under consideration. Such
a price need only be cheap relative to its own cut. The new
reference belongs to the updated component and hence to each
required higher component. It remains separated from every
earlier excluded price on an interval strictly below that price's
recorded cut.

The comparisons just made refer to actual histories. In particular,
a statement that a price belongs to a specified component can be
carried as the clopen extension of its actual indicator.
At each restriction retain the same actual history and all of its
action successors under the projection to the earlier tree.
For any finite chain of restrictions, pull the earlier clopen
conditions back to the last class and intersect them with the
neighborhoods giving the strict comparisons. This intersection
is a neighborhood of the last class and contains an actual history
by density. All comparisons are then made in its one box, with
its one current cost. One can alternatively use the path and
separation arguments of Lemma~\ref{geo:box} whenever the margins
are uniform. The uniform bound $M$ applies also after the actual
copy-dependent transformations since it was obtained on all boxes
in the same piecewise smooth neighborhood.

On returning, retain the new reference $q^+$ and discard the
temporary internal prices. The calling round has gained a price
connected to its old active prices at the new level $a>\lambda$
by Lemma~\ref{geo:return}. The earlier pairwise comparisons remain
in force. In taking the limit of a family of internal calculations
I need only the prices at their input. They have common strict
separation margins and, for the active ones, connections bounded
uniformly below the limiting upper level. This holds for the new
center by Lemma~\ref{lem:left}. It holds also after a merger made
at a fixed $\lambda<c$ by the retained paths of the return at
$a<c$. No separation between two temporary prices whose margins
vanish in the limit is counted.

\begin{proposition}[Advancing and returning]\label{geo:induction}
Let $m$ be the number of retained prices and put $d=M-m$. Entry adds one price to the list. The reference $q^+$ and its temporary replacement $p_\nu$ count as one price. On return I restore $q^+$ and discard the temporary prices from the inner calculation.
At a fixed index the data consist of the current round's exact
conditions and the earlier records and actual menu restrictions
specified before \eqref{act:outer}. A return restores the exact
conditions of the immediately preceding round at its projection
limit. Subject to the alternative of already contradicting \eqref{eq:B},
the following two statements hold, with any prescribed sufficiently
small positive bound on the total change of costs.
\begin{enumerate}
\item $\mathcal P_d$. From the data of a round one can advance
through the levels below its open upper level, obtaining a final
interval up to that level with no change of class or merger.
The number of events on the round's own sequence of levels is
uniformly bounded in terms of $d$ and the fixed problem parameters.
\item $\mathcal Q_d$. Given an entry and the data at the end of
the last interval as in Lemma~\ref{geo:last}, retain the $m$ input
prices, the entry component and cut on each actual copy, the
original tables, the actual path indicators and the projections
onto all earlier copies. Then one can resolve the events at the
upper level and return to a strictly
higher level of the calling round. One new separated price is
retained in addition to the calling round's list.
\end{enumerate}
\end{proposition}
\begin{proof}
Induct jointly in increasing order of $d$. Between mergers the
motion of Lemma~\ref{geo:motion} requires only first contacts,
renewals of the action bound, and continuation through levels
where the thresholds are continuous. The comparisons follow from
Lemma~\ref{geo:threshold} and the action restrictions from
Appendices~\ref{sec:initial} and~\ref{sec:actions}, using the former
up to the first rectangle. In a fixed representative box there
are at most $M$ face-stationary points. On restricting the class
I may regularize again above the level reached. The bound on
renewals and first contacts gives a uniform bound $L_0$ on
the number of events in a stretch without mergers. For example,
counting ordinary stationary levels as well, one can use
\[
 L_0=4(M+1)(n+1)\big(2+\lceil4/\tau\rceil\big)
\]
by counting the initial interval and a fresh interval after each
contact or renewal. A merger takes precedence over a simultaneous
renewal. The old class is retained through entry, and the renewal
at \eqref{geo:joined} counts as part of the return. Within each application of
Lemma~\ref{geo:touch} at most one one-sided change per coordinate
is needed, including for an earlier fixed player with a singleton
table. Once a strict path reaches that face, all remaining
nonpositive changes in this group preserve the path. A subsequent
group at the same upper level requires an intervening two-sided
merger and hence an additional separated price.

If $d=0$, an ordinary merger, or a two-sided point required by
Lemma~\ref{geo:branch}, would supply $M+1$ prices in the same
actual box. Lemma~\ref{geo:count} rules this out. The preceding
motion proves $\mathcal P_0$. For $\mathcal Q_0$ use the restrictions
and Lemma~\ref{geo:touch}, then Lemmas~\ref{geo:combine}
and~\ref{geo:return}.

Suppose both statements hold at smaller indices. For $\mathcal P_d$
advance to the first merger, if any. Make the entry described in
Appendix~\ref{sec:geometry}. Each selected copy now has one additional
price, so apply $\mathcal P_{d-1}$ separately in each copy.
To check its hypotheses, Proposition~\ref{act:entry} supplies the
current protection at entry. Lemma~\ref{act:guard} and
Proposition~\ref{act:continue} add and preserve the current
equalities. In Lemma~\ref{act:edges} every lower face used in the
test belongs to this round. The bound on original prices follows
from \eqref{geo:lock}. The earlier restrictions on actual actions
hold by menu inclusion throughout. None of these steps requires
a sign condition deduced from an equality at a limiting ancestor.

The uniform event bound permits the limit in Lemma~\ref{geo:last}.
By \eqref{act:outer} this restores the calling class's tests before
$\mathcal Q_{d-1}$ combines the two tables. Retaining the reference in the
calling round leaves that round with one more price too. Its
continuation uses $\mathcal P_{d-1}$. Always choose the return
level between $\lambda$ and $\lambda+(b_1-\lambda)/3$. Thus both
ends of a nested calculation tend to the calling upper level
together, whenever one does. Only its entry and return count on
this round. For instance the bound $N_0=L_0$,
$N_d=L_0+2+N_{d-1}$ suffices for this sequence. Events inside
different copies are never summed or sorted together.

For $\mathcal Q_d$ perform the restrictions in the closure and
the decreases of Lemma~\ref{geo:touch}. If the hypotheses of
Lemma~\ref{geo:branch} never arise, the return follows from
Lemmas~\ref{geo:combine} and~\ref{geo:return}. Otherwise take one
of the forced connections and advance it to $\lambda<c$ as in
Lemma~\ref{geo:branch}. This adds a separated price. Apply
$\mathcal P_{d-1}$ on the new copies and $\mathcal Q_{d-1}$ at
their limiting upper level $\lambda$. Returning to the present
round at a level strictly between $\lambda$ and $c$ retains the
additional price. Continue by $\mathcal P_{d-1}$ up to $c$ and
then $\mathcal Q_{d-1}$ at $c$. In the latter step use the current
single class directly. The earlier limit at $c$ remains in force.
Any new family of copies used below $c$ has its own limit at its
return, including a return followed by a second comparison at
the same upper level. On the last interval the union of the
strict components at $u<c$ is the strict component at $c$, by
compactness of each path. A lower-face point in the union was
reached at some $u<c$, and the coordinate infima decrease to
those of the union. The actual cuts still tend to $c$, and the
original path indicators and \eqref{geo:oldpaths} remain available.
Thus all the input data for the return are present without another
application of Lemma~\ref{lem:left} at $c$. In particular, subsequent
checks for a lost cell at this same upper level count the price
from the preceding advanced merger. The two applications after
return both have strictly smaller index.

Choose each cutoff width before bounding the corresponding change.
Divide the remaining budget among entry, return and continuation,
allowing for the norm multiplier in \eqref{geo:restore}. Each copy
uses the same bound and may lower it independently. This completes
the induction.
\end{proof}

\Needspace{23\baselineskip}
\subsection{Proof of the existence theorem}\label{sec:finish}

\begin{proof}[Proof of \eqref{eq:T} and Theorem~\ref{thm:main}]
Suppose the infimum in \eqref{eq:T} were positive. Use the
normalization and the costs of Appendix~\ref{sec:cost}, with
$4\tau<\rho$ and $0<\eta<\tau/8$. The initial lowest cost at
the root exceeds all terminal costs. Lemma~\ref{lem:rank} and
\eqref{eq:lock} give the first center and price restriction.
Use the initial communicating class and the protection construction
of Appendix~\ref{sec:initial}. Choose an inclusion-maximal set $H$ of players whose lower bounds bind simultaneously at $p$.
Restrict attention to the types in this class at which all bounds in $H$ bind.
Each remaining coordinate then has slack by compactness. At later
first contacts, cells removed at that step can use prices minimizing
the deviator's coordinate on the closure at contact. Their
successors were in the preceding class, so the entire closure is
feasible at the common cost there. This supplies the successive
tests required before the first merger. At that merger use
Lemma~\ref{lem:entry} and Appendix~\ref{sec:fold}, followed by the transfer and selection above.

Take the root upper level strictly above the uniform cost bound
for all allowed changes. The list initially consists of one price.
Proposition~\ref{geo:induction} gives $\mathcal P_{M-1}$. Before
this upper level the whole current box belongs to the component.
Every remaining free coordinate has therefore reached its lower
face and has been fixed. On the resulting class the actual limiting
choices satisfy $M^B\le B$. On a sufficiently small actual
neighborhood the corresponding choices satisfy
$M^B\le B+\rho\mathbf 1/2$ and the neighborhood consists of active histories. If no merger was encountered use the survival choices of Appendix~\ref{sec:initial} on the original tree. After a merger use Appendix~\ref{sec:actions} on the retained copies. In either case some actual history on a single copy has positive probability of remaining in this neighborhood forever. In the second case apply the final comparison of Appendix~\ref{sec:fold} to obtain the original label bound with tolerance $\rho$ on an event of positive probability. Prescribe the decision actions along the finite prefix of the corresponding original history. All its chance edges have positive probability. Continue with the indicated independent behavior choices, extending them arbitrarily off the specified histories. This contradicts \eqref{eq:B}. Hence
\eqref{eq:T} holds, and Theorem~\ref{thm:tree} gives
Theorem~\ref{thm:main}.
\end{proof}

\clearpage
\section*{Formal Verification}\label{app:lean}
\addcontentsline{toc}{section}{Formal Verification}

I formalized Theorem~\ref{thm:main} and Corollary~\ref{cor:stochastic} in Lean~4.36.0.
For a public tree, the equilibrium may depend on the specified starting history.
For a stochastic game, a single strategy profile works for every initial state.
In both results, a player may deviate at infinitely many dates.

Both proofs appear in \texttt{Blackwell/Stochastic.lean}.
\begin{center}
\begin{tabular}{@{}ll@{}}
Theorem~\ref{thm:main} & \texttt{PublicGame.initial\_equilibrium}\\
Corollary~\ref{cor:stochastic} & \texttt{StochasticGame.all\_states}
\end{tabular}
\end{center}

Some formal proofs differ from the arguments in the paper.
Both results use only propositional extensionality, classical choice, and quotient soundness.

\end{document}